\documentclass[12pt]{article}
\usepackage{epsf}
\usepackage{bm}
\usepackage{cite}
\usepackage{xcolor} 
\usepackage{amsmath,amssymb}
\usepackage{graphicx}
\usepackage{physics}
\usepackage[normalem]{ulem}  
\usepackage{physics}

\usepackage{comment}
\usepackage{float}
\usepackage{dsfont}

\usepackage{soul}

\usepackage{subcaption}
\usepackage[dvipsnames, x11names]{xcolor}

\usepackage{graphics}
\usepackage{graphicx}
\usepackage{bbm,bm}
\usepackage{svg}
\usepackage{bm}
\usepackage{bbold}
\usepackage{amsmath,amssymb,braket}
\usepackage{awesomebox}
\usepackage[hmargin={2.5cm,2.5cm}, vmargin={1.5cm,1.5cm},footskip=2cm]{geometry}%
\usepackage{multicol}
\usepackage[normalem]{ulem}  

\usepackage[most]{tcolorbox}

\tcbset{
  aweblock/.style={
    enhanced,
    breakable,
    colback=#1!5,
    colframe=white,
    boxrule=0pt,
    borderline west={2pt}{0pt}{#1},
    sharp corners,
    left=1em, right=1em,
    top=0.8em, bottom=0.8em,
    before skip=10pt,
    after skip=10pt,
    fontupper=\normalsize,
    width=\linewidth,
    sidebyside,
    sidebyside gap=5mm,
    lefthand width=0.12\linewidth,
    righthand width=0.88\linewidth,
    lefthand side top align=true,
    righthand side top align=true,
  }
}

\NewDocumentCommand{\remark}{O{A2} m}{
{\begin{awesomeblock}[CopenhagueGreen!60!white]{2.5pt}{\large \faQuoteLeft \textbf{~#1}}{CopenhagueGreen}
\color{CopenhagueGreen} #2
\end{awesomeblock}}}

\tcbset{colback=white,
  colframe=Coral3,
  fonttitle=\bfseries,
  enhanced,
  breakable,
  boxrule=.9pt,
  before skip=10pt,
  after skip=10pt,
  width=\linewidth
}

\usepackage{mdframed}
\usepackage{xparse}

\NewDocumentCommand{\manuscriptquote}{O{2} O{5} m}{%
  \begin{mdframed}[
    linecolor=CopenhagueBlue,
    linewidth=2.5pt,
    leftline=true,
    rightline=false,
    topline=false,
    frametitle={\color{CopenhagueBlue} \faEdit \, Previous Version  #2},
    bottomline=false,
    innerleftmargin=10pt,
    innerrightmargin=0pt,
    skipabove=\baselineskip,
    skipbelow=\baselineskip
  ]%
   \ifnum#1=1
    \color{CopenhagueSaturatedBlue} #3%
  \else
    \begin{multicols}{#1}%
      \color{CopenhagueSaturatedBlue} #3%
    \end{multicols}%
  \fi
  \end{mdframed}%
}

\NewDocumentCommand{\manuscript}{O{2} O{5} m}{%
  \begin{mdframed}[
    linecolor=CopenhagueRed,
    linewidth=2.5pt,
    leftline=true,
    rightline=false,
    topline=false,
    frametitle={\color{CopenhagueRed} \faEdit \, Manuscript updated #2},
    bottomline=false,
    innerleftmargin=10pt,
    innerrightmargin=0pt,
    skipabove=\baselineskip,
    skipbelow=\baselineskip
  ]%
   \ifnum#1=1
    #3%
  \else
    \begin{multicols}{#1}%
      #3%
    \end{multicols}%
  \fi
  \end{mdframed}%
}

\NewDocumentCommand{\summarychanges}{O{2} O{5} m}{%
  \begin{mdframed}[
    linecolor=CopenhagueRed,
    linewidth=2.5pt,
    leftline=true,
    rightline=false,
    topline=false,
    frametitle={\color{CopenhagueOrange} \faEdit \, Summarised changes #2},
    bottomline=false,
    innerleftmargin=10pt,
    innerrightmargin=0pt,
    skipabove=\baselineskip,
    skipbelow=\baselineskip
  ]%
   \ifnum#1=1
    #3%
  \else
    \begin{multicols}{#1}%
      #3%
    \end{multicols}%
  \fi
  \end{mdframed}%
}

\definecolor{CopenhagueRed}{RGB}{236, 125, 128}
\definecolor{CopenhagueBlue}{RGB}{168, 207, 239}
\definecolor{CopenhagueYellow}{RGB}{249, 215, 148}

\definecolor{CopenhagueGreen}{RGB}{89, 149, 152}
\definecolor{CopenhagueDarkBlue}{RGB}{43, 103, 162}

\definecolor{CopenhagueSand}{RGB}{219, 221, 208}
\definecolor{CopenhagueOrange}{RGB}{243, 170, 138}

\definecolor{CopenhagueSaturatedYellow}{RGB}{249, 199, 100}
\definecolor{CopenhagueSaturatedBlue}{RGB}{118, 185, 239}

\definecolor{CopenhagueSaturatedSand}{RGB}{207, 212, 174}
\definecolor{CopenhagueSaturatedOrange}{RGB}{242, 156, 119}

\newcommand{\rd}{\hat{\rho}}

\newcommand{\vh}{\hat{v}}
\newcommand{\ph}{\hat{\pi}}

\newcommand{\cov}{\sigma}

\newcommand{\pur}{\gamma}

\newcommand{\Jk}{\mathsf{J}}
\newcommand{\Ck}{\mathsf{C}}

\newcommand{\Dvv}{\mathsf{D}_{11}}
\newcommand{\Dpp}{\mathsf{D}_{22}}
\newcommand{\Dvp}{\mathsf{D}_{12}}
\newcommand{\fk}{f}
\newcommand{\Fk}{F}

\newcommand{\sk}{\mathsf{s}}

\newcommand{\mk}{m}
\newcommand{\freq}{\omega}
\newcommand{\ck}{q}

\newcommand{\phiGrin}{\phi_{\tau_\mathrm{in}}}
\newcommand{\phiGr}{\phi_{\tau_0}}

\newcommand{\matB}{B}
\newcommand{\intB}{b}

\newcommand{\setR}{\mathbb{R}}
\newcommand{\setC}{\mathbb{C}}

\usepackage[hidelinks,bookmarks=true,bookmarksdepth=4]{hyperref} 
\hypersetup{
  colorlinks=true,
    citecolor=CopenhagueSaturatedBlue, 
    linkcolor=blue,
    urlcolor=CopenhagueRed}

\usepackage{lineno}

\usepackage{soulpos}
\usepackage{soul}

\makeatletter
\newcommand{\citenocite}[1]{%
  \mbox{[\@citenocite@list#1,\@nil]}%
}
\def\@citenocite@list#1,#2\@nil{%
  \@ifundefined{b@#1}{%
    \reset@font\bfseries ?%
    \G@refundefinedtrue
    \@latex@warning{Citation `#1' on page \thepage \space undefined}%
  }{%
    \csname b@#1\endcsname
  }%
  \ifx\@nil#2\@nil\else,\expandafter\@citenocite@list#2\@nil\fi
}
\makeatother

\renewcommand{\thefootnote}{\fnsymbol{footnote}}
\def\thefootnote{\fnsymbol{footnote}}

\makeatletter

\@addtoreset{equation}{section}
\makeatother

\begin{document}




\begin{titlepage}

\begin{center}

\vskip .45in

{\Large \bf Open dynamics of inflationary perturbations: \\ A general Gaussian time-local framework}

\vskip .65in

{\large 
Amaury~Micheli$^{1,3}$,
Yuto~Oshima$^{2}$, and 
Tomo~Takahashi$^{1}$ \vspace{2mm} \\
}
\vskip 0.2in

{\em 
$^{1}$Department of Physics, Saga University, Saga 840-8502, Japan 
\vspace{2mm}\\
$^{2}$Graduate School of Science and Engineering, Saga University, Saga 840-8502, Japan
\vspace{2mm}\\
$^{3}$RIKEN Center for Interdisciplinary Theoretical and Mathematical Sciences (iTHEMS), Wako, Saitama 351-0198, Japan

}

\end{center}
\vskip .5in

\begin{abstract}
We analyse the non-unitary dynamics of the quantum state of scalar perturbations during inflation. Restricting to situations where inflation can be modelled as single-field and perturbations are Gaussian, we model their evolution using a Lindblad equation that we show to be the most generic under some assumptions (time-locality, homogeneity, isotropy, quadratic generator). Abstracting from the cosmological situation, we derive the general solution of this equation for arbitrary unitary and non-unitary terms, and obtain a set of conditions under which they correspond to a physically meaningful evolution. We then apply this formalism to the case of inflationary perturbations by taking the unitary evolution to be that of de Sitter, and keeping the non-unitary terms of power law forms. In our study, the quantum state of the perturbations decomposes into states of independent pairs of modes which are fully described by their purity, squeezing parameter and squeezing angle. First, we consider a unitary evolution with only diffusion. The squeezing parameter can never be reduced by more than $75\%$ compared with its unitary value, whereas the purity is typically exponentially suppressed. This generalises a result we had previously obtained for more restricted dynamics. Second, we show that including friction can qualitatively change the dynamics and drive the quantum state to a stationary state in a friction-dominated regime. In this regime purity need not be small and squeezing need not be large. Finally, we show that both diffusion and friction contribute to erasing the quantum correlations between opposite momenta modes which the unitary dynamics generates.

\end{abstract}

\end{titlepage}


\renewcommand{\thepage}{\arabic{page}}
\setcounter{page}{1}
\renewcommand{\thefootnote}{\#\arabic{footnote}}
\setcounter{footnote}{0}

\section{Introduction} \label{sec:intro}

In the standard model of cosmology, the small inhomogeneities in the observed distribution of matter are explained by the amplification, via gravitational collapse, of primordial inhomogeneities produced before the $\Lambda$CDM era. The leading model assumes that these primordial inhomogeneities emerged from quantum vacuum fluctuations of the inflaton and the metric, described by the gauge-invariant curvature perturbation, which were amplified during cosmic inflation~\cite{Guth:1980zm,Mukhanov:1981xt}. The only inputs from inflationary physics used in the predictions of cosmological observables are the amplitude of the primordial inhomogeneities and its scale dependence. Both are fixed by the quantum expectation values of the fluctuations at the end of inflation, and thus depend on the details of this period. In this respect, the observed statistics of inhomogeneities in the galaxy distribution and in the cosmic microwave background (CMB) anisotropies are well accounted for by a single species of matter during inflation. This field, the inflaton, slowly loses its energy while powering the expansion. This simplest inflationary model, called single-field slow-roll inflation, can be extended to multi-field scenarios, where several species of matter are relevant during inflation~\cite{Bassett:2005xm}. Whereas single-field inflation predicts strongly suppressed non-Gaussian features~\cite{Maldacena:2002vr}, multi-field scenarios typically generate a non-Gaussian distribution of primordial inhomogeneities~\cite{Meerburg:2019qqi}. Since no primordial non-Gaussianity has been detected in the CMB anisotropies~\cite{Planck:2019kim}, a single field is sufficient to account for observations. Yet we generally expect other degrees of freedom, e.g. other species of matter, to be present during inflation. Although subdominant, they would interact weakly with the inflaton, at least gravitationally, and perturb its evolution, which would leave an imprint on the fluctuations at the end of inflation~\cite{Martin:2018zbe}. Moreover, even in the purely single-field case, the self-interactions of the inflaton modify the spectrum of the curvature fluctuations at the Gaussian level, albeit by a tiny amount~\cite{Burgess:2022nwu}. In both cases, unobserved degrees of freedom, whether other fields or modes of the same field at unobserved wavelengths, affect the properties of the primordial inhomogeneities.

While these interactions only marginally modify the power spectrum of the curvature perturbation, they are expected to suppress the quantum correlations generated by the free evolution, a process known as decoherence~\cite{Martin:2021znx,Micheli:2022tld,Micheli:2025yux}. For the strongly squeezed Gaussian states of the curvature perturbation, these correlations are not revealed by moments of the curvature perturbation and its conjugate momentum~\cite{Micheli:2022tld}. Our goal in this work is to progress towards a full characterisation of the effect of these interactions on the scalar perturbations at the Gaussian level. Knowing the full quantum state then allows us to quantify the quantum correlations it contains. We follow the open-system approach, used for instance in~\cite{Burgess:2006jn,Martin:2018zbe,Burgess:2022nwu,deKruijf:2024ufs,Lopez:2025arw,Burgess:2025dwm,Takeda:2025cye}, where the unobserved degrees of freedom are lumped together into an environment. This environment induces a non-unitary dynamics for the inflationary perturbations, whose quantum state we want to compute. More precisely, the present analysis builds on the results of~\cite{Burgess:2022nwu,Burgess:2025dwm} and extends our previous work~\cite{Micheli:2025yux}.

The authors of~\cite{Burgess:2022nwu,Burgess:2025dwm} considered how the minimal self-interactions of single-field slow-roll inflation~\cite{Maldacena:2002vr} couple large-scale Fourier modes of the perturbations to shorter-wavelength modes. They showed that the resulting dynamics can be approximated by a Markovian master equation, see Sec.~\ref{sec:inflation} for details. In~\cite{Burgess:2022nwu}, the dominant non-unitary term was identified as a noise in the momentum conjugate to the scalar perturbations. Our previous work~\cite{Micheli:2025yux} computed the quantum state of the perturbations evolving under such a Markovian equation with momentum diffusion. From that state, we then studied how these interactions degrade the quantum correlations between modes of opposite momenta. Numerous works had already considered this question with a variety of environments and types of interactions with the cosmological perturbations~\cite{Matacz:1992tp,Kiefer:1998qe,Campo:2005sy,Burgess:2006jn,Nelson:2016kjm,Burgess:2022nwu,Sou:2022nsd,Sano:2025ird,Lopez:2025arw,Burgess:2025dwm}, but they mainly focused on specific quantities rather than the full quantum state of the perturbations. In these works and in our previous work~\cite{Micheli:2025yux}, the perturbations are Gaussian, homogeneous, and isotropic so that their state separates~\cite{Campo:2005sy} into pairs of modes $\pm \bm{k}$, each described using three parameters: the squeezing parameter $r$, the squeezing angle $\varphi$, and the purity $\pur$ (called $p$ in~\cite{Martin:2021znx}). In~\cite{Micheli:2025yux}, we computed
the evolution of all these parameters for a dynamics of the form of~\cite{Burgess:2022nwu} but, to keep the analysis generic, we did not restrict the diffusion term to the time dependence found in~\cite{Burgess:2022nwu}, and looked for generic trends. We showed that the interactions typically suppress the purity of the quantum state strongly, as expected for an open dynamics and as computed in~\cite{Burgess:2022nwu}. They can also suppress the squeezing of the state, a phenomenon we called de-squeezing, which had not been considered for inflationary perturbations. Since the level of quantum correlations is controlled by both purity $\pur$ and squeezing $r$~\cite{Martin:2021znx,Martin:2022kph,Micheli:2022tld}, we argued that de-squeezing, and not only the loss of purity, contributes significantly to the degradation of quantum correlations by interactions.  The analysis of~\cite{Burgess:2022nwu} has since been extended in~\cite{Burgess:2025dwm} to all gravitational interactions among scalar fluctuations at leading order. The resulting dynamics is still described by a Markovian master equation, but this equation now contains all non-unitary terms quadratic in the field and its momentum. While in~\cite{Burgess:2025dwm} the dominant term in the purity was confirmed to be the momentum diffusion of~\cite{Burgess:2022nwu}, it need not be so for other environments. In this paper, we thus generalise our previous analysis~\cite{Micheli:2025yux} to include these extra terms, namely position diffusion, joint position-momentum diffusion and friction. 

Our paper is organised as follows. In Sec.~\ref{sec:short_cosmo}, we briefly review the quantum dynamics of scalar inflationary perturbations. In Sec.~\ref{sec:open_dyn_bose_mode}, we consider the most general master equation that is time-local and quadratic in the canonical variables. Such a quadratic equation would capture the lowest order of a perturbative coupling to the environment and preserves the Gaussianity of the state. The resulting master equation has the same form as that of~\cite{Burgess:2025dwm}. In the same spirit of generality as~\cite{Micheli:2025yux}, we keep the time dependence and magnitude of its coefficients generic. Yet, the extra terms considered here require imposing conditions on the coefficients of the master equation for the dynamics to be physical, e.g.\ for the purity never to exceed one, which were trivial in~\cite{Micheli:2025yux}. We derive these conditions and solve the dynamics exactly. Then, in Sec.~\ref{sec:inflation}, we specify the Hamiltonian dynamics to be that of de Sitter and consider several representative cases of non-unitary terms. In particular, we show that while diffusion alone cannot prevent the growth of squeezing caused by the de Sitter dynamics, a strong enough friction can drive the perturbations to a stationary point with a moderate purity but a very small squeezing. We end by considering the level of quantum correlations left in these different cases.

\section{Quantum state of free scalar inflationary perturbations}
\label{sec:short_cosmo}

We start by summarising the relevant physical aspects and modelling of the quantum dynamics of scalar inflationary perturbations. A more extensive presentation is given in~\cite{Micheli:2025yux} which this work closely follows. 

\subsection{Free dynamics}

We consider a homogeneous and isotropic background Universe described by a flat FLRW metric
\begin{equation}
\dd s^2 = a\left( \eta \right)^2 \left( -  c^2 \dd \eta^2 + \dd \bm{x}^2 \right) \, ,
\end{equation}
where $\eta$ denotes conformal time and $a(\eta)$ the scale factor, and dominantly filled with a single scalar field, called the inflaton. In this paper we are interested in the dynamics of small inhomogeneities on top of this background. Working in perturbation theory, the scalar part of the metric and inflaton perturbations can then be lumped together in a single gauge-invariant field $\hat{v}$, called the Mukhanov--Sasaki field~\cite{Mukhanov:1990me}. The dynamics of this field depends on that of the background expansion given by the time-dependence of $a(\eta)$. The growth of $a$ is powered by the loss of energy of the inflaton field which are mathematically related by Friedmann equations~\cite{Baumann:2022mni}. Since for our purpose the fine details of this dynamics are not relevant, we will not write and solve Friedmann equations and instead directly assume a quasi-de Sitter background $a(\eta) = - 1 / H \eta$ with $H = \partial_{\eta} a/a^2$ the Hubble parameter giving the constant rate of expansion. To describe the quantum dynamics of the perturbations on this background we use the Hamiltonian formalism. We define the field canonically conjugated to $\hat{v}$ as $\hat{\pi} = \partial_{\eta} \hat{v}$, such that 
$[\hat{v}(\bm{x}), \ph(\bm{x}^{\prime})] = i \hbar \delta (\bm{x} - \bm{x}^{\prime})$. 
Since our background Universe is homogeneous and isotropic, it is convenient to work in Fourier space. We decompose the Mukhanov-Sasaki field as 
\begin{align}
\label{eq:MSfourier}
\vh\left(\bm{x}\right) = \frac{1}{\left(2\pi\right)^{3/2}}
\int_{\setR^3}\dd^3\bm{k}  \, e^{-i\bm{k}\cdot\bm{x}} \sqrt{\frac{\hbar}{c k}} \vh_{\bm{k}} \, ,
\end{align}
where we normalised $\vh_{\bm{k}}$ to be the square root of a volume $[\vh_{\bm{k}} ] = L^{3/2}$ for future convenience. 
We perform a similar decomposition for the conjugated field
\begin{align}
\label{eq:Pifourier}
\hat{\pi}\left(\bm{x}\right) = \frac{1}{\left(2\pi\right)^{3/2}}
\int_{\setR^3}  \dd^3\bm{k} e^{-i\bm{k}\cdot\bm{x}} \, \sqrt{c k \hbar} \, \hat{\pi}_{\bm{k}} \, ,
\end{align}
with the same square-root of volume normalisation $[\ph_{\bm{k}}] = L^{3/2}$. The canonical commutation relation then reads $[\vh_{\bm{k}} , \ph_{\bm{k}^{\prime}}] = i \delta (\bm{k} + \bm{k}^{\prime})$
Then at first order in perturbation theory, the dynamics of the perturbation is linear~\cite{Mukhanov:1990me} and, in quasi-de Sitter, is given by the quadratic Hamiltonian
\begin{subequations}
\begin{align}
\label{eq:Hsystem}
\hat{H} & = \int_{\setR^{3+}}  \dd^3\bm{k} \, c k \hbar \, \hat{\mathcal{H}}_{\pm \bm{k}} \, , \\
\hat{\mathcal{H}}_{\pm \bm{k}} & = \hat{\pi}_{\bm{k}} \hat{\pi}_{\bm{k}}^{\dagger} + \freq_{\mathrm{dS}}^2\left(\tau \right)
  \vh_{\bm{k}} \vh_{\bm{k}}^{\dagger} \, ,
\end{align}
\end{subequations}
with dimensionless frequency
\begin{align}
\label{def:omega_dS}
\freq^2_{\mathrm{dS}}\left(\tau \right) & 
=   1-\frac{2}{c^2 k^2\eta^{2}}
=   1-\frac{2}{\tau^{2}} \, ,
\end{align}
where we have defined a dimensionless time $\tau \equiv ck\eta$. We have normalised quantities such that $[\hat{\mathcal{H}}_{\pm \bm{k}}] = L^3$. We make a few remarks on this setting. First, we dropped the term associated with the $k=0$ mode that we ignore in the rest of our analysis so that implicitly $k>0$. Second, since $\vh(\bm{x})$ and $\ph(\bm{x})$ are Hermitian, their Fourier amplitudes for $\pm \bm{k}$ are not independent. While we will not be needing that for the present work, a proper separation of their respective Hilbert spaces is given in~\cite{Micheli:2025yux} by defining creation and annihilation operators. Thus, the sum is only performed over half of the entire space of modes, $\mathbb{R}^{3+} = \{ \bm{k} \in \mathbb{R}^{3} \mid ( k_{z} > 0)  \lor (k_{z} = 0, k_{y} > 0) \lor (k_{z} = 0, k_{y} = 0 , k_{x} > 0)  \}$, and the dynamics of each pair of modes is described by $\hat{\mathcal{H}}_{\pm \bm{k}}$, which can be checked to be Hermitian. This separation of the dynamics will allow us to focus in the rest on only a single pair of modes $\pm \bm{k}$, and when discussing possible quantum correlations later on we will consider the correlations between these two modes. The dynamics can be further simplified by considering a different set of modes given by the real and imaginary parts of the canonical operators above
\begin{align}
\label{eq:vRI:def}
\vh_{\bm{k}}^{\mathrm{R}} &=
\frac{\vh_{\bm{k}}+\vh_{\bm{k}}^\dagger}{\sqrt{2}} \, ,\qquad
\vh_{\bm{k}}^{\mathrm{I}} =
\frac{\vh_{\bm{k}}-\vh_{\bm{k}}^\dagger}{\sqrt{2} i} \, , \\
\label{eq:pRI:def}
\ph_{\bm{k}}^{\mathrm{R}} &=
\frac{\ph_{\bm{k}}+\ph_{\bm{k}}^\dagger}{\sqrt{2}} \, ,\qquad
\ph_{\bm{k}}^{\mathrm{I}} =
\frac{\ph_{\bm{k}}-\ph_{\bm{k}}^\dagger}{\sqrt{2} i} \, .
\end{align}
These operators are all Hermitian and satisfy the canonical commutation relations $[\vh_{\bm{k}}^{\mathrm{s}}, \ph_{\bm{k}^{\prime}}^{\mathrm{s}^{\prime}}] = i \delta(\bm{k} - \bm{k}') \delta_{s,s'}$
with $s, s' = \mathrm{R,I}$. Moreover, one can check that these operators act on separated spaces $[\vh_{\bm{k}}^{\mathrm{R}}, \ph_{\bm{k}^{\prime}}^{\mathrm{I}}] = [\vh_{\bm{k}}^{\mathrm{R}}, \vh_{\bm{k}^{\prime}}^{\mathrm{I}}] = [\ph_{\bm{k}}^{\mathrm{R}}, \ph_{\bm{k}^{\prime}}^{\mathrm{I}}] = 0$. Rewriting the Hamiltonian using these operators we can further split the Hamiltonian density as
\begin{equation}
\label{def:H_modes}
\hat{\mathcal{H}}_{\pm \bm{k}} =  \sum_{\mathrm{s} \in \{ \mathrm{R,I} \} } \hat{\mathcal{H}}_{\bm{k}}^{\mathrm{s}} = \frac{1}{2} \sum_{\mathrm{s} \in \{ \mathrm{R,I} \} } (\ph_{\bm{k}}^s)^2 + \freq^2_{\mathrm{dS}} (\vh_{\bm{k}}^s)^2 \, .
\end{equation}
Thanks to this further splitting the dynamics can be solved separately in each $\bm{k}, \mathrm{s}$ sector which is made up of a single bosonic mode. Moreover, if we assume that all $\bm{k}, \mathrm{s}$ modes are initially uncorrelated, as is the case when they are in the vacuum (Bunch-Davies), then the state itself separates along this division. In terms of density matrices
\begin{equation}
\label{eq:fact_rd}
\rd=  \bigotimes_{\bm{k} \in \setR^{3+}}  \rd_{\pm \bm{k}} =  \bigotimes_{\bm{k} \in  \setR^{3+} \, , \, \mathrm{s} \in \mathrm{R,I} }  \hat{\rho}_{\bm{k} , \mathrm{s}} \, .
\end{equation} 
Using this splitting we can then write the dynamics as a Liouville--von Neumann equation over each mode
\begin{equation}
\label{eq:Liouville_free_RI}
\displaystyle \frac{\mathcal{V}}{(2\pi)^3} \, \frac{\dd  \rd_{\bm{k}, \mathrm{s}}}{\dd \tau}
= - i \left[ \hat{\mathcal{H}}_{\bm{k}}^{\mathrm{s}}, \rd_{\bm{k}, \mathrm{s}} \right] \, ,
\end{equation}
where the factor $\mathcal{V}$ is the volume of the finite box in real space (e.g. $\mathcal{V} = L^3$) that should be included at first then taken to infinity at the end of the computations~\cite{Burgess:2022nwu}. In practice since we work mode-by-mode, this factor will drop out of all equations~\cite{Micheli:2025yux}.

\subsection{Free state}

The free dynamics given by Eq.~\eqref{eq:Liouville_free_RI} is easily solved when assuming an initial Bunch-Davies vacuum state. This state is Gaussian, i.e. its Wigner function~\cite{Adesso:2014npz} is Gaussian, and it remains so when evolved under the quadratic Hamiltonian~\eqref{def:H_modes}. In practice it implies that the full quantum state is given by the knowledge of the one- and two-point functions. Since $\vh$ and $\ph$ encode perturbations about a background, we will take this perturbation to have been centred and assume one-point functions to vanish at all times $\langle \vh_{\bm{k}}^s\rangle = \langle \ph_{\bm{k}}^s\rangle = 0$, where we write $\langle \hat{O} \rangle = \Tr [\rd \hat{O}]$ the quantum expectation value of the observable $\hat{O}$ in the state at hand $\rd$. The two-point functions are gathered in an object called the covariance matrix, which for each of the single modes considered here is a $2 \times 2$ matrix
\begin{equation}
\label{def:cov}
   \cov =\begin{pmatrix}\cov_{11}&\cov_{12}\\\cov_{12}&\cov_{22}\end{pmatrix} \, ,
\end{equation}
with
\begin{subequations}
\label{def:cov_components}
\begin{align}
2 \left\langle \vh_{\bm{k}}^{\mathrm{s}} \vh_{\bm{k}^{\prime}}^{\mathrm{s^{\prime}}} \right\rangle
&= \cov_{11}  \left(k,\mathrm{s} \right) \delta_{\mathrm{s},\mathrm{s^{\prime}}} \delta \left( \bm{k} - \bm{k}^{\prime} \right) \, , \\
\left\langle \left\{ \vh_{\bm{k}}^{\mathrm{s}} , \ph_{\bm{k}^{\prime}}^{\mathrm{s^{\prime}}} \right\}\right\rangle
&= \cov_{12}  \left(k,\mathrm{s} \right)  \delta_{\mathrm{s},\mathrm{s^{\prime}}} \delta \left( \bm{k} - \bm{k}^{\prime} \right) \, , \\
2 \left\langle \ph_{\bm{k}}^{\mathrm{s}} \ph_{\bm{k}^{\prime}}^{\mathrm{s^{\prime}}} \right\rangle
&= \cov_{22} \left(k,\mathrm{s} \right) \delta_{\mathrm{s},\mathrm{s^{\prime}}} \delta \left( \bm{k} - \bm{k}^{\prime} \right) \, ,
\end{align}
\end{subequations}
where $\{\hat{X},\hat{Y}\} = \hat{X} \hat{Y} + \hat{Y} \hat{X} $ and one can check that $\cov_{ij}$ are dimensionless. The quantum state is then fully specified at any time from these three quantities. One can write the dynamics directly in terms of the covariance matrix elements by considering the time-derivative of $\cov_{ij}$ which acts on $\rd$ and using the equation of motion~\eqref{eq:Liouville_free_RI}. This gives the following transport equations for the Hamiltonian~\eqref{def:H_modes}
\begin{equation}
\label{eq:transport_cov:free}
\displaystyle  \frac{\dd \cov_{11}}{\dd \tau} = 2 \cov_{12} \, , \quad \displaystyle  \frac{\dd \cov_{12}}{\dd \tau} = \cov_{22} - \freq^2_{\mathrm{dS}}\, \cov_{11} \, , \quad \displaystyle  \frac{\dd \cov_{22}}{\dd \tau}  = - 2 \freq^2_{\mathrm{dS}} \, \cov_{12} \, , 
\end{equation}
where one can see that the volume factors dropped out and that there is no explicit $k$ or $\mathrm{s}$ dependence. The $k$ dependence does enter through the non-dimensionalising factors we have introduced, and this scale-independence is a feature of the quasi-de Sitter background, not a generic one. On the other hand the dynamics of the $\mathrm{R,I}$ modes are strictly the same. We will thus make these dependences implicit unless explicitly needed. The dynamics can be written in other equivalent forms, see~\cite{Martin:2021znx} for details, but we stick to the transport equations here since they give the form we generalise later. Since the dynamics is given by a quadratic Hamiltonian it will give linear Heisenberg equations over $\vh_{\bm{k}}^{\mathrm{s}}, \ph_{\bm{k}}^{\mathrm{s}}$ that can be solved in terms of a mode function~\cite{Birrell:1982ix,Micheli:2022tld}. For the Hamiltonian~\eqref{def:H_modes} the mode equation, which is also the Mukhanov--Sasaki equation, reads
\begin{equation}
\label{eq:mode_free}
\frac{\dd^2 u}{\dd \tau^2} + \freq^2_{\mathrm{dS}} \, u = 0 \, .
\end{equation}
We consider a mode function $u$ with Wronskian normalised to $W= \,u \, ( \partial_{\tau} u^{\star}) - (\partial_{\tau} u ) \, u^{\star} = 2 i$.  Note that $W$ is constant for any solution, and this normalisation makes $u$ dimensionless. The covariance matrix elements then read
\begin{equation}
\label{eq:gij:free}
\cov_{11}  = \left| u \right|^2 \, , \quad \cov_{12}  =  \, \mathrm{Re} \left[ u^{\star} \, \partial_{\tau} u \right]  \, , \quad \cov_{22}  =  \left| \partial_{\tau} u \right|^2 \, .
\end{equation}
To get an explicit form for these elements we need to specify the initial state which corresponds to picking a normalisation for the mode function. Starting in the Bunch-Davies vacuum in de Sitter corresponds to matching the flat spacetime vacuum in the asymptotic past for all modes i.e.
\begin{equation}
u \underset{\tau \to - \infty}{\sim} e^{- i \tau} \, ,
\end{equation}
which, with the Wronskian condition,  gives
\begin{equation}
\label{eq:mode_fn_dS}
u \left( \tau \right) = \left( 1 - \frac{i}{\tau} \right) e^{- i \tau} \, .
\end{equation}
The above equations give the full dynamics of the quantum state in de Sitter for a mode starting in the vacuum. Note in particular that both the $\mathrm{R,I}$ modes get the same mode function so that their covariance matrix elements are going to be identical at any time. 
Using the mode function~\eqref{eq:mode_fn_dS}, the covariance matrix elements for a free state read
\begin{equation}
\label{eq:cov_dS}
\cov^{\mathrm{free}}_{11}  = 1 + \tau^{-2} \, , \quad \cov^{\mathrm{free}}_{12}  =  \,-\tau^{-3}  \, , \quad \cov^{\mathrm{free}}_{22} = 1-\tau^{-2}+\tau^{-4} \, .
\end{equation}
Before closing this section we present a parametrisation of the covariance matrix elements that is useful when computing quantities pertaining to quantum correlations $\pm \bm{k}$. First, for such a Gaussian state, we can get an explicit expression of the purity of the state in terms of the covariance matrix elements. Considering the joint-state of the modes $\pm \bm{k}$ (not just that of $\bm{k},\mathrm{R}$),
the purity $\gamma$ is given by
\begin{equation}
\label{def:purity} 
\pur = \mathrm{Tr} \left[ \rd_{\pm \bm{k}}^2 \right] = \left[ \mathrm{det} \cov \right]^{-1} = \left( \cov_{11} \cov_{22} - \cov_{12}^2 \right)^{-1} \, ,
\end{equation}
i.e. the purity of the joint state is the inverse of the determinant of the covariance matrix of one of the single modes $\bm{k},\mathrm{R}$.
In this article we will discuss quantum correlations between the $\pm \bm{k}$ modes. For that purpose it is convenient to parametrise the state using the purity $\pur$, the squeezing parameter $r$ and the squeezing angle $\varphi$. $r$ and $\varphi$ are defined via~\cite{Martin:2021znx,Micheli:2025yux}
\begin{subequations}
\label{def:squeezing_para}
\begin{align}
\cov_{11} &= \pur^{-1/2} \left[ \cosh(2 r) - \cos(2 \varphi) \sinh(2 r) \right] \, , \\[6pt]
\cov_{12} &= - \pur^{-1/2} \sin(2 \varphi) \sinh(2 r) \, , \\[6pt]
\cov_{22} &= \pur^{-1/2} \left[ \cosh(2 r) + \cos(2 \varphi) \sinh(2 r) \right] \, .
\end{align}
\end{subequations}
We can invert these relations to express $r$ and $\varphi$ directly in terms of $\cov_{ij}$
\begin{subequations}
\begin{align}
\label{eq:r_tr_det}
r & = \frac{1}{2} \mathrm{arccosh} \left( \frac{\Tr \cov}{2 \sqrt{\det \cov}} \right) \, , \\[6pt]
\tan \left( 2 \varphi \right) & = - \frac{\cov_{12}}{\cov_{22}} \displaystyle \frac{2}{1-\frac{\cov_{11}}{\cov_{22}}} \, . \label{eq:phi_cov}
\end{align}
\end{subequations}
Since the covariance matrices of the modes $\mathrm{R,I}$ are identical, we can express any quantity pertaining to the modes $\pm \bm{k}$ in terms of these three parameters by inverting the relations Eqs.~(\ref{eq:vRI:def})--(\ref{eq:pRI:def}) and using that the two modes are uncorrelated.

\begin{figure}[h]
  \centering
  \includegraphics[width=0.7\textwidth]{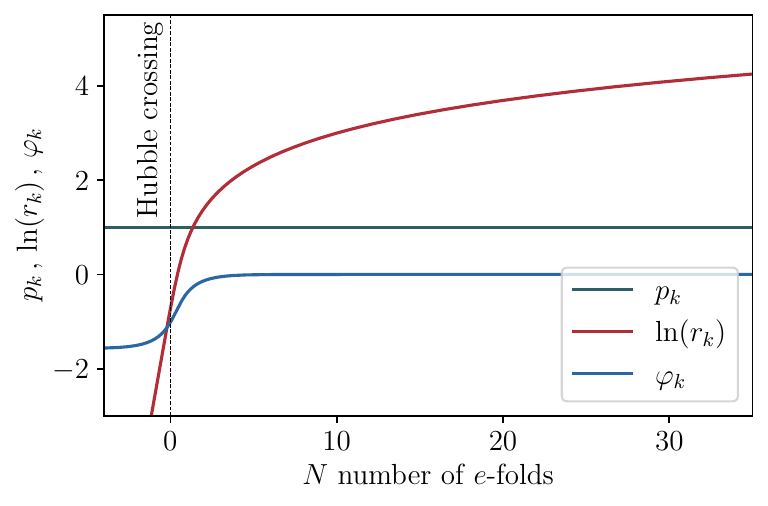}
  \caption{Evolution of the squeezing parameters as a function of the number of $e$-folds in a de Sitter background in the absence of interactions. The red line shows the values of $ \ln (r)$ computed using Eq.~\eqref{eq:no_deco_rk}. The blue line shows the values of $\varphi$ computed using Eq.~\eqref{eq:no_deco_phik}. The green line is the purity $\pur$ constant to unity in this case.
  \label{fig:squeezing_pure_state}
  }
\end{figure}

To give a baseline for our computations in the presence of interactions in the rest of this paper,
we give their explicit expressions
\begin{alignat}{3}
\label{eq:no_deco_rk}
r^{\mathrm{free}} \left(\tau \right) & = - 2 \ln (-\tau) + \frac{1}{2} \ln \left( \frac{1+ \sqrt{1+ 4 \tau^4}}{2} + \tau^4 \right)  & \underset{\tau \to 0}{=} & 2 N + \mathcal{O} \left( e^{-4 N} \right) \, ,\\ 
\label{eq:no_deco_phik}
\varphi^{\mathrm{free}} \left(\tau\right) & = \frac{1}{2}
\arctan \left(\frac{2 \tau }{1-2 \tau^2} \right)   
-\frac{\pi}{2} \Theta\left(- \tau -\frac{1}{\sqrt{2}}\right) \quad & \underset{\tau \to 0}{=} & - e^{-N} + \mathcal{O} \left( e^{-3 N} \right) \, ,
\end{alignat}
where we used, as a time-variable, the number of $e$-folds
\begin{equation}
\label{def:efolds}
   N = \ln \left( \frac{a}{a_{k}} \right) = \ln \left( - \frac{1}{\tau} \right) \, ,
\end{equation}
with $N=0$ taken when the mode $\bm{k}$ under consideration exits the Hubble radius i.e. at $a_{k} = c k/H$. The purity is not included because we trivially have $\pur =1$ since we start from a pure state and evolve it via a Hamiltonian. These functions are shown in Fig.~\ref{fig:squeezing_pure_state}.

\section{Open Gaussian dynamics of a bosonic mode 
\label{sec:open_dyn_bose_mode}}

In this section, we introduce the formalism necessary to study the dynamics of inflationary perturbations in the presence of an unobserved environment. We will adopt a phenomenological approach and introduce a master equation to describe this open dynamics. We start by deriving in Sec.~\ref{sec:quad_timelocal} a master equation adapted to describe Gaussian inflationary perturbations that we try to keep as generic as possible for our purpose and find to be of the GKSL-form. We then solve this dynamics in Sec.~\ref{sec:exact_sol}, and give, in Sec.~\ref{sec:physical_conditions},  conditions on the parameters of this equation for the evolution to be physical (completely positive).

\subsection{A quadratic time-local master equation}
\label{sec:quad_timelocal}

\subsubsection{Assumptions}

While we later show that we can restrict the discussion to a single mode, because the structure of the argument is the same, we consider for now the case of $d$ bosonic modes. We denote the modes' canonically conjugated pairs $\hat{R}$ and $\hat{A}$ their creation / annihilation operators 
\begin{subequations}
\label{def:vec_R_A}
\begin{align}
\hat{R} & = \left(\vh_1,\ph_1, \dots , \vh_d,\ph_d \right)^{T} \, , \\
\hat{A} & = \left(\hat{a}_1,\hat{a}_1^{\dagger}, \dots , \hat{a}_d,\hat{a}_d^{\dagger} \right)^{T} \, .
\end{align}
\end{subequations}
In general in quantum mechanics an evolution from a time $\tau_0$ to a later time $\tau$ is a map $\Phi_{\tau,\tau_0}$ taking $\rd(\tau_0)$, the state of the system at $\tau_0$, to $\hat{\rho}(\tau)$, its state at $\tau$, so $\hat{\rho}(\tau) = \Phi_{\tau,\tau_0}(\rd(\tau_0))$. We will gradually narrow down the set of maps to study here based on physical assumptions and mathematical convenience when needed. 

First we will assume that it is given by an ordinary first order differential equation over the density matrix $\rd$ 
\begin{equation}
\label{def:generator}
   \frac{\mathrm{d} \rd}{\mathrm{d} \tau} = \mathcal{L}_{\tau} \left[ \rd \right] \, ,
\end{equation}
where we defined the right-hand side to be $\mathcal{L}$ that we call a generator. In particular we assume that the right-hand side is time-local, integro-differential equations are excluded.

Second, we are going to assume that $\mathcal{L}$ is linear in $\rd$ and at most quadratic in $\hat{R}_{i}$. There are two ways to justify these assumptions. First, from a fundamental point of view, dynamics non-linear in $\rd$ would break the superposition principle of quantum mechanics and can lead to superluminal signalling~\cite{Gisin:1990dol}. A second approach is to understand Eq.~\eqref{def:generator} as an approximation, a so-called master equation, obtained from an initial unitary quantum dynamics for the state $\hat{\rho}_{SE}$ of the inflaton field and the environmental degrees of freedom. Such dynamics is given by a Liouville equation $\frac{\mathrm{d} \hat{\rho}_{SE} }{\mathrm{d} \tau} = - i \left[ H_{SE} , \hat{\rho}_{SE}  \right]$ and Eq.~\eqref{def:generator} is arrived at by tracing out the environment to get an equation on $\rd = \mathrm{Tr}_{E} [ \hat{\rho}_{SE} ] $. The initial equation is a first-order differential equation linear in $\hat{\rho}_{SE}$ and a trace preserves that linearity so the final equation, so $\mathcal{L}$, should be linear in $\rd$.

Third, since all cosmological observations are compatible with inflationary perturbations being Gaussian~\cite{Planck:2015fie}, we restrict our analysis to dynamics preserving Gaussian states. To ensure that\footnote{
It is a sufficient condition, we do not claim that it is necessary. We do not know of a proof in the literature that non-quadratic generators necessarily spoil the Gaussianity of at least one Gaussian initial state.
}, we assume that $\mathcal{L}$ is quadratic in $\hat{R}_{i}$. This assumption can also be justified using perturbation theory. If we assume that the interaction between the inflaton and the environment is perturbative then it can be expanded in powers of the environment $\hat{R}_{E}$ and inflaton's $\hat{R}$ degrees of freedom each order being larger than the next. When tracing out the environment,  we are left with only operators $\hat{R}$ in $\mathcal{L}$. If we want to truncate to lowest order, we cannot truncate at lower than second order since the unitary (Hamiltonian) contribution of the inflaton's dynamics is quadratic (see Sec.~\ref{sec:short_cosmo}). Barring exceptional situations where the environment does not couple to operators of the inflaton at linear or quadratic order, this captures the lowest order interaction with that environment. Thus we can consider $\mathcal{L}$ quadratic in $\hat{R}$. Note that possible linear terms are not considered here because we restrict to centred states. 

Next, we need to impose conditions for the solution $\rd (\tau)$ of Eq.~\eqref{def:generator} from an initial quantum state $\rd(0)$ to be a \textit{bona fide} quantum state. Recall that this means that $\rd (\tau)$ is Hermitian $\rd^{\dagger}=\rd$, has unit trace $\Tr [\rd] =1$ and is positive $\rd \succeq 0$, i.e. for all vectors in the Fock space $\vert v \rangle$ we have $ \langle v \vert\rd\vert v \rangle \geq 0$. Since the positivity condition is the hardest to ensure and we postpone its discussion to Sec.~\ref{sec:positivity}. We want the solution of Eq.~\eqref{def:generator} to be Hermitian and have unit trace for all possible initial conditions i.e. starting with any Hermitian positive and unit-trace matrix $\rd_0$ at any initial time $\tau_0$. Thus imposing Hermitianity from any initial time already requires $\dd \rd (\tau) /\dd \tau$ to be Hermitian at all times $\tau$ and for all quantum states $\rd$, and so, by Eq.~\eqref{def:generator}, $\mathcal{L}_{\tau } [ \rd ]$ is Hermitian at all times $\tau$ and for all quantum states $\rd$. By the same reasoning, requiring the solution to have unit trace $\Tr [\rd (\tau)]=1$ at all times $\tau$ from any initial state $\rd_0$ at any initial time $\tau_0$ implies that $\Tr[\mathcal{L}_{\tau } [ \rd ]]=0$ at all times $\tau$ and for all quantum states $\rd$. These two conditions are easy to work with because they are algebraic conditions at fixed time over the whole space of physical states. 

In summary, we require the generator to be linear in $\rd$, Hermitian, trace preserving, time-local and at most quadratic in $\hat{R}_i$. In Appendix~\ref{app:general_generator}, we show that the most general generator satisfying these assumptions is of the form
\begin{equation}
\label{eq:quadratic_generator}
\mathcal{L}_{\tau} \left[ \rd \right] = - \Jk^{a b} (\tau) \left[ \hat{L}_{a}^{\dagger} ,  \hat{L}_{b} \rd \right] + \, \mathrm{h.c.} \, ,
\end{equation}
where $\Jk$ is a time-dependent complex $m \times m$ matrix, the operators $\{ \hat{L}_{a} \}_{a \in [1,m]}$ are linear in $\hat{A}_{i}$. We used the convention that summation over repeated indices is implicit and choose the sign in front of the generator to match the sign in the microscopic derivation of~\cite{Burgess:2025dwm}, see Eq.~(3.27) therein.

\subsubsection{GKSL-form}
\label{sec:GKSL_form}

We now transform the generator of~\eqref{eq:quadratic_generator} to a more familiar form. First we can decompose the right-hand side to identify unitary and non-unitary contributions by decomposing $\Jk$ into its Hermitian and anti-Hermitian parts~\cite{Manzano:2020yyw}. We
have 
\begin{equation}
\Jk^{ab} = \frac{ \Lambda^{ab} + i H^{ab}}{2} \, ,
\end{equation}
where
\begin{subequations}
\label{eq:h_and_antih}
\begin{align}
\Lambda^{ab} & = \Jk^{ab} + \left(\Jk^{ba}\right)^{\star} \, , \\
H^{ab} & = - i \left[ \Jk^{ab} - \left(\Jk^{ba}\right)^{\star} \right] \, .
\end{align}
\end{subequations} 
Note that the transposition above means that $\Lambda$ and $H$ are not necessarily real, but we can check that they are Hermitian. Signs and factors are chosen for future convenience. Algebraic manipulations then allow us to rewrite Eq.~\eqref{eq:quadratic_generator} as
\begin{equation}
\label{eq:generator_GKSL}
\mathcal{L}_{\tau} \left[ \rd \right] = - i \left[ \hat{H} , \rd \right] + \Lambda^{ab} \left[  \hat{L}_{b} \rd \hat{L}_{a}^{\dagger} - \frac{1}{2} \left\{ \hat{L}_{a}^{\dagger} \hat{L}_{b} , \rd \right\} \right]  \, ,
\end{equation}
with
\begin{equation}
\label{def:Hamiltonian}
\hat{H} = \frac{1}{2} H^{a b} \hat{L}_{a}^{\dagger} \hat{L}_{b} \, .
\end{equation}
The first term corresponds to a Hamiltonian evolution under $\hat{H}$, which can be checked to be explicitly Hermitian. The second term corresponds to a non-unitary evolution and has a GKSL form~\cite{Gorini:1975nb,Lindblad:1975ef} but with unbounded operators~\cite{Agredo:2025sas}. We make a few remarks. First, while we say that Eq.~\eqref{eq:generator_GKSL} is a generator of the GKSL form, where GKSL stands for Gorini, Kossakowski, Sudarshan and Lindblad~\cite{Gorini:1975nb,Lindblad:1975ef}, we should point out that this generator emerged in the study of finite-dimensional Hilbert spaces. We work here with bosonic modes, so a Fock space of infinite dimension. This case was considered in~\cite{Agredo:2025sas,Poletti:2022zvz} and the authors called the form~\eqref{eq:generator_GKSL} a generalised GKSL form to emphasise the difference in operators entering it. Second, the generator $\mathcal{L}$ is completely specified by the choice of the operators $\{\hat{L}_{a}\}_{a\in [1,m]}$ and the complex matrix $\Jk \in \mathcal{M}_{m} (\mathbb{C})$ with the form~\eqref{eq:quadratic_generator}, or equivalently the choice of two Hermitian matrices $(\Lambda,H) \in H_m^2$ with the form~\eqref{eq:generator_GKSL}. However, this choice is not unique: two different choices $(\{\hat{L}_{a}\}_{a\in [1,m]},\Jk)$ and $(\{\hat{L}_{a}^{\prime}\}_{a\in [1,m^{\prime}]},\Jk^{\prime})$ can lead to the same generator $\mathcal{L}$, see~\cite{Manzano:2020yyw,Agredo:2025sas}. In Appendix~\ref{app:general_generator} we show that all such generators can be obtained by considering $m = 2d$, $\{\hat{L}_a \}_{a \in [1,2d]}$ a basis of operators and $\Lambda$ an arbitrary Hermitian matrix, sometimes called the Kossakowski matrix~\cite{Chruscinski:2017qef,Badveli:2020eoz,Agredo:2025sas}. Similarly, in the finite-dimensional Hilbert case, the minimum number of operators to obtain all GKSL operators is $n^2-1$ where $n$ is the dimension of the Hilbert space~\cite{Gorini:1975nb}. Thus, the same generator $\mathcal{L}$ can be written in the form~\eqref{eq:generator_GKSL} using different sets of operators, in particular using any basis of operators. These different sets of operators will lead to different Kossakowski matrices $\Lambda$ and we can write the transformation rules between them. Assume that we have two sets of operators $\{\hat{L}_a \}_{a \in [1,m]}$ and $\{\hat{L}_a^{\prime} \}_{a \in [1,m^{\prime}]}$ such that
\begin{equation}
\hat{\mathbf{L}}^{\prime} = \begin{pmatrix}
   \hat{L}_{1}^{\prime} \\
   \dots \\
   \hat{L}_{m^{\prime}}^{\prime}
\end{pmatrix} 
= T . \begin{pmatrix}
   \hat{L}_{1} \\
   \dots \\
   \hat{L}_{m}
\end{pmatrix}
= T . \hat{\mathbf{L}} \, ,
\end{equation}
where $T \in \mathcal{M}_{m^{\prime} \times m} (\mathbb{C})$. Then if a generator $\mathcal{L}$ takes the form~\eqref{eq:generator_GKSL} with operators $\hat{L}^{\prime}$ and Kossakowski matrix $\Lambda^{\prime}$, it takes the same form~\eqref{eq:generator_GKSL} with operators $\hat{L}$ and Kossakowski matrix $\Lambda$ given by~\footnote{Note that this transformation law is nothing but the change of basis of a sesquilinear form, which here is the (operator-valued) $L (\hat{\mathbf{A}},\hat{\mathbf{B}}) = \Lambda^{ab} \left[  \hat{B}_{b} \rd \hat{A}_{a}^{\dagger} - \frac{1}{2} \left\{ \hat{A}_{a}^{\dagger} \hat{B}_{b} , \rd \right\} \right]$  }
\begin{equation}
\label{eq:Kossakowski_transfo}
\Lambda = T^{\dagger} . \Lambda^{\prime} . T \, .
\end{equation}
In~\cite{Agredo:2025sas} the authors specifically refer to the Kossakowski matrix as the one obtained when considering the creation and annihilation operator basis $\hat{A}$ given in Eq.~\eqref{def:vec_R_A}. In contrast, previous cosmological studies, such as~\cite{Micheli:2025yux,Burgess:2025dwm}, consider a basis consisting of canonical pairs $(\vh_{1},\ph_{1}, \dots ,{v}_{d},\ph_{d})$.

With that application in mind we further reduce the generator by assuming that operators appearing in~\eqref{eq:generator_GKSL} are Hermitian. First, we decompose the Kossakowski matrix which is Hermitian into its real and imaginary parts
\begin{equation}
   \Lambda = 2\, \mathsf{D} + i 2\, \mathsf{F} \, , \quad \mathrm{with} \quad \mathsf{D} =  \frac{\Re \left( \Lambda \right)}{2} \quad \mathrm{and} \quad \mathsf{F} = \frac{\Im \left( \Lambda \right)}{2}  \, ,
\end{equation}
where $\mathsf{D}$ is real symmetric and $\mathsf{F}$ real antisymmetric. Inserting that decomposition in Eq.~\eqref{eq:generator_GKSL} and using that $\{\hat{L}_a\}$ are Hermitian operators we get
\begin{equation}
\label{eq:generator_GKSL_Hermitian}
\mathcal{L}_{\tau} \left[ \rd \right] = - i \frac{1}{2} H^{a b} \left[  \hat{L}_{a} \hat{L}_{b} , \rd \right] - \mathsf{D}^{ab} \left[\hat{L}_{b} , \left[ \hat{L}_{a} , \rd \right] \right] + i \mathsf{F}^{ab} \left[\hat{L}_{b} , \left\{ \hat{L}_{a} , \rd \right\} \right] \, .
\end{equation} 
This form is as general as Eq.~\eqref{eq:generator_GKSL} for Hermitian basis, where $\mathsf{D}$ and $\mathsf{F}$ are arbitrary real symmetric and antisymmetric matrices. We show in an example below that $\mathsf{D}$ encodes diffusion, while $\mathsf{F}$ encodes friction.

\subsubsection{Case of a single bosonic mode}

Eq.~\eqref{eq:generator_GKSL_Hermitian} is in fact more general than we need for the cosmological case. If we limit ourselves to states of the field that are not only Gaussian but also homogeneous and isotropic, i.e. inheriting the spacetime symmetries, then Ref.~\cite{Campo:2008ju} showed that the quantum state must have essentially the same form as the free dynamics: its density matrix factorises as a product of single mode density matrices as in Eq.~\eqref{eq:fact_rd} and the density matrices $\rd_{\mathrm{R}}$ and $\rd_{\mathrm{I}}$ have to be identical. This drastically simplifies the problem, the Hilbert space separates as  $H=\otimes_{\bm{k} \in \mathbb{R}^{3+}} \otimes_{s \in \{ \mathrm{R}, \mathrm{I} \}} H_{\bm{k},\mathrm{s}}$, and we only have to study the open dynamics of a single mode $\bm{k},\mathrm{s}$ instead of that of a field. We can thus obtain the most general open dynamics for this class of states by restricting Eq.~\eqref{eq:generator_GKSL_Hermitian} to a single pair $(\vh_{\bm{k},\mathrm{s}},\ph_{\bm{k},\mathrm{s}})$.
The matrices appearing are then $2 \times 2$ and we parametrise them, making the $\bm{k},\mathrm{s}$ dependence implicit, by
\begin{subequations}
\begin{align}
\label{eq:matrices_H_D_and_F}
 H & = \begin{pmatrix}
   \freq^2 & 2 \ck \\
  2 \ck & \mk  
\end{pmatrix}  \, , \\
\mathsf{D} & = \begin{pmatrix} \Dvv&\Dvp\\ \Dvp&\Dpp \end{pmatrix} \, , \\
\mathsf{F} & = \fk \Omega \quad \mathrm{with} \quad \Omega  = \begin{pmatrix} 0&1\\-1&0 \end{pmatrix} \, .
\end{align}
\end{subequations}
The Hamiltonian thus reads
\begin{equation}
\label{eq:Heff}
\hat{H}
 = \frac{1}{2} \hat{R}^{T}
H \hat{R}= \frac{1}{2}\Big[\,\mk\,\ph^{2} \;+\;  \freq^{2}\,\vh^{2}\,\Big]
\;+\; \ck\,\big\{\vh,\ph\big\}  \quad \mathrm{with} \quad \hat{R} = \left( \vh , \ph \right)^{T} \, .
\end{equation}
Notice that we defined $\hat{v}_{\bm k}$ and $\hat{\pi}_{\bm k}$ with the dimensions of $L^{3/2}$, and $\mk,\ck,\freq, \fk$ are dimensionless. This is the most general quadratic Hamiltonian,  and for simplicity, in the rest we restrict to $\mk > 0$. Note that linear terms absent from this Hamiltonian would only be relevant for the one-point functions that we have assumed to vanish. The master equation then reads
\begin{align}
\label{eq:master_general}
\frac{\mathcal{V}}{(2\pi)^{3}}\frac{\partial \rd}{\partial \tau}
&= - i\Big[\hat{H},\ \rd\Big]
\;-\;\Dvv\Big[ \vh,\big[ \vh,\rd\big]\Big]
\;-\;\Dpp\Big[\ph,\big[\ph,\rd\big]\Big]
\nonumber\\[2pt] &\hspace{1.2em}
\;-\;\Dvp\Big(\big[ \vh,[\ph,\rd]\big]+\big[\ph,[ \vh,\rd]\big]\Big)
\;-\;i\,\fk\Big(\big[ \vh,\{\ph,\rd\}\big] - \big[\ph,\{ \vh,\rd\}\big]\Big) ,
\end{align}
where the volume $\mathcal{V}$ comes from taking a time-derivative over the tensor product over all modes in which $\rd$ is contained. It assumes a discretisation, for instance $\bm{k} = \bm{n} \, 2 \pi/L$ with $\bm{n}\in \mathbb{Z}^{3}$ so that $\mathcal{V} =L^3$ and $\delta (\bm{k} - \bm{k}^{\prime}) = \mathrm{lim}_{L \to + \infty} \delta_{\bm{k},\bm{k}^{\prime}} \, \mathcal{V} / (2 \pi)^3$. Then one can check that both left and right-hand sides have the dimension of a volume when all kernels and functions $\Dvv,\Dpp,\Dvp,\fk,\ck,\mk,\freq$ are real and dimensionless. These are a priori arbitrary functions of $\eta$ and $k$. To recover the case studied in~\cite{Micheli:2025yux}, we set the Hamiltonian to the de Sitter case $\mk=1$, $ \freq^{2}=\freq^{2}_{\mathrm{dS}}$, $\ck=0$, and limit diffusion to momentum only taking $\Dpp=\Dvp=\fk=0$ and $\Dvv=\mathfrak{F}_{\bm k}$. Eq.~\eqref{eq:master_general} then gives back Eq.~(24) of~\cite{Micheli:2025yux}. The functions entering this equation have a transparent meaning.
\begin{itemize}
\item $\Dvv$, $\Dpp$ and $\Dvp$ encode diffusion. They add incoherent noise to the fluctuations of, respectively, the momentum, position and their correlation.  Ref.~\cite{Micheli:2025yux} was only considering momentum diffusion.
\item $\fk$ encodes the effect of friction/dissipation. It damps the fluctuations of all components.
\item $\mk,\ \freq,\ \ck$ encode the unitary dynamics where $\mk$ is a mass and $\freq$ a frequency. In practice they are split between the bare Hamiltonian and additional terms (``Lamb-shift'') that come from the interactions with the environment sector, Eq.~\eqref{eq:Heff}. In principle all coefficients are affected by the interactions.
\end{itemize}

Note that so far we only have imposed necessary conditions for Eq.~\eqref{eq:master_general} to preserve the trace and Hermiticity of an initial density matrix $\rd$. These are not the only requirements for a density matrix to be a physical state and we discuss further ones in Sec.~\ref{sec:physical_conditions}. Until then, we will derive equations that apply generically for a dynamics of the form~\eqref{eq:master_general}. 

\subsubsection{Dynamics of the covariance matrix}

We map the evolution of $\rd (\tau)$ given in Eq.~\eqref{eq:master_general} on the evolution of expectation values of operators in this state by differentiating $\langle \hat{O} \rangle = \mathrm{Tr} (\hat{O} \rd (\tau))$ with respect to $\tau$ and using the identities for two arbitrary operators $\hat{X},\hat{Y}$ (note the pattern where the innermost operator becomes the outermost one)
\begin{subequations}
\begin{align}
\mathrm{Tr} \left( \hat{O} \left[ \hat{X} , \rd \left(\tau \right)\right]  \right) & = \left \langle \left[ \hat{O} , \hat{X} \right] \right \rangle \, , \\ 
\mathrm{Tr} \left( \hat{O} \left[ \hat{X} , \left[ \hat{Y} , \rd \left(\tau \right)\right]  \right] \right) & = \left \langle \left[ \left[ \hat{O} , \hat{X} \right], \hat{Y} \right]  \right \rangle \, , \\ 
\mathrm{Tr} \left( \hat{O} \left[ \hat{X} , \left\{ \hat{Y} , \rd \left(\tau \right)\right\}  \right] \right) & = \left \langle \left\{ \left[ \hat{O} , \hat{X} \right], \hat{Y} \right\}  \right \rangle \, .
\end{align}
\end{subequations}
We have
\begin{align}
\label{eq:ev_operator_general}
\begin{split}
\frac{\mathcal{V}}{(2\pi)^3} & 
\frac{\dd \langle \hat{O} \rangle}{\dd \tau}
 = - i \left \langle \left[ \hat{O} , \hat{H}  \right] \right \rangle
- \Dvv \left \langle \left[ \left[ \hat{O} , \vh \right], \vh \right]  \right \rangle - \Dpp
\left \langle \left[ \left[ \hat{O} , \ph \right], \ph \right]  \right \rangle \\
- &  \Dvp \left( \, \left \langle \left[ \left[ \hat{O} , \vh \right], \ph \right]  \right \rangle + \left \langle \left[ \left[ \hat{O} , \ph \right], \vh \right]  \right \rangle \, \right) - i \, \fk \left( \left \langle \left\{ \left[ \hat{O} , \vh \right], \ph \right\}  \right \rangle - \left \langle \left\{ \left[ \hat{O} , \ph \right], \vh \right\}  \right \rangle \, \right) \, .
\end{split}
\end{align}
We can then use these equations to derive the evolution of the covariance matrix elements which completely describe the state of the quantum mode. Here one might be concerned that in our application case we are dealing with modes of a field such that the commutation relation may yield some infinities. This can be explicitly shown not to be an issue by introducing the volume factors of Sec.~\ref{sec:short_cosmo} and showing that they drop out of the transport equations. Explicitly, applying Eq.~\eqref{eq:ev_operator_general} to $\hat O =\vh_{\bm{k}, \mathrm{s}} \vh_{\bm{k}^{\prime}, \mathrm{s}^{\prime}},\{\vh_{\bm{k}, \mathrm{s}},\ph_{\bm{k}^{\prime}, \mathrm{s}^{\prime}}\},\ph_{\bm{k}, \mathrm{s}} \ph_{\bm{k}^{\prime}, \mathrm{s}^{\prime}}$, and using Eqs.~\eqref{def:cov_components},  we get expectation values of the type
\begin{equation}
\left \langle \left[ \vh_{\bm{k}, \mathrm{s}} \vh_{\bm{k}^{\prime}, \mathrm{s}^{\prime}} , \hat{H}_{\bm{k}, \mathrm{s}} \right] \right \rangle = i \left[ \mk \cov_{12} (k)+2q \cov_{11}(k) \right]\delta_{\mathrm{s},\mathrm{s}^{\prime}} \delta \left( \bm{k} - \bm{k}^{\prime} \right) \frac{\mathcal{V}}{(2 \pi)^3} \, ,
\end{equation}
where $\hat{H}_{\bm{k}, \mathrm{s}}$ is the Hamiltonian~\eqref{eq:Heff} for the pair  $(\vh_{\bm{k},\mathrm{s}},\ph_{\bm{k},\mathrm{s}})$ and the resulting equations only depend on the $\bm{k},\mathrm{s}$ sector. These give the generalisation of Eqs.~(28) of~\cite{Micheli:2025yux}
\begin{align}
\begin{split}
\label{eq:transport}
\frac{\dd \cov_{11}}{\dd \tau} &=  2\mk\,\cov_{12} + 4 \ck \cov_{11} -  4 \fk \cov_{11} + 4\Dpp , \\
\frac{\dd \cov_{12}}{\dd \tau} &= - \freq^2 \,\cov_{11} + \mk\,\cov_{22} - 4\fk \cov_{12} - 4\Dvp \, , \\
\frac{\dd \cov_{22}}{\dd \tau} &= - 2\freq^2\,\cov_{12} - 4 \ck \cov_{22} -  4 \fk \cov_{22} + 4\Dvv \, 
\end{split}
\end{align}
where the volume factors and Dirac delta dropped out, and we again made the $\bm{k},\mathrm{s}$ dependence implicit. These transport equations can be written as a differential equation over the covariance matrix defined in Eq.~\eqref{def:cov}
\begin{equation}
\label{eq:transport_matrix}
\partial_{\tau} \cov =  \Omega H \, \cov + \cov \, \left(  \Omega H \right)^{T} - 4 \fk \, \cov + \Ck  \, ,
\end{equation}
with 
\begin{equation}
\label{def:matrix_C}
\Ck   = \begin{pmatrix} 4\Dpp & - 4\Dvp\\ - 4\Dvp & 4\Dvv\end{pmatrix} = - 4\,\Omega\mathsf{D}\Omega \, .
\end{equation}
Let us describe the effect of the different terms entering Eq.~\eqref{eq:transport_matrix}. First it has a unitary term  $ \Omega H$, where $H$ is the most generic quadratic Hamiltonian. Second, it has a diffusion matrix $\mathsf{D}$. Third, the term $\fk \geq 0$ acts as friction: if time-independent, it exponentially damps all fluctuations. Friction can be packaged with the unitary piece in a single matrix $A$ describing the full homogeneous part of the evolution, i.e., all the terms linear in $\sigma$
\begin{equation}
\label{eq:Asplit}
A = \Omega H - 2\fk\,\mathrm{Id} = A_{\rm h} - 2\fk\,\mathrm{Id} \, ,
\end{equation}
where the unitary contribution is the traceless part $A_{\rm h}$ and the friction comes from the trace part $\Tr A = - 4\fk$. The trace of the unitary part vanishes because $\Omega$ is antisymmetric, $H$ symmetric and using the cyclicity of the trace.

Both for numerical computation and general insight purposes, it is useful to compute the evolution of the determinant of $\cov$ directly. We use Jacobi's formula $\partial_{\tau} (\det\cov)=\det\cov\,\Tr(\cov^{-1}\partial_{\tau} \cov)$ where the right-hand side is given by the matrix differential equation~\eqref{eq:transport_matrix}. We have
\begin{equation}
\label{eq:purity_transport}
\frac{\dd \det \cov}{\dd \tau} = 4\,\Tr\!\left[\mathsf{D}\,\cov\right] - 8 \fk \, \det \cov \, .
\end{equation}
To get the right-hand side, first notice that $\Tr\!\big[ \cov^{-1}(A\cov+\cov A^{T})\big]=2\Tr A = - 8 \fk$ which shows explicitly that the unitary part does not contribute to the purity's evolution. Second, one can check explicitly that for a $2 \times 2$ matrix $M$, we have $\mathrm{det} (M) M^{-1} = - \Omega M^{T} \Omega$ so, since $\cov$ is symmetric, $\mathrm{det} (\cov)\mathrm{Tr} [ \cov^{-1} \Ck  ] = 4 \mathrm{Tr} [\mathsf{D} \cov ]$.

When the solution of Eq.~\eqref{eq:transport_matrix} is a physical covariance matrix, Eq.~\eqref{def:purity} relates its determinant to the purity $\det \cov = \pur^{-1}$. Thus Eq.~\eqref{eq:purity_transport} should be read as a transport equation for the purity. It generalises Eq.~(29) of~\cite{Micheli:2025yux} which is recovered for $\Dpp=\Dvp=\fk=0$. We can then interpret the different terms in the equation. The friction $\fk \geq 0$ tends to ``purify" the state by reducing $\pur^{-1}$ and so increasing the purity. For the state to remain physical, we must have $\pur\leq 1$ so that increase must be counteracted by the diffusion term~$\mathsf{D}$. The required quantitative trade-off appears below in the form of positivity conditions. In the rest we make the time-dependence of $\Jk$ implicit.

\subsubsection{State-of-the-art}

Before solving the dynamics we briefly describe what we believe is new in our presentation above. Gorini, Kossakowski, Sudarshan and Lindblad have shown in~\cite{Lindblad:1975ef,Gorini:1975nb} that the most general linear generator of a map $\Phi_{\tau,\tau^{\prime}}$ that is completely positive, see Sec.~\ref{sec:physical_conditions}, and forms a semi-group i.e. $\Phi_{\tau,\tau^{\prime}} \circ \Phi_{\tau^{\prime},\tau^{\prime \prime}}=\Phi_{\tau,\tau^{\prime \prime}}$, over a finite-dimensional Hilbert space (and some regularity assumptions) is of the form~\eqref{eq:generator_GKSL} with time-independent coefficients. The case we consider here differs in several ways. First, as mentioned below Eq.~\eqref{eq:generator_GKSL}, we consider bosonic modes whose Fock space is infinite dimensional and, in general, in the infinite dimensional case completely positive semi-groups admit other generators~\cite{Siemon:2017nlx}. However, if we restrict to dynamics that preserve Gaussian states, then Ref.~\cite{Poletti:2022zvz} does show that the most general completely-positive semi-group admits a generator of the GKSL-form~\eqref{eq:generator_GKSL} with time-independent coefficients. While we also want to consider dynamics preserving Gaussian states, we must consider generators with time-dependent coefficients as these naturally emerge in the inflationary context~\cite{Burgess:2025dwm}. Thus we cannot directly use results in the literature to claim~\eqref{eq:generator_GKSL} gives the most general completely-positive dynamics preserving Gaussian states. To show that the generator~\eqref{eq:generator_GKSL}, or equivalently~\eqref{eq:quadratic_generator}, is still quite generic, we demonstrated in Appendix~\ref{app:general_generator} that it is the most general generator which is time-local and quadratic in the bosonic canonical operators. The quadraticity assumption guarantees that the induced evolution preserves Gaussian states. Note that this purely algebraic result does not require the evolution to be completely positive, so that the coefficients of our Eq.~\eqref{eq:quadratic_generator} are time-dependent and arbitrary. In Sec.~\ref{sec:physical_conditions} below we will impose positivity requirements on the evolution that will translate into constraints on these coefficients. Finally, while we believe the result of Appendix~\ref{app:general_generator} is new, the algebraic manipulations presented in this section to recast Eq.~\eqref{eq:quadratic_generator} in the GKSL-form~\eqref{eq:generator_GKSL} are standard, see for instance~\cite{Gorini:1975nb,Manzano:2020yyw}.

\subsection{Solving the dynamics}
\label{sec:exact_sol}

We can obtain a solution of Eq.~\eqref{eq:transport_matrix} of the same form as that in the restricted case of~\cite{Micheli:2025yux}. This equation is a differential Lyapunov equation~\cite{behrSolutionFormulasDifferential2019,gajicLyapunovMatrixEquation1995} whose solutions are known. Since this formalism is not common in physics, we give a detailed derivation of these solutions in Appendix~\ref{app:exact_sol}. Starting from a matrix $\cov \left(\tau_{0} \right) =\cov_{0}$ at $\tau_{0}$, the solution of the transport equations at any time $\tau \geq \tau_{0}$ is
\begin{align}
\label{eq:exact_sol_gamma}
\cov_{\tau_0, \cov_{0}} \left(\tau \right) =  e^{- 4 \Fk (\tau , \tau_{0})}\, \cov_{\tau_0, \cov_{0}}^{\mathrm{u}} \left(\tau \right)  + \bar{\cov} \left(\tau , \tau_{0} \right) \, ,
\end{align}
with
\begin{subequations}
\begin{align}
\label{def:cov_u}
\cov_{\tau_0, \cov_{0}}^{\mathrm{u}} \left(\tau \right) & = \Phi \left(\tau , \tau_{0} \right) \cov_{0}\, \Phi^{T} \left(\tau , \tau_{0} \right) \, , \\
\label{def:bar_cov}
\bar{\cov} \left(\tau , \tau_{0} \right) & = \int_{\tau_{0}}^{\tau} \; e^{-4 \Fk(\tau , \tau^{\prime})} \!\dd\tau^{\prime}\,
\Phi(\tau,\tau^{\prime})\,C(\tau^{\prime})\,\Phi^{T}(\tau,\tau^{\prime}) \, , \\
\label{def:integ_friction}
\Fk \left(\tau , \tau^{\prime} \right) & = \int_{\tau^{\prime}}^{\tau}\fk(u)\,\dd u \, ,
\end{align}
\end{subequations}
where $\Phi$ is the state-transition matrix~\cite{brockettFiniteDimensionalLinear2015} defined point-wise at each $\tau^{\prime}$ as the solution of
\begin{equation}
\label{eq:diff_eq_state_transition}
\frac{\mathrm{d} \Phi(\tau,\tau^{\prime})}{\mathrm{d}\tau} = \Omega H \left( \tau \right) \Phi(\tau,\tau^{\prime}) \, ,
\end{equation}
for all $\tau \geq \tau^{\prime}$ such that $ \Phi(\tau^{\prime},\tau^{\prime}) = I_2$, and $\cov^{\mathrm{u}}_{\tau_0,\cov_0}$ is the covariance matrix obtained from $\cov_0$ by the unitary evolution under $\hat H$ alone. The state-transition matrix encodes the unitary evolution and we discuss in detail its construction in Sec.~\ref{sec:state_transition} just below. Eq.~\eqref{eq:exact_sol_gamma} separates the effects of friction and diffusion. To make their effect easier to understand, we study how they affect the fluctuations in a quadrature.
Consider a quadrature $\hat{e} = e_1 \vh  +e_2\ph$. Denoting $\vec e = (e_1,e_2) \in\mathbb R^2$ one can check that
\begin{equation}
\label{eq:evo_quadrature}
\left \langle  \hat{e}^{2} \right \rangle = \frac{1}{2} \vec e^{\,\,T} \, \cov\,\vec e = e^{-4\Fk(\tau,\tau_0)} \left \langle  \hat{e}^{2} \right \rangle_{\mathrm u} + \frac{ \vec e^{\,\,T} \, \bar{\cov}\,\vec e }{2}\, ,
\end{equation}
where $\left \langle  \hat{e}^{2} \right \rangle_{\mathrm u}$ denotes the fluctuations under the unitary evolution and we omitted the overall volume factor. From Eq.~\eqref{eq:evo_quadrature}, we see that friction rescales the unitary solution by $e^{-4\Fk(\tau,\tau_0)}$: it suppresses all fluctuations when the accumulated friction $\Fk(\tau,\tau_0)$ is positive, which is the typically expected case, and amplifies them when it is negative. On the other hand, diffusion adds the term $\bar{\cov}$ to the covariance. We show in Sec.~\ref{sec:positivity} that, under a weak physicality requirement for the dynamics between any two times (P-divisibility), the matrix $\bar\cov$ is positive semi-definite $\bar{\cov} \succeq 0$ i.e. $\forall \vec{e} \, , \vec{e}^{\,\,T} \,\bar{\cov} \,\vec e \geq 0$: diffusion increases the fluctuations.

\subsubsection{State-transition and fundamental matrices}
\label{sec:state_transition}

We introduced in Eq.~\eqref{eq:exact_sol_gamma} the state-transition matrix $\Phi$ to solve the unitary evolution. We here discuss its meaning and construction. A first way to understand the state-transition matrix is to realise it is a Green's function of the covariance matrix dynamics~\eqref{eq:transport_matrix} in the unitary case. Since demonstrating it requires recasting the equation in a more common form to be understood, we relegate that discussion to Appendix~\ref{app:exact_sol}. A second approach is to show it is exactly what its name suggests: it is the map giving the unitary evolution from some time $\tau^{\prime}$ to a later time $\tau$. To see this, 
first consider Hamilton's equations associated to $\hat{H}$
\begin{equation}
\label{eq:diff_eq_unitary_matrix}
\frac{\mathrm{d} \vec{R}}{\mathrm{d}\tau} = \Omega H \left( \tau \right) \vec{R}  \, ,
\end{equation}
where $\vec{R} = ( v , \pi )^{T}$. Note that since the Hamiltonian is quadratic, this equation matches the Heisenberg equation over $\hat{\vec{R}} = ( \vh , \ph )^{T} $. Then one can check from Eq.~\eqref{eq:diff_eq_state_transition} that for any solution $\vec{R}$ of Eq.~\eqref{eq:diff_eq_unitary_matrix}, we have
\begin{equation}
\label{eq:phi_transition}
\forall \tau \geq \tau^{\prime} \, , \quad
\vec{R} \left( \tau \right) = \Phi  \left(\tau,\tau^{\prime}\right) \vec{R} \left( \tau^{\prime} \right) \, .
\end{equation}
This gives an intuitive way of constructing the state-transition matrix. Consider a fixed reference time $\tau_{\mathrm{in}}$ in the far past. All solutions of Eq.~\eqref{eq:diff_eq_unitary_matrix} with initial conditions at $\tau_{\mathrm{in}}$ can be expressed as a linear combination of two reference, linearly independent solutions $\vec{R}_{1/2} = (v_{1/2},\pi_{1/2})^T$. Mathematically
\begin{equation}
\label{eq:S_evo}
\vec{R}(\tau) = \lambda_1 \vec{R}_{1}(\tau)  + \lambda_2 \vec{R}_{2}(\tau)= \begin{pmatrix} \vec{R}_{1}(\tau) & \vec{R}_{2}(\tau) \end{pmatrix} \begin{pmatrix}
\lambda_1 \\
\lambda_2
\end{pmatrix}  = S_{\tau_{\mathrm{in}}} (\tau) \begin{pmatrix}
\lambda_1 \\
\lambda_2
\end{pmatrix} \, ,
\end{equation}
where $\lambda_i$ are determined by the initial conditions  $\vec{R}(\tau_{\mathrm{in}})$ and the last equality defines $S_{\tau_{\mathrm{in}}}$. Choosing two linearly independent initial conditions $\vec{R}_{1}(\tau_{\mathrm{in}})$ and $\vec{R}_{2}(\tau_{\mathrm{in}})$ corresponds to $\det S_{\tau_{\mathrm{in}}} (\tau_{\mathrm{in}}) \neq 0$ and such a matrix is called a fundamental matrix of Eq.~\eqref{eq:diff_eq_state_transition}. One can check that it is a solution of Eq.~\eqref{eq:diff_eq_state_transition} for $\tau^{\prime} =\tau_{\mathrm{in}}$ with initial conditions $\det S_{\tau_{\mathrm{in}}} \neq 0$ i.e. any invertible matrix, and that the dynamics preserves the determinant $ \dd \qty(\det S_{\tau_{\mathrm{in}}}) / \dd \tau = 0$; $S_{\tau_{\mathrm{in}}}$ is invertible at all times\footnote{
In general $S_{\tau_{\mathrm{in}}}(\tau) \neq \exp ( \int_{\tau_{\mathrm{in}}}^{\tau}  \Omega H  (x) \mathrm{d}x )$ because the Hamiltonian does not generally commute with itself at different times $[H (x),H (y)]$. As a result $S^{-1}(\tau) \neq \exp ( - \int_{\tau_{\mathrm{in}}}^{\tau} \Omega H  (x) \mathrm{d}x )$  and $\Phi (\tau, \tau^{\prime}) \neq \exp ( \int_{\tau^{\prime}}^{\tau}  \Omega H  (x) \mathrm{d}x ) $ 
}. Then the evolution from $\tau^{\prime} \geq \tau_{\mathrm{in}}$ to $\tau$ is given by first going backwards from $\tau^{\prime}$ to $\tau_{\mathrm{in}}$, then forwards to $\tau$. In equations
\begin{equation}
\label{eq:transition_matrix}
\Phi  \left(\tau,\tau^{\prime}\right) = S_{\tau_{\mathrm{in}}} \left( \tau \right) S^{-1}_{\tau_{\mathrm{in}}} \left( \tau^{\prime} \right) \, ,
\end{equation}
where we can check that the above expression does satisfy Eq.~\eqref{eq:diff_eq_state_transition} with appropriate initial conditions for any $\tau \geq \tau^{\prime} \geq \tau_{\mathrm{in}}$. While Eq.~\eqref{eq:transition_matrix} gives a transition matrix that implicitly depends on $\tau_{\mathrm{in}}$, for practical purposes we will think of $\tau_{\mathrm{in}} \to - \infty$. Moreover, while there is no unique fundamental matrix since it depends on the choice of solution basis, one can check that any choice of $S_{\tau_{\mathrm{in}}}$ leads to the same transition matrix via the above formula. We can thus choose, without loss of generality, a fundamental matrix with convenient properties in order to make the computations easier. In the rest of this article, we will thus consider a fundamental matrix that is initially orthogonal\footnote{This choice is motivated because we later pick a vacuum initial state. If we start from a different initial state, a different initial condition for the fundamental matrix might be more convenient.} $S_{\tau_{\mathrm{in}}} (\tau_{\mathrm{in}}) S_{\tau_{\mathrm{in}}}^{T} (\tau_{\mathrm{in}}) = I_2$ and with a negative determinant
\begin{equation}
\label{eq:det_funda_mat}
   \det  S_{\tau_{\mathrm{in}}} = -1 \, .
\end{equation}
The minus sign is chosen to match directly standard cosmology computations later. While the determinant condition is preserved by the evolution, the orthogonality condition is not in general. 

We close this section by pointing out a useful property of the transition matrix. Since Eq.~\eqref{eq:diff_eq_unitary_matrix} is also the quantum Heisenberg equation, Eq.~\eqref{eq:phi_transition} implies that $\Phi_{\mathrm{in}}$ maps canonically conjugated pairs to canonically conjugated pairs. Mathematically, $\Phi_{\mathrm{in}}$ is symplectic i.e.
\begin{equation}
\label{eq:phi_symplectic}
\Phi_{\mathrm{in}}  \left(\tau,\tau^{\prime}\right) \Omega \Phi_{\mathrm{in}}^{T}  \left(\tau,\tau^{\prime}\right)= \Omega \, .
\end{equation}
To derive this result, define the left-hand side of the equation to be $X(\tau,\tau^{\prime}) = \Phi_{\mathrm{in}}  \left(\tau,\tau^{\prime}\right) \Omega \Phi_{\mathrm{in}}^{T}  \left(\tau,\tau^{\prime}\right)$ then check that it satisfies the differential equation at fixed $\tau^{\prime}$
\begin{equation}
\frac{\mathrm{d} X}{\mathrm{d}\tau} =  \Omega H  X - X H \Omega \, ,
\end{equation}
with initial condition $ X(\tau^{\prime},\tau^{\prime}) = \Omega$. A constant $\Omega$ also solves the equation with the same initial condition and uniqueness of the solution gives Eq.~\eqref{eq:phi_symplectic}. 

\subsubsection{Explicit form}

To prepare practical computations in the cosmology case in Sec.~\ref{sec:inflation} and connect with previous works, 
we now write down explicit formulas for the components of the covariance matrix and its determinant. We show that the form of the solutions used in our previous work~\cite{Micheli:2025yux} and derived by~\cite{Martin:2018zbe} directly generalises. To obtain these expressions, 
we need to get explicit expressions for the fundamental and transition matrices. 

A fundamental matrix is built from a basis of solutions of Hamilton's equations~\eqref{eq:diff_eq_unitary_matrix} by Eq.~\eqref{eq:S_evo}. We write
\begin{equation}
S_{\tau_{\mathrm{in}}} (\tau) = ( \vec{R}_{1}(\tau) , \vec{R}_{2}(\tau) ) = \begin{pmatrix}
  v_1 (\tau) &  v_2 (\tau) \\
  \pi_1 (\tau) &  \pi_2 (\tau) 
\end{pmatrix} = \begin{pmatrix}
\vec{v} \left( \tau \right)  \\
\vec{\pi} \left( \tau \right) 
\end{pmatrix} \, .
\end{equation}For the Hamiltonian~\eqref{eq:Heff}, a general solution $\vec{R} = (v , \pi)$ satisfies
\begin{equation}
\label{def:mode_equation}
\partial_{\tau}^2 v - \partial_{\tau} \ln (\mk) \partial_{\tau} v + \left[ \mk \freq^2 - 2 \partial_{\tau} \ck + 2 \ck \partial_{\tau} \ln (\mk) - 4 \ck^2  \right]  v = 0 \, ,
\end{equation}
with $\pi$ given by
\begin{equation}
   \pi(\tau)  = D_{\tau} v  \, ,
\end{equation}
where we defined the operator
\begin{equation}
\label{def:deriv_D}
D_{x} f = \frac{\partial_{x} f - 2 \ck (x) f}{\mk (x)} \, .
\end{equation}
Note that the argument of $\mk$ and $\ck$ is that which enters the operator, while the function $f$ can have several arguments, such as $\tau$ and $\tau^{\prime}$ below. That guarantees that these operators commute $D_{\tau^{\prime}} D_{\tau} = D_{\tau} D_{\tau^{\prime}} $ like a standard derivative. However, note that $D_x$ does not satisfy the usual product rule because of $\ck$ i.e. $D_{x} (fg) \neq D_{x} (f)g + f D_{x} (g)$. Eq.~\eqref{def:mode_equation} is the generalisation of the mode equation~\eqref{eq:mode_free} to the Hamiltonian~\eqref{eq:Heff}. To build the fundamental matrix, 
we need to consider two such solutions $\vec{R}_i$ with initial conditions taken at $\tau_{\mathrm{in}}$. Since Eq.~\eqref{def:mode_equation} is real, we can pick these two solutions real and package them into a complex mode function
\begin{equation}
u  = v_1 + i \, v_2 \, .
\end{equation} 
We can then construct a fundamental matrix $S_{\tau_\mathrm{in}}$ using this mode function by
\begin{equation}
\label{eq:fund_mat_mode_func}
   S_{\tau_{\mathrm{in}}} = \begin{pmatrix}
      \Re u & \Im u \\
      D_\tau \Re u & D_\tau  \Im u
   \end{pmatrix} \equiv \begin{pmatrix}
      \Re \vec{U} & \Im \vec{U} 
   \end{pmatrix} \quad \mathrm{with} \quad \vec{U} = \begin{pmatrix}
      u \\
      D_{\tau} u
   \end{pmatrix} \, .
\end{equation}
The initial conditions are then fixed by that of the mode function, and the fundamental matrix is then fully fixed by Eq.~\eqref{eq:fund_mat_mode_func}. In particular the requirement that $\det S_{\tau_{\mathrm{in}}} =-1$ corresponds to
\begin{equation}
\label{eq:ini_mode_func}
\Re u  D_\tau  \Im u - \Im u  D_\tau \Re u = \Im \left[ u^{\star} D_\tau u \right] = - 1 \, .
\end{equation}
Similarly, its inverse reads
\begin{equation}
S_{\tau_{\mathrm{in}}}^{-1} =  \begin{pmatrix}
     - D_\tau  \Im u  &   \Im u \\
      D_\tau \Re u & - \Re u
   \end{pmatrix} \, ,
\end{equation}
where we used Eq.~\eqref{eq:det_funda_mat}. The components of the transition matrix can then be computed in terms of the mode function as well. We have
\begin{equation}
\label{eq:phi_mode_func}
\Phi_{\tau_\mathrm{in}} \left( \tau , \tau^{\prime} \right) = \begin{pmatrix}
   - D_{\tau^{\prime}}  \phiGrin &  \phiGrin  \\
   - D_{\tau^{\prime}} D_{\tau} \phiGrin & D_{\tau}   \phiGrin
\end{pmatrix} \, ,
\end{equation}
where we defined the function
\begin{equation}
\phiGrin \left( \tau , \tau^{\prime} \right) = \Im \left[ u^{\star}\left(\tau \right) u\left(\tau^{\prime} \right) \right] \, .
\end{equation}
One can check that $\Theta (\tau - \tau^{\prime}) \phiGrin \left( \tau , \tau^{\prime} \right) / \mk ( \tau^{\prime} )$ is a retarded Green's function of the mode equation~\eqref{def:mode_equation}.

We can now compute the elements of the covariance matrix from Eq.~\eqref{eq:exact_sol_gamma}. For that we are going to make two further assumptions. First, we can always choose $\tau_0= \tau_{\mathrm{in}}$ the initial time $\tau_0$ to match the time $\tau_{\mathrm{in}}$ at which we defined the initial conditions of the fundamental matrix. Second, we assume that the mode is initially in the vacuum state, so that $\cov_0 = I_2$. This assumption will be justified in the cosmological context below. Then one can check that, thanks to our initial orthogonality assumption, the covariance matrix under the unitary evolution simplifies to $\cov^{\mathrm{u}} (\tau) = S_{\tau_0} (\tau) S_{\tau_0}^{T}  (\tau)$, and the full solution reads
\begin{subequations}
\label{eq:components_cov}
\begin{align}
\cov_{11} & = e^{- 4 \Fk (\tau , \tau_{0})} \lvert u \rvert^2  + \mathcal I_k   \, , \\
\cov_{12} & = e^{- 4 \Fk (\tau , \tau_{0})} \Re \left( u^{\star} D_{\tau} u \right) + \mathcal J_k \, , \\
\cov_{22} & = e^{- 4 \Fk (\tau , \tau_{0})} \lvert D_{\tau} u \rvert^2 + \mathcal K_k \, ,
\end{align}
\end{subequations}
with the integrals 
\begin{subequations}
\begin{align}
\mathcal I_k & =   4 \int_{\tau_{0}}^{\tau}  e^{-4  \Fk (\tau , \tau^{\prime})} \left[ \Dvv (\tau^{\prime})\, \phiGr^{2}+2\Dvp (\tau^{\prime})\,  \phiGr D_{\tau^{\prime}}  \phiGr +\Dpp (\tau^{\prime})\, \left( D_{\tau^{\prime}}  \phiGr \right)^{2} \right]\dd \tau^{\prime}  \, , \\
 \mathcal J_k & = 4 \int_{\tau_{0}}^{\tau}   e^{-4  \Fk (\tau , \tau^{\prime})} \left[ \Dvv  (\tau^{\prime})\phiGr \,D_{\tau}   \phiGr  + \Dvp (\tau^{\prime}) \left( D_{\tau}   \phiGr \, D_{\tau^{\prime}}  \phiGr + \phiGr \, D_{\tau^{\prime}} D_{\tau} \phiGr \right) \right. \notag \\
& \hspace{8cm}
\left.
 +\Dpp (\tau^{\prime}) D_{\tau^{\prime}} D_{\tau} \phiGr \, D_{\tau^{\prime}}  \phiGr \right]\dd \tau^{\prime} \, , \\
\mathcal K_k & = 4 \int_{\tau_{0}}^{\tau} e^{-4  \Fk (\tau , \tau^{\prime})} \left[ \Dvv(\tau^{\prime})\, \left(D_{\tau}   \phiGr \right)^{2}+2\Dvp(\tau^{\prime})\,D_{\tau}   \phiGr D_{\tau^{\prime}} D_{\tau} \phiGr +\Dpp(\tau^{\prime})\, \left(D_{\tau^{\prime}} D_{\tau} \phiGr \right)^{2} \right]\dd \tau^{\prime}  \, .
\end{align}
\end{subequations}
These expressions generalise those of~\cite{Micheli:2025yux} which are recovered in the absence of friction $\fk=0$, with noise only on the momentum $\Dpp=\Dvp=0$ and for a pure de Sitter background unitary dynamics $\freq^2 = 1 - 2/\tau^2$, $\mk=1$ and $\ck =0$. The first terms in Eqs.~\eqref{eq:components_cov} correspond to the unitary dynamics with friction and the second ones to the effect of the noise.

Finally we take a slightly different approach to get an expression for the purity. For that purpose, 
it is more convenient to factorise out the part that gives the evolution without diffusion in both terms in~\eqref{eq:exact_sol_gamma} and write
\begin{equation}
\label{eq:exact_sol_gamma_fact}
\cov = e^{-4 \Fk (\tau , \tau_0)} S_{ \tau_0} \left(I_2 + \matB \right) S_{ \tau_0}^{T} \, ,
\end{equation}
with 
\begin{equation}
\label{def:matB}
\matB (\tau)=\int_{\tau_0}^{\tau} e^{ 4 \Fk (\tau^{\prime} ;  \tau_0)} \intB(\tau^{\prime}) \dd\tau^{\prime} \quad \mathrm{with} \quad \intB(\tau) = S_{ \tau_0}^{-1} (\tau) \Ck (\tau) \left(S_{ \tau_0}^{-1}\right)^{T} (\tau) \, .
\end{equation}
Note that $\tau$ never appears as an argument in the integrand. This allows us to then use that $\det S_{ \tau_0} = - 1$ to get
\begin{equation}
\pur^{-1}=\det\cov = e^{- 8 \Fk (\tau ,  \tau_0) } \det \left(I_2 + \matB \right) \, .
\end{equation}
To get an expression similar to that of~\cite{Micheli:2025yux} in terms of two integrals, 
we use that for the 
$2\times2$ matrix $I_2 + B $ we have $\det (I_2 + \matB )=1+\Tr \matB+\det \matB $ and decompose $B$ into trace and traceless parts
\begin{equation}
\matB = \mathcal{L}_{k} \, I_2 + \begin{pmatrix}
  \Re \mathcal{M}_k & \Im \mathcal{M}_k \\
   \Im \mathcal{M}_k & - \Re \mathcal{M}_k
   \end{pmatrix} \, ,
\end{equation}
with $\mathcal{L}_{k} = \Tr(B)/2$ and $\mathcal{M}_k = \frac{1}{2} (\matB_{11}-\matB_{22}) + i \matB_{12}$, so that $\det B=\mathcal L_k^2-|\mathcal M_k|^2$. This gives 
\begin{equation}
\label{eq:purity_exact_gen}
\pur^{-1} = e^{-8 \Fk (\tau , \tau_0) }\Big[\,1+2\mathcal L_k+\mathcal L_k^{2}-\big|\mathcal M_k\big|^{2}\,\Big] \, ,
\end{equation}
which is exactly the form found in~\cite{Micheli:2025yux} where the integrals $\mathcal{L}_k$ and $\mathcal{M}_k$ must now be generalised. First to compute explicitly $\mathcal L_k$, 
note that $\Tr [ S_{ \tau_0}^{-1} \Ck  \left(S_{ \tau_0}^{-1}\right)^{T}] = \Tr [ (\cov^{\mathrm{u}})^{-1} \Ck ] = 4 \Tr [ \mathsf{D} \cov^{\mathrm{u}}]$ using the same manipulation inside the trace as in Eq.~\eqref{eq:purity_transport} and $\det  \cov^{\mathrm{u}} =1$. We then have straightforwardly
\begin{align}
\begin{split}
\label{eq:L_gen}
\mathcal L_k & = 2 \int_{\tau_0}^{\tau} e^{4 \Fk (\tau^{\prime} ,  \tau_0)} 
\Tr \left[ \mathsf{D} \left( \tau^{\prime} \right) \cov^{\mathrm{u}} \left( \tau^{\prime} \right) \right] \dd\tau^{\prime} \, , \\
& = 2 \int_{\tau_0}^{\tau} e^{4 \Fk (\tau^{\prime} ,  \tau_0)} 
\left[\Dvv (\tau^{\prime})  \,\big|u\big|^{2} + \Dpp (\tau^{\prime})  \, \big|D_{\tau^{\prime}} u \big|^{2} + 2 \Dvp (\tau^{\prime})  \,  \Re \left( u^{\star} D_{\tau^{\prime}} u \right) \right] \dd\tau^{\prime} \, , \\
& = 2 \int_{\tau_0}^{\tau} e^{4 \Fk (\tau^{\prime} ,  \tau_0)} 
\vec{U}^{\dagger} (\tau^{\prime}) \mathsf{D} (\tau^{\prime})  \vec{U} (\tau^{\prime})  \ \dd\tau^{\prime} \, . 
\end{split}
\end{align}
For $\mathcal{M}_{k}$, we have to compute directly the integrand of $B$
\begin{equation}
\label{def:intB}
\intB = 4  \begin{pmatrix}
     \Im \vec{U}^{T} \mathsf{D} \Im \vec{U} & - \Im \vec{U}^{T} \mathsf{D} \Re \vec{U} \\
    - \Im \vec{U}^{T} \mathsf{D} \Re \vec{U} & \Re \vec{U}^{T} \mathsf{D} \Re \vec{U} 
\end{pmatrix} \, ,
\end{equation}
then we get
\begin{align}
\begin{split}
\label{eq:M_gen}
\mathcal{M}_k & = - 2 \int_{\tau_0}^{\tau} e^{4 \Fk (\tau^{\prime} ,  \tau_0)} 
\vec{U}^{T} (\tau^{\prime}) \mathsf{D} (\tau^{\prime})  \vec{U} (\tau^{\prime})  \dd\tau^{\prime} \, , \\
& =- 2 \int_{\tau_0}^{\tau} e^{4 \Fk (\tau^{\prime} ,  \tau_0)} \left[\Dvv (\tau^{\prime}) \,u^{2}
+ \Dpp (\tau^{\prime}) \, \big(D_{\tau^{\prime}} u\big)^{2}
+ 2 \Dvp (\tau^{\prime}) \, u \,D_{\tau^{\prime}} u \right] \dd\tau^{\prime} \, . 
\end{split}
\end{align}
In Sec.~\ref{sec:pos_purity} below, we discuss generalisations of inequalities on these integrals given in~\cite{Micheli:2025yux}, which here requires imposing some physical requirements on the dynamics.

\subsection{Physical requirements on the solution}
\label{sec:physical_conditions}

We have so far treated the evolution equation~\eqref{eq:master_general} for the matrix $\rd$, without imposing requirements on its coefficients. While we wish to remain agnostic to the precise form of the dynamics at this stage, we should still make sure that the solutions of the equation given by Eq.~\eqref{eq:master_general} are indeed \textit{bona fide} density matrices i.e. they are self-adjoint $\rd^{\dagger} = \rd$, positive in the sense of Hermitian matrices $\rd (\tau) \succeq 0$ (see below) and have unit trace $\Tr [\rd]=1$. Since we limit our analysis to centred Gaussian states here, this is equivalent to imposing requirements at the level of the covariance matrix transport equations~\eqref{eq:transport_matrix}. As a preliminary remark, note that Eq.~\eqref{eq:master_general} is of the GKSL form~\cite{Lindblad:1975ef,Gorini:1975nb} of master equations. 
It would be tempting to directly apply the known requirements on its coefficients to ensure that it leads to a physical evolution, 
but there are two important differences between our equation and the standard GKSL one: we consider unbounded operators $\vh,\ph$ and time-dependent coefficients. In full rigour, these two caveats forbid us to directly apply results from that large body of work. Instead we derive in Appendix~\ref{app:phys_cond} some necessary conditions for Gaussian evolutions generated by Eq.~\eqref{eq:master_general} to be physical.

\subsubsection{Covariance of a quantum state}
\label{sec:cov_q_state}

For a matrix $\cov$ to be the covariance matrix of a Gaussian state of a canonical pair $\vh,\ph$, 
it must be symmetric and satisfy the following matrix equation~\cite{Adesso:2014npz,holevoQuantumSystemsChannels2019}
\begin{equation}
\label{eq:physical_cov}
\cov + i \Omega \succeq 0 \, ,
\end{equation}
where, 
for a Hermitian $n \times n$ matrix $M$, 
we write $M \succeq 0$ to signify that it is positive semi-definite (PSD), 
i.e. for any $\vec{x} \in \mathbb{C}^{n}$ we have $\vec{x}^{\,\dagger} M \vec{x} \geq 0$. We often use below the property that $M$ is PSD if and only if its eigenvalues are all non-negative $\mathrm{Sp} (M) \subset \mathbf{R}^{+}$. Note that the eigenvalues of a Hermitian matrix $M$ are necessarily real in the first place.

Let us recall the origin of these requirements. First, the symmetry requirement comes from the very structure of the covariance matrix as a matrix of symmetrised $2$-point functions, see Eq.~\eqref{def:cov}. On the other hand, 
the second requirement~\eqref{eq:physical_cov} may not be transparent. It packages two different aspects: positivity of the variances and satisfaction of the uncertainty principle; $\Omega$ is the matrix of commutators of $(\vh,\ph)$ nondimensionalised. We can make these two aspects transparent in the case at hand. Eq.~\eqref{eq:physical_cov} is equivalent to requiring the eigenvalues of $\cov + i \Omega$ to be non-negative. For a $2\times2$ matrix, it is equivalent to requiring the trace and determinant to be non-negative i.e.
\begin{equation}
\label{eq:physical_cov_coefficients}
\cov_{11} + \cov_{22} \geq 0 \, , \quad \det \cov = \cov_{11} \cov_{22} - \cov_{12}^2 \geq 1 \, .
\end{equation}
These conditions have transparent physical meaning. On the one hand, we can combine the two equations~\eqref{eq:physical_cov_coefficients} to get $\cov_{11} \geq 0$ and $\cov_{22} \geq 0$: the diagonal terms must be positive, else they could not be interpreted as variances. On the other hand, the determinant condition directly encodes the Robertson-Schrödinger uncertainty principle~\cite{Schrodinger:1930ty,Robertson:1929zz,holevoQuantumSystemsChannels2019} for the non-commuting pair $[\vh,\ph] = i$. We have~\footnote{The uncertainty principle can be derived~\cite{Schrodinger:1930ty,holevoQuantumSystemsChannels2019} by applying the Cauchy-Schwarz inequality to the semi-definite Hermitian form defined by a quantum state $\hat{\rho}$ over the space of operators (with some domain restrictions). For two arbitrary operators $\hat{X},\hat{Y}$ we have $\langle \hat{X},\hat{Y}\rangle_{\hat{\rho}}= \mathrm{Tr}[\rd\hat{X}^{\dagger} \hat{Y}]$ which reads $\lvert \mathrm{Tr}[\rd\hat{X}^{\dagger} \hat{Y}] \rvert^2 \leq \mathrm{Tr}[\rd\hat{X}^{\dagger} \hat{X}] \mathrm{Tr}[\rd\hat{Y}^{\dagger} \hat{Y}]$. Equation~\eqref{eq:uncertainty} then follows from applying this inequality to $\vh - \langle \vh \rangle$ and $\ph - \langle \ph \rangle$.}
\begin{equation}
\label{eq:uncertainty}
\left \langle \left( \vh - \left \langle \vh \right \rangle \right)^2 \right \rangle \left \langle \left( \ph - \left \langle \ph \right \rangle \right)^2 \right \rangle \geq \frac{1}{4} \left( \left \langle \{ \vh , \ph \} \right \rangle - 2 \left \langle \vh \right \rangle \left \langle \ph \right \rangle \right)^2 + \frac{1}{4} \lvert \left \langle \left[ \vh , \ph \right] \right \rangle \rvert^2 \, ,
\end{equation}
which gives exactly the determinant condition of Eq.~\eqref{eq:physical_cov_coefficients} when nondimensionalised. These two conditions are obviously necessary for $\cov$ to be a covariance matrix, and Eq.~\eqref{eq:physical_cov} shows they are sufficient.

Let us make two further comments. First, using Eq.~\eqref{def:purity}, 
the determinant condition reads $\pur \leq 1$: the purity must be less than unity, a requirement for a physical state. Second, because the term in $\Omega$ can be traced back to commutators, see Section 2.3.3 of~\cite{holevoQuantumSystemsChannels2019}, if we were rather dealing with the covariance matrix of a \emph{classical} probability distribution, 
then Eq.~\eqref{eq:physical_cov} becomes $\cov \succeq 0$. It can also be seen at the level of~\eqref{eq:uncertainty} where the commutator term drops, the uncertainty principle need not hold anymore, and the remaining condition $\det \cov \geq 0$ for a $2\times2$ matrix is nothing but a Cauchy-Schwarz inequality over classical covariances. Classical positivity is thus a weaker condition than the quantum one, it only requires the covariance to be PSD.

\subsubsection{Positivity: physical state}
\label{sec:positivity}

A minimal requirement for the evolution to be physically meaningful is called positivity. The (Gaussian) evolution is said to be positive from $\tau_0$ to $\tau \geq \tau_0$ if and only if starting from any covariance matrix of a physical state $\cov_{0}$ at $\tau_{0}$, the evolution gives a matrix $\cov_{\tau_0,\cov_0}(\tau)$ that is the covariance of a physical state at a subsequent time $\tau \geq \tau_0$. The conditions for a matrix to be the covariance matrix of a quantum state were discussed in Sec.~\ref{sec:cov_q_state}. First, this requires $\cov_{\tau_0,\cov_0}(\tau)$ to be real and symmetric. If we start from a symmetric and real covariance $\cov_0$, Eq.~\eqref{eq:transport_matrix} guarantees unconditionally that its solution is real and symmetric. Second, $\cov_{\tau_0,\cov_0}(\tau)$ has to satisfy Eq.~\eqref{eq:physical_cov}. From the equivalent Eq.~\eqref{eq:physical_cov_coefficients}, 
this in particular implies for all $\tau \geq \tau_0$ that 
\begin{align}
\label{eq:positivity_evo_purity}
\mathrm{det} \, \cov_{\tau_0, \cov_{0}} \left( \tau \right) = \pur^{-1}\left( \tau \right) & \geq 1 \, .
\end{align}
In fact we show in Appendix~\ref{app:positivity_and_purity} that positivity is equivalent to Eq.~\eqref{eq:positivity_evo_purity} alone.

\subsubsection{Complete positivity: physical evolution}

However, positivity is not a sufficient requirement for a quantum evolution to be considered physical. We should instead require it to be completely positive~\cite{nielsenQuantumComputationQuantum2010}, i.e. ensure that the evolution of a joint-system $\mathcal{S}\cup\mathcal{E}$ containing our system of interest $\mathcal{S}$ would still be positive if the rest of the system $\mathcal{E}$ was evolved with the identity map. In simple terms, since our system is only a subsystem of the entire Universe, for our model of the system to make sense, 
we must at least be able to extend it to include its outside trivially in this way. For the type of Gaussian evolution we are considering here, the complete positivity conditions were worked out by Lindblad in~\cite{lindbladCloningQuantumOscillator2000} by considering how a specific set of operators (Weyl operators) transform under maps of the form~\eqref{eq:exact_sol_gamma}. Lindblad showed that Gaussian evolution from a given time $\tau_0$ to a subsequent $\tau \geq \tau_{0}$ is completely positive if and only if
\begin{align}
\label{def:complete_positivity_evo}
\bar{\cov} \left(\tau , \tau_{0} \right) + i \Omega \left[ 1 - \,  e^{-4\Fk(\tau , \tau_0)} \right] \succeq 0 \, ,
\end{align}
where we used that $ \Phi$ is symplectic to simplify the $\Phi^{T} \Omega \Phi$ appearing in the form given as Eq.~(15) in~\cite{lindbladCloningQuantumOscillator2000}.
Note that this condition take the same form as the one appearing in the study of Gaussian-preserving semi-groups~\cite{Poletti:2022zvz}. 

\subsubsection{Physical evolution between any two times: P and CP-divisibility}

The notions of positivity and complete positivity introduced earlier were defined using a specific initial time $\tau_{0}$ as a reference point. Since the coefficients of~\eqref{eq:transport_matrix} are time-dependent, the evolution can be positive from a given $\tau_0$ but not another $\tau_0^{\prime}$. We now consider the stronger requirement called divisibility where positivity conditions are imposed from an arbitrary initial time. First, the dynamics of~\eqref{eq:transport_matrix} is said to be P-divisible when it is positive from \emph{any} time $\tau_{0}$ to any time $\tau$~\cite{Breuer:2015zlm}. We can conveniently express P-divisibility of the evolution directly in terms of the generators of~\eqref{eq:master_general}. In Appendix~\ref{app:P_div}, 
we show that, for the Gaussian evolution given by~\eqref{eq:master_general}, 
\begin{align}
\label{eq:P_div}
&\text{P-divisibility between $\tau_1$ and $\tau_2$} \notag \\
&\hspace{3cm}\Leftrightarrow ~~\forall \tau \in [\tau_1,\tau_2] \, , \quad \mathsf{D} \left( \tau \right) \succeq 0 \quad \mathrm{and} \quad \sqrt{\det \mathsf{D} \left( \tau \right)} \geq \fk  \left( \tau \right) \, .
\end{align}

Similar to positivity, we say that an evolution is  CP-divisible when it is completely positive from \emph{any} $\tau_{0}$. CP-divisibility is the standard definition of Markovianity for quantum evolution~\cite{Heinosaari:2009qxk,Breuer:2015zlm}. Similar to P-divisibility we can express CP-divisibility as conditions on the generators. In Appendix~\ref{app:CP_div}, 
we show that, for the Gaussian evolution given by~\eqref{eq:master_general}, 
\begin{align}
\label{eq:CP_div}
& CP\text{-divisibility between } \tau_1 \, \mathrm{and} \, \tau_2 \notag \\ 
&\hspace{1cm}\Leftrightarrow~~ \forall \tau \in [\tau_1,\tau_2] \, , \quad \mathsf{D} \left( \tau \right) \succeq 0 \quad \mathrm{and} \quad \det\mathsf{D} \left( \tau \right) \geq \fk^2 \left( \tau \right)  \, , \notag \\
 & \hspace{1cm}\Leftrightarrow~~ \forall \tau \in [\tau_1,\tau_2] \, , \quad \Dvv (\tau) \geq 0,\qquad \Dpp(\tau) \geq 0,\qquad \Dvv(\tau) \, \Dpp(\tau) \geq \Dvp^{2}(\tau)+\fk^{2}(\tau)  \, ,
\end{align}
where in the second line we have spelled out the conditions in components. These conditions on diffusion and friction match those found for an oscillator with time-independent diffusion and friction~\cite{Lindblad:1976wv,dekkerFundamentalConstraintQuantum1984,Sandulescu:1985wv} and the GKSL conditions for bounded time-independent operators~\cite{Lindblad:1975ef,Gorini:1975nb}. This is very natural since CP-divisibility requires the evolution to be CP over any infinitesimal interval, and on this interval the coefficients are constant, we then get the time-independent conditions imposed pointwise. Note that CP-divisibility implies P-divisibility, since the condition in Eq.~\eqref{eq:CP_div}  is strictly stronger than that in Eq.~\eqref{eq:P_div}.  Yet, in the standard case where $\fk \geq 0$, i.e. in the presence of friction, P-divisibility and CP-divisibility coincide since we can take a square root in the inequality of Eq.~\eqref{eq:CP_div}, while in the anomalous case where $\fk \leq 0$, i.e. energy is injected in the system, P-divisibility collapses to $\mathsf{D} \succeq 0$ only and then CP-divisibility which requires $\sqrt{\det \mathsf{D}} \geq \lvert \fk \rvert$ is strictly stronger. 

Finally, we point out that the classical equivalent of P-divisibility is weaker. For a classical evolution to be physical, we only have to ensure that the covariance matrix stays PSD i.e. $\cov \succeq 0$. In Appendix~\ref{app:P_div} we show that necessary and sufficient conditions for the analogue of P-divisibility are 
\begin{align}
\label{eq:class_P_div}
\text{P-divisibility between $\tau_1$ and $\tau_2$} ~~\Leftrightarrow~~ \forall \tau \in [\tau_1,\tau_2] \, , \quad \mathsf{D} \left( \tau \right) \succeq 0 \, ,
\end{align}
which is weaker than Eq.~\eqref{eq:P_div}. Note that such a condition comes out directly when defining the diffusion matrix of a stochastic process~\cite{gardinerHandbookStochasticMethods1994}.

\subsubsection{Consequences for purity}
\label{sec:pos_purity}

These positivity conditions have direct implications for the purity. First notice that neither P-divisibility, nor the stronger CP-divisibility, guarantee that the purity is monotonically decreasing with the evolution~\eqref{eq:transport_matrix}. In Appendix~\ref{app:P_div}, 
we show that, for the Gaussian evolution given by~\eqref{eq:master_general}, 
\begin{equation}
\label{eq:decreasing_purity}
\pur \text{ non-increasing between $\tau_1$ and $\tau_2$} \Leftrightarrow \forall \tau \in [\tau_1,\tau_2] \, , \quad \mathsf{D} \left( \tau \right)  \succeq 0 \quad \mathrm{and} \quad \fk \left( \tau \right)  \leq 0 \, . 
\end{equation}
The necessity to have $\fk \leq 0$ can be understood from the fact that friction $\fk \geq 0$ tends to purify the state and thus should be avoided.

On the other hand, we can use the classical P-divisibility condition to show directly that the integrated form of purity~\eqref{eq:purity_exact_gen} satisfies some inequalities derived in a restricted case in~\cite{Micheli:2025yux}. First, we had shown there two inequalities over the integrals $\mathcal{L}_k$ and $\mathcal{M}_k$, namely
\begin{equation}
\label{eq:LM_ineq}
   \mathcal L_k \geq 0 \, , \quad \mathcal L_k^2 \geq \lvert \mathcal{M}_k \rvert^2 \, ,
\end{equation}
where the second was a Cauchy-Schwarz inequality. In Appendix~\ref{app:pos_pur}, 
we demonstrate that these two inequalities do hold provided $\mathsf{D} \succeq 0$ at all times which is the classical equivalent of P-divisibility. In addition the second inequality is still a Cauchy-Schwarz inequality, although not a scalar one anymore. Unfortunately these inequalities used in Eq.~\eqref{eq:purity_exact_gen} only give
\begin{equation}
\label{eq:weak_pur_bound}
\pur^{-1} \geq e^{-8 \Fk (\tau , \tau_0) } \, ,
\end{equation} 
and are thus insufficient to get $\pur^{-1} \geq 1$ in general as we did in~\cite{Micheli:2025yux}. We can still get $\pur^{-1} \geq 1$ from the integrated form of the covariance matrix~\eqref{eq:exact_sol_gamma}, 
but that requires the full P-divisibility conditions, not just the classical one. The proof is given in Appendix~\ref{app:pos_pur}. Note that it is not surprising that only P-divisibility, and not CP-divisibility is used to get the result since positivity alone guarantees that $\pur^{-1} \geq 1$ by Eq.~\eqref{eq:positivity_evo_purity}.

\subsubsection{Consequences for fluctuations and allowed evolutions}

First, notice that none of the physicality conditions require having a positive friction term $\fk \geq 0$. A physical evolution can amplify fluctuations provided it does so while injecting the appropriate level of noise. This injection of noise is guaranteed under CP-divisibility. If $\fk < 0$, Eq.~\eqref{eq:CP_div} gives $\det \mathsf{D} >0$ so $\mathsf{D}\succ 0$ and Eq.~\eqref{def:matrix_C} shows that $\mathsf D\succ 0 \Leftrightarrow \Ck  \succ 0$. Thus, 
for any two times, $\Phi (\tau, \tau^{\prime}) \Ck  (\tau^{\prime}) \Phi (\tau, \tau^{\prime})^{T} \succ 0$, so the integrand of Eq.~\eqref{def:bar_cov} is positive semi-definite and $\bar{\cov} \succ 0$.

Second, Eq.~\eqref{eq:CP_div} implies that noise cannot be injected in the correlations between $\vh$ and $\ph$ without being injected in both separately. This makes physical sense and implies that to generalise our work of~\cite{Micheli:2025yux} which considered only momentum noise, we cannot limit ourselves to adding the cross term $[\vh,[\ph,\rd]]+[\ph,[\vh,\rd]]$, leading to $\Dvp$. If $\mathsf D_{22}=0$, while $\mathsf D_{12}\neq0$, then $\det\mathsf D=-\mathsf D_{12}^2<0$, the evolution is not P-divisible, even in a classical sense.  For the same reason, for a P-divisible evolution, the cross-terms are always subdominant. P-divisibility is equivalent to $\mathsf D\succeq0$, which by Sec.~\ref{sec:pos_purity} gives $\det \cov = \gamma^{-1}\ge1>0$. Since the determinant of both matrices are then non-negative or positive, we get $|\Dvp|\le\sqrt{\Dvv\Dpp}$ and $\cov_{12}^{2}=\cov_{11}\cov_{22}-\pur^{-1}<\cov_{11}\cov_{22}$. As a consequence we can bound the effect of the cross-term on the purity for instance
\begin{equation}
\label{eq:bound}
0\;\le\;\Tr\!\left[\mathsf D\cov\right]
=\Dvv\cov_{11}+2\Dvp\cov_{12}+\Dpp\cov_{22}
\;\le\;2\left(\Dvv\cov_{11}+\Dpp\cov_{22}\right).
\end{equation}
It can at most double the decoherence rate produced by $\Dvv$ and $\Dpp$ alone and, with the opposite sign, it can almost completely cancel it.

\section{Inflationary dynamics \label{sec:inflation}}

In this section we apply our results to the case of inflationary perturbations. We start by both deriving exact solutions which are useful to derive asymptotic results on the behaviour of the quantum state, and present a numerical approach that allows following the perturbations in the late-time regime. With these tools, 
we then illustrate various effects of the open dynamics. First, we show that, 
without friction, the purity is exponentially suppressed in the number of $e$-folds and that the squeezing keeps growing while being reduced by at most $75\%$ compared to its purely Hamiltonian value. Second, in the presence of friction we show that, under certain conditions, the quantum state goes to a fixed point: friction kills the squeezing growth leaving only little squeezing and purifies the state leaving us with a slightly squeezed thermal state. For both situations, we present analytical results and illustrate them with numerical solutions.

\subsection{Analytical solutions in de Sitter}
\label{sec:analytic_dS}

As in Sec.~\ref{sec:short_cosmo} we are going to assume that the perturbations live in a quasi-de Sitter background. Still, interactions will in principle modify all coefficients in the Hamiltonian $\mk ,\ck, \freq$ correcting them by a Lamb shift (see~\cite{Burgess:2025dwm} for instance).
For instance $\freq_{\mathrm{dS}}$ is only a bare frequency that would receive a correction. Our main simplification in this section will be to ignore all these modifications which should be small if the interactions are perturbative. We will thus assume that the Hamiltonian matches the bare Hamiltonian of quasi-de Sitter given by~\eqref{def:H_modes}. This means setting $\mk =1, \ck =0, \freq = \freq_{\mathrm{dS}}$ with the frequency given in Eq.~\eqref{def:omega_dS} giving
\begin{equation}
\label{eq:H_dS}
 H = \begin{pmatrix}
   1 - \frac{2}{\tau^2} & 0 \\
 0 & 1  
\end{pmatrix}  \, .
\end{equation}
When it comes to the non-unitary terms, we are only going to assume that the evolution is CP-divisible so that they should obey Eq.~\eqref{eq:CP_div}. This is a simple way to ensure that purity and other quantities we discuss are always defined.

\subsubsection{Mode function}

To compute the exact solutions of Eq.~\eqref{eq:components_cov}, 
we first need to compute a mode function solution. This mode function is a solution of Eq.~\eqref{def:mode_equation} for the Hamiltonian~\eqref{def:H_modes}, which thus collapses to the Mukhanov-Sasaki equation~\eqref{eq:mode_free}. We have to choose initial conditions such that the fundamental matrix $S_{\tau_\mathrm{in}}$ is orthogonal at initial time $\tau_\mathrm{in}$ with $\det S_{\tau_\mathrm{in}} = -1$. As in the free case, 
we will fix conditions in the infinite past $\tau_{\mathrm{in}} \to - \infty$ which gives fundamental and state-transition matrices valid at time. Then it is straightforward to check that the mode function~\eqref{eq:mode_fn_dS} obtained from the standard requirement to match the Minkowski vacuum as $\tau \to - \infty$ gives a fundamental matrix with the required initial conditions. From Eq.~\eqref{eq:mode_fn_dS}, Eq.~\eqref{eq:fund_mat_mode_func} gives
\begin{equation}
S_{\mathrm{dS}} \left( \tau \right) = \begin{pmatrix}
   \cos \left( \tau \right) - \frac{\sin \left( \tau \right)}{\tau} & - \left[  \sin \left( \tau \right) + \frac{\cos \left( \tau \right)}{\tau} \right] \\[8pt]
  -  \sin \left( \tau \right) - \frac{\cos \left( \tau \right)}{\tau} + \frac{\sin \left( \tau \right)}{\tau^2} & -  \cos \left( \tau \right) + \frac{\sin \left( \tau \right)}{\tau} + \frac{\cos \left( \tau \right)}{\tau^2}
\end{pmatrix} \, ,
\end{equation}
which in the asymptotic past gives
\begin{equation}
S_{\mathrm{dS}} \left( \tau \right) \underset{\tau \to - \infty}{\sim} \begin{pmatrix}
   \cos \left( \tau \right) & -   \sin \left( \tau \right)  \\
  -  \sin \left( \tau \right) & -  \cos \left( \tau \right)
\end{pmatrix}  \, ,
\end{equation}
which is orthogonal with determinant $\det S_{\mathrm{dS}} = -1$. Note that in a more realistic case where we do not neglect the Lamb shift term, if we assume that all interactions turn off in the past then all dissipation terms vanish $ \fk, \Dpp, \Dvv , \Dvp \to 0$, and the Hamiltonian terms go back to de Sitter, and thus the above asymptotic matrix would still give appropriate initial conditions.

It is instructive to also consider the late-time limit of this matrix
\begin{equation}
S_{\mathrm{dS}} \left( \tau \right) \underset{\tau \to 0^{-}}{\sim} \begin{pmatrix}
   - \frac{\tau^2}{3} & - \frac{1}{\tau}  \\[6pt]
  - \frac{2 \tau}{3} & \frac{1}{\tau^2}
\end{pmatrix}  \, .
\end{equation}
We see that the real part decays while the imaginary part grows. For that reason, we call these two solutions decaying and growing modes, which we denote $\vec{d}$ and $\vec{g}$ below. We write
\begin{equation}
\label{eq:asympt_S}
S_{\mathrm{dS}} = \begin{pmatrix}
(-\tau) \vec{\tilde{d}} &  \tau^{-2} \vec{\tilde{g}} 
\end{pmatrix} = (-\tau) \, \mathrm{diag} ((-\tau) , 1) \left[ C + \mathcal{O} (\tau^2)  K_{S_{\mathrm{dS}}} \right] \mathrm{diag} (1 , (-\tau)^{-3}) \, ,
\end{equation}
with $ K_{S_{\mathrm{dS}}}$ a constant matrix,
\begin{equation}
C = \begin{pmatrix}
   c_{d_1} & c_{g_1} \\
   c_{d_2} & c_{g_2}
\end{pmatrix} = \begin{pmatrix}
    \vec{c_d} & \vec{c_g}
\end{pmatrix} \, ,
\end{equation} 
or in components
\begin{equation}
\label{eq:asympt_gd}
a_{i} \left( \tau \right) \underset{\tau \to 0^{-}}{\sim} c_{a_i} \left( - \tau \right)^{p_{a_i}}
\end{equation} 
with coefficients and powers
\begin{subequations}
\label{eq:asympt_c_p}
\begin{align}
p_{d_1} & = 2 \, , \quad p_{d_2}  = 1 \, , \quad p_{g_1} = -1 \, , \quad p_{g_2} = -2 \, , \\
c_{d_1} & = - \frac{1}{3} \, , \quad c_{d_2}  = \frac{2}{3} \, , \quad c_{g_1} = 1 \, , \quad c_{g_2} = 1 \, .
\end{align}
\end{subequations}
The decomposition will prove useful to identify the dominant terms at late time.

\subsubsection{Covariance matrix: mode decomposition}

It is convenient to organise the computations using the form~\eqref{eq:exact_sol_gamma_fact}. We have
\begin{equation}
\label{eq:cov_dS_matB}
\cov = e^{-4 \Fk_{\mathrm{dS}} (\tau )} S_{\mathrm{dS}} \left(I_2 + B_{\mathrm{dS}} \right) S_{\mathrm{dS}}^{T} \, ,
\end{equation}
with
\begin{equation}
\label{eq:matB_dS}
B_{\mathrm{dS}} \left( \tau \right) = \int_{- \infty}^{\tau} e^{4 \Fk_{\mathrm{dS}} (u)} S_{\mathrm{dS}}^{-1} (u) \Ck (u) \left(S_{ \mathrm{dS}}^{-1}\right)^{T}(u) \dd u =  \begin{pmatrix}
        I_{gg}\left( \tau \right)&-I_{gd}\left( \tau \right)\\
        -I_{gd}\left( \tau \right)&I_{dd}\left( \tau \right)
    \end{pmatrix} \, ,
\end{equation}
where the integrals are defined by integrating the terms in Eq.~\eqref{def:intB} where we used $\vec{g}$ and $\vec{d}$ in place of real and imaginary parts of the mode function, i.e.
\begin{equation}
\label{def:I_ab}
I_{ab} \left( \tau \right) = 4 \int_{- \infty}^{\tau} e^{4 \Fk_{\mathrm{dS}} (u )}  \, \vec{a}^{\,\,T} \left( u \right) \, \mathsf{D} \left( u \right) \, \vec{b} \left( u \right) \dd u \, .
\end{equation}
Note that because we have assumed CP-divisibility, from  Eq.~\eqref{def:matB} and $\mathsf{D}( \tau) \succeq 0$, 
we have $B_{\mathrm{dS}} ( \tau) \succeq 0$ at all times i.e. 
\begin{equation}
\label{eq:pos_Iab}
   I_{gg} \geq 0 \, , \quad I_{dd} \geq 0 \, , \quad I_{gg} I_{dd} - I_{gd}^2 \geq 0 \, .
\end{equation}
Using that $\det S_{\mathrm{dS}} = -1$ we get an expression of the determinant, and hence of the purity, directly in terms of the noise integrals
\begin{equation}
\label{eq:det_Iab}
\det \cov = \pur^{-1} = e^{-8 \Fk_{\mathrm{dS}}} \left[1 + I_{gg} + I_{dd} + I_{gg} I_{dd} -I_{gd}^2 \right] \, .
\end{equation} 
We also spell out the covariance matrix in terms of the growing and decaying modes, we have
\begin{equation}
\label{eq:cov_gd}
\cov = e^{-4F_{\mathrm dS}}\left[\left( 1 +  I_{dd}\right) \vec{g} \vec{g}^{\,\,T} + \left( 1 +  I_{gg}\right)  \vec{d} \vec{d}^{\,\,T}  - I_{gd}\left( \vec{d} \vec{g}^{\,\,T}+\vec{g} \vec{d}^{\,\,T} \right)\right]
 \, ,
\end{equation}
where the terms without noise kernels $I_{ab}$ give $e^{-4F_{\rm dS}} \cov^{\mathrm{u}}$. Explicitly in components, we get
\begin{align}
\cov_{11} & = e^{-4F_{\mathrm dS}}\left[d_1^2 + g_1^2 +g_1^2 I_{dd} +  d_1^2 I_{gg} -2d_1g_1I_{gd}  \right]\, , \\
\cov_{12} & = e^{-4F_{\mathrm dS}}\left[d_1d_2 + g_1g_2 + g_1g_2 I_{dd} + d_1d_2 I_{gg}-(d_1g_2+d_2g_1)I_{gd} \right] \, ,\\
\cov_{22} & =  e^{-4F_{\mathrm dS}}\left[d_2^2 + g_2^2 +d_2^2 I_{gg} +g_2^2I_{dd} -2d_2g_2I_{gd} \right]\, .
\end{align}
We see that because the noise integrals are weighted differently by the components of the growing and decaying mode, it is not enough to check which terms dominate in the noise matrix $\matB_{\mathrm{dS}}$ of Eq.~\eqref{eq:matB_dS} to find the dominant term in each component. We are particularly interested in the behaviour of the squeezing parameter $r$ which by Eq.~\eqref{eq:r_tr_det} is related to the trace and determinant. Eq.~\eqref{eq:det_Iab} gives an equation for the determinant and for the trace we get
\begin{equation}
\label{eq:tr_Iab}
\Tr \cov = e^{-4F_{\mathrm dS}}\left[ \lvert \vec{d} \rvert^2 \left( 1 + I_{gg} \right) + \lvert \vec{g} \rvert^2 \left( 1 + I_{dd} \right) -  2 \langle \vec{g} ,\vec{d} \rangle I_{gd}  \right] \, .
\end{equation}

\subsubsection{Kernel parametrisation}

In the rest we parametrise the friction kernel and the coefficients of the diffusion matrix as power laws with a cut-off at $\tau_{\mathrm{E}}$, a time set by the environment internal dynamics. We have
\begin{subequations}
\label{eq:param_kernels}
\begin{align}
\mathsf{D}_{ij} \left( \tau \right) & = d_{ij} \left( - \tau \right)^{3 - p_{ij}} \Theta \left( \tau - \tau_{\mathrm{E}} \right) \, , \\
\fk \left( \tau \right) & = f_{0} \left( - \tau \right)^{3 - p_{f}} \Theta \left( \tau - \tau_{\mathrm{E}} \right) \, ,
\end{align}
\end{subequations}
and then we can express $I_{ab}$ as a sum of integrals of the same form
\begin{equation}
\label{eq:decompo_Iab}
I_{ab} = d_{11} \, I_{a_1 b_1} [ p_{11} ] + d_{12} \left( I_{a_2 b_1} [ p_{12} ] +  I_{a_1 b_2} [ p_{12} ] \right) +  d_{22} \,  I_{a_2 b_2} [ p_{22} ]  \, ,
\end{equation}
where
\begin{equation}
I_{a_i b_j} [p] \left( \tau ,  \tau_{\mathrm{E}} \right)=   4  \int_{ \tau_{\mathrm{E}}}^{\tau} e^{4 \Fk_{\mathrm{dS}} (u )}  a_{i} \left( u \right) \, b_{j} \left( u \right) \left( - u \right)^{3 - p} \dd u \, ,
\end{equation}
with
\begin{equation}
\label{eq:Fk_dS}
\Fk_{\mathrm{dS}} \left( \tau \right) =  \int_{ \tau_{\mathrm{E}}}^{\tau} \fk \left( u \right)  \dd u =  f_0 \frac{\left( - \tau \right)^{4-p_{f}} - \left( - \tau_{\mathrm{E}} \right)^{4-p_{f}}}{p_{f}-4} \, .
\end{equation}
Note that, 
in all our computations, 
we assume $p_{ij},p_{f} \notin \mathbb{N}$ to avoid vanishing denominators.

\subsection{Numerical methods}
\label{sec:num_methods}

In this section we detail the parameters chosen for the numerical illustrations and explain how to efficiently solve the dynamics numerically.

\subsubsection{Choice of parameters}

After fixing the unitary dynamics to be that of quasi-de Sitter, 
we are still left with choosing the non-unitary terms. These are four free functions of time $\mathsf{D}_{ij}$ and $\fk$. To explore that very large parameter space we picked these functions to be power laws given in Eqs.~\eqref{eq:param_kernels}. We further restrict it here to the case where diffusion and friction have the same time-dependence and parametrise their overall amplitude with three parameters $\sk_0, \alpha, \beta$. We have
\begin{subequations}
\begin{align}
\label{eq:matD_common}
\mathsf{D} \left( \tau \right) & = \sk \left( \tau \right) \begin{pmatrix}
        1 & \alpha\\
        \alpha &1
    \end{pmatrix} \, , \\
\fk \left( \tau \right) & = \beta \, \sk \left( \tau \right) \, , \label{eq:fk_common} \\
 \sk \left( \tau \right) & =  \frac{\sk_0}{2}  \left(  - \tau \right)^{3-p} \, .
\end{align}
\end{subequations}
In this case, 
the CP-divisibility conditions~\eqref{eq:CP_div} simplify to
\begin{equation}
\label{eq:CP_div_common}
\alpha^2 + \beta^2 \leq 1 \, .
\end{equation}

\subsubsection{Variables for numerical integration}

The analytical setup of Sec.~\ref{sec:analytic_dS} will be helpful to demonstrate properties of the dynamics below. However, these integrals forms are not well-suited to an efficient numerical analysis of the dynamics. For that purpose, 
it is better to solve directly the transport equations~\eqref{eq:transport}. As discussed in previous works~\cite{Martin:2021znx,Micheli:2025yux} solving these equations naively still leads to problems at late time which is precisely the regime we are interested in to connect inflation to the hot Big Bang model. The issue is that our expressions typically feature quantities that are exponentially large in that regime, 
but cancel out almost exactly. The problem is best illustrated by using the number of $e$-folds and considering the purity. After $N$ $e$-folds of the free dynamics the dominant terms of the covariance matrix elements read
\begin{equation}
\cov_{11} \simeq e^{2N} \, , \quad \cov_{12} \simeq e^{3N} \, , \quad \cov_{22} \simeq e^{4N} \, .
\end{equation}
On the other hand, the purity must stay unity $\pur =1$, as can be checked from the exact expressions~\eqref{eq:cov_dS}, and computing the purity using Eq.~\eqref{def:purity} with the above leading term would give $\det \cov \simeq 0$. This cannot be avoided via this direct computation route: we are trying to numerically evaluate a number of order $\mathcal{O}(1)$ using quantities of orders $\mathcal{O}(e^{6 N})$ with typically $N \sim 60$. This would require keeping track of too many digits of these numbers to be able to correctly capture the cancellations that occur. A possible fix here is then to integrate the determinant $\det \cov$ as a separate variable, and to compute one of the covariance matrix elements from it, say $\cov_{22} = (\det \cov + \cov_{12}^2)/\cov_{11}$.

While this illustration uses quantities in the free case, the same mechanism appears in the open dynamics we are studying here. To accurately evaluate our quantities of interest, in particular the purity and the squeezing parameter, we must be careful at two stages: when building these quantities from the variables that we write the dynamics e.g. $\cov_{ij}$, and when solving the dynamics over these variables. In both cases we want to write expressions as sums of positive numbers or signed combination of numbers that are of well-separated magnitude at late time to avoid large number cancellations. Our approach is to parametrise the covariance matrix as
\begin{align}
\label{eq:param_cov_num}
\cov
=e^{\nu}
\begin{pmatrix}
Z-X & -Y\\
-Y & Z+X\\
\end{pmatrix},
\end{align}
which gives $\det \cov = e^{2 \nu}$ and $\Tr \cov = 2 e^{\nu} Z$. Because we consider CP-divisible dynamics, we are guaranteed to obtain $\cov + i \Omega \succeq 0$ and thus $\det \cov \geq 1>0$, which justifies writing it as an exponential, and $\Tr \cov \geq 0$ so $Z \geq 0$. We thus have the following two relations:
\begin{subequations}
\begin{align}
Z & = \sqrt{1 + X^2 + Y^2}  , \label{eq:Z_from_XY} \\
e^{\nu} & = \sqrt{\det \cov} \label{eq:nu_from_det} \, .
\end{align}
\end{subequations}
This parametrisation is directly related to the effective squeezing parameters via
\begin{subequations}
\begin{align}
X & =  \sinh \left( 2 r \right) \cos \left( 2 \varphi \right) \, , \\[4pt]
Y & =  \sinh \left( 2 r \right) \sin \left( 2 \varphi \right) \, , \\[4pt]
Z & =  \cosh\left( 2 r \right) \label{eq:X_from_r} \, .
\end{align}
\end{subequations}
In our numerical scheme, 
we will integrate the three variables $X,Y,\nu$. We compute the effective squeezing parameters from these primary variables in the following way. $Z$ can be computed using Eq.~\eqref{eq:Z_from_XY} by summing positive numbers and we can compute the squeezing parameter $r$ by inverting $\cosh$ in Eq.~\eqref{eq:X_from_r} and performing the subtraction explicitly to get
\begin{equation}
r= \frac{1}{2} \ln \left[ \sqrt{X^2+Y^2} + \sqrt{1+X^2+Y^2} \right] \, ,
\end{equation}
which is the sum of two positive numbers. The purity $\pur$ is related to $\nu$ by Eq.~\eqref{eq:nu_from_det}, and~\eqref{def:purity}, i.e., $\nu = - \ln(\pur)/2$, again without cancellations. The squeezing angle is then obtained by taking a $2$-argument version of $\arctan (Y/X)$ which preserves the information of the sign of both $X$ and $Y$ to get to the correct quadrant
\begin{equation}
\varphi = \mathrm{atan2}(Y,X)/2 \, .  
\end{equation}
Next we write the transport equations~\eqref{eq:transport} over $X,Y,\nu$ and using the number of $e$-folds as a time variable. We have
\begin{align}
\label{eq:ODE_num}
\begin{split}
\frac{\dd X}{\dd N}& = \left[1+\freq_{\mathrm{dS}}^2(N)\right] e^{-N}Y-2e^{-(\nu+N)} \left[ T(N,X,Y,D) X + \mathsf{D}_{22}(N) - \mathsf{D}_{11}(N)\right] \, ,\\
\frac{\dd Y}{\dd N}&=-(Z+X)e^{-N}+\freq_{\mathrm{dS}}^2(N)(Z-X)e^{-N} - 2e^{-(\nu+N)}\left[ T(N,X,Y,\mathsf{D}) Y - 2 \mathsf{D}_{12}(N)\right] \, ,\\
\frac{\dd \nu}{\dd N}&= -4 \fk(N) e^{-N} + 2e^{-(\nu+N)} T(N,X,Y,\mathsf{D}) \, ,
\end{split}
\end{align}
where 
\begin{align}
\label{def:T_num}
T(N,X,Y,\mathsf{D})=\mathsf{D}_{11}(Z-X)+\mathsf{D}_{22}(Z+X)-2 \mathsf{D}_{12}Y \, .
\end{align}
The evaluation of $Z\pm X$ is dealt by checking the sign of $X$. When $X>0$, $Z+X$ is the sum of two positive numbers and thus cannot lead to cancellations, while we write
\begin{equation}
\label{eq:ZminX}
Z-X=\frac{1+Y^2}{Z+X} \, .
\end{equation}
When $X<0$ the logic is opposite, $Z-X$ is the sum of two positive numbers but we have to use a writing similar to Eq.~\eqref{eq:ZminX} for $Z+X$. The only term that could lead to large number cancellations is the trace term $T$. In practice, 
we only consider two types of situations in our numerical computations. First, when either $\mathsf{D}_{11}=0$ or $\mathsf{D}_{22}=0$ in which case $\mathsf{D}_{12}=0$ by CP-divisibility, so the expression~\eqref{def:T_num} for $T$ reduces to a single positive term and there is no issue. The second situation is when the kernels take the form~\eqref{eq:matD_common}, then $\mathsf{D}_{11}\neq0$ and $\mathsf{D}_{22}\neq0$, but the Eq.~\eqref{def:T_num} reduces to $T(N,X,Y,\mathsf{D}) = 2 \sk \left( Z - \alpha Y \right)$ which is safe for $\alpha Y\leq0$, and that we rewrite it as
\begin{equation}
T(N,X,Y,\mathsf{D}) = 2 \sk \left( Z - \alpha Y \right) = 2 \sk \left[ \frac{1+X^2}{Z+\lvert Y\rvert}+\lvert Y\rvert \left(1-\lvert \alpha \rvert\right) \right] \, ,
\end{equation}
to avoid cancellations when $\alpha Y>0$. The initial conditions are set by using the free evolution, given by Eq.~\eqref{eq:cov_dS} until $\tau_{\mathrm{E}}$, in particular $\nu=0$. Finally, at a practical level the numerical results shown below were obtained by solving Eqs.~\eqref{eq:ODE_num} using an explicit solver in the presence of diffusion only and in the presence of friction an implicit solver, either LSODA or Radau of \textsc{sci-py}~\cite{Virtanen:2019joe} with the Jacobian of the right-hand side of Eqs.~\eqref{eq:ODE_num} given.

\subsection{Effect of diffusion}

In this section we consider the effect that diffusion has on the quantum state in the absence of friction $\fk =0$. We will first show that diffusion alone asymptotically can only reduce the squeezing of the free dynamics by a maximum of $75 \%$ for our power-law kernels and a CP-divisible evolution.

\subsubsection{Late-time expansion noise}

We are interested in the late-time behaviour of the solutions $-\tau \ll 1$, 
so we want to approximate the covariance matrix~\eqref{eq:cov_dS_matB} in that limit. For that we start by approximating the integral $I_{a_i b_j} [p]\left( \tau ,  \tau_{\mathrm{E}} \right)$ appearing in the noise integrals $I_{ab}$. In principle we should be careful that not the whole range $[\tau_{\mathrm{E}}, \tau]$ is late time since we allow for $-\tau_{\mathrm{E}}>1$. Thus we should split the integral as $I_{a_i b_j} [p] \left( \tau ,  \tau_{\mathrm{E}} \right) = I_{a_i b_j} [p] \left( \tau_{\star},  \tau_{\mathrm{E}} \right) + I_{a_i b_j} [p] \left( \tau ,  \tau_{\star} \right)$ for a fixed time such that $- \tau_{\star} \ll 1$ and expand only the second term while keeping the first term as a constant. In practice, that constant term is only dominant when the whole integral is convergent, so we will not pay too much care to it. We have
\begin{equation}
\label{eq:asympt_Iabq}
I_{a_i b_j} [p] \left( \tau ,  \tau_{\mathrm{E}} \right) \simeq C_{a_i b_j} [p] \left(\tau_{\mathrm{E}} ,  \tau_{\star} \right) - \frac{4}{4 - p + p_{a_i} + p_{b_j}} \left( - \tau \right)^{4 - p + p_{a_i} + p_{b_j}} c_{a_i} c_{b_j} \, ,
\end{equation}
where the coefficients and powers of the expansion are given in Eqs.~\eqref{eq:asympt_c_p}, and the power term dominates when $4 - p + p_{a_i} + p_{b_j} < 0$,  which is the case in practice. Next we expand all $I_{ab}$ using Eq.~\eqref{eq:asympt_Iabq} in Eq.~\eqref{eq:decompo_Iab} with the dominant coefficients and powers given in Eqs.~\eqref{eq:asympt_c_p}. We get
\begin{align}
\label{eq:asympt_Iab_separated}
I_{gg} \left( \tau \right) & \simeq  C_{gg} -  4 \left[ d_{11} \, \frac{\left( - \tau\right)^{2-p_{11}}}{2-p_{11}} + 2 d_{12} \frac{\left( - \tau\right)^{1-p_{12}}}{1-p_{12}} -  d_{22} \frac{\left( - \tau\right)^{-p_{22}}}{p_{22}} \right] \, , \\
I_{gd} \left( \tau \right) & \simeq C_{gd} - 4 \left( - \tau\right)^{3} \left[ - \frac{d_{11}}{3} \, \frac{\left( - \tau\right)^{2-p_{11}}}{5-p_{11}} + \frac{d_{12}}{3} \frac{\left( - \tau\right)^{1-p_{12}}}{4-p_{12}} + \frac{2 d_{22} }{3}  \frac{\left( - \tau\right)^{-p_{22}}}{3-p_{22}} \right] \, , \\
I_{dd} \left( \tau \right) & \simeq C_{dd} - 4 \left( - \tau\right)^{6}  \left[ \frac{d_{11}}{9} \, \frac{\left( - \tau\right)^{2-p_{11}}}{8-p_{11}} - \frac{4 d_{12}}{9} \frac{\left( - \tau\right)^{1-p_{12}}}{7-p_{12}} + \frac{4 d_{22}}{9} \frac{\left( - \tau\right)^{-p_{22}}}{6-p_{22}} \right] \, ,
\end{align}
where the constant terms are left undetermined in the general case, 
but depend on $\tau_{\mathrm{E}}$ and the powers $p_{ij}$. We have to keep these constant terms because they can be dominant when the smallest power appearing in an expansion of Eq.~\eqref{eq:asympt_Iab_separated} is positive. For instance, when $p_{11}=p_{12}=p_{22}=6.1$, a case considered below, we have $I_{dd} \simeq C_{dd}$ at late times. Note that while in principle we should have two terms in $p_{12}$, they come with the same power because $p_{g_1} + p_{d_2} = p_{g_2} + p_{d_1}$. Moreover, the integrals have a very organised structure where the leading power of the ratios between the terms coming from different diffusion terms in $I_{ab}$ does not depend on $a$ and $b$. This means that if a term dominates in one of the $I_{ab}$ it dominates in all. We define the exponent
\begin{equation}
\label{def:exponent_q}
   q = \mathrm{max} \left( p_{22} , p_{12}-1,p_{11}-2 \right) \, ,
\end{equation}
and we then have to distinguish four cases depending on the value of $q$:
\begin{align}
\label{eq:asympt_Iab}
\begin{split}
I_{gg} & \simeq  \tilde{I}_{gg} \left( - \tau \right)^{-q} \, , \quad I_{gd} \simeq \tilde{I}_{gd} \left( - \tau \right)^{3-q} \quad I_{dd} \simeq \tilde{I}_{dd} \left( - \tau \right)^{6-q} \quad \mathrm{for} \quad  q>6 \, ,\\
I_{gg} & \simeq  \tilde{I}_{gg} \left( - \tau \right)^{-q} \, , \quad I_{gd} \simeq \tilde{I}_{gd} \left( - \tau \right)^{3-q} \quad I_{dd} \simeq C_{dd} \quad \mathrm{for} \quad  6>q>3 \,  , \\
I_{gg} & \simeq  \tilde{I}_{gg} \left( - \tau \right)^{-q} \, , \quad I_{gd} \simeq C_{gd} \quad I_{dd} \simeq C_{dd} \quad \mathrm{for} \quad  3>q>0 \,  , \\
I_{gg} & \simeq  C_{gg} \, , \quad I_{gd} \simeq C_{gd} \quad I_{dd} \simeq C_{dd} \quad \mathrm{for} \quad  q<0 \,  .
\end{split}
\end{align}
where the coefficients  $\tilde{I}_{gg} (p_{ij}) $ are constant and depend on the precise values of the powers $p_{ij}$. We go from one case to the other when an integral stops diverging, e.g. for $q<6$, $I_{dd}$ is convergent and the constant term is the converged integral. In general all the constants that appear as dominant are converged integrals $C_{ab} = I_{ab}(0)$. Finally, using the positivity conditions~\eqref{eq:pos_Iab} guaranteed by CP-divisibility in this late-time limit, we have the following
\begin{align}
\label{eq:pos_Iab_asympt}
\begin{split}
\tilde{I}_{gg} & \geq 0 \, , \quad \tilde{I}_{dd} \geq 0 \,, \quad \tilde{I}_{gg} \tilde{I}_{dd} -\tilde{I}_{gd}^2 \geq 0 \quad \mathrm{for} \quad  q>6 \, ,\\
\tilde{I}_{gg} & \geq 0 \, , \quad C_{dd} \geq 0 \,,\quad \mathrm{for} \quad  6>q>0 \, , \\
C_{gg} & \geq 0 \, , \quad C_{dd} \geq 0 \,, \quad C_{gg} C_{dd} -C_{gd}^2 \geq 0 \quad \mathrm{for} \quad  q<0 \, . 
\end{split}
\end{align}

\subsubsection{Late-time covariance matrix}

We approximate the covariance matrix $\cov$ at late time starting from Eq.~\eqref{eq:cov_gd}. A key point to note is that at late time, both modes $\vec d$ and $\vec g$ satisfy $a_1/a_2\propto(-\tau)$, as can be read off from Eq.~\eqref{eq:asympt_gd}. The $v$ component is thus suppressed by one power of $(-\tau)$ with respect to the $\pi$ component.

We can make this ratio apparent by extracting the dominant power for both modes. Define
\begin{equation}
\label{eq:rescaled_modes}
\vec{d} = (-\tau)  \vec{\tilde{d}}  \, , \quad \vec{g}= (-\tau)^{-2} \vec{\tilde{g}} \, .
\end{equation}
Inserting in Eq.~\eqref{eq:cov_gd}, we get
\begin{equation}
\cov = \tau^{-4} \left( 1 +  I_{dd}\right) \vec{\tilde{g}} \vec{\tilde{g}}^{\,T} + \tau^2 \left( 1 +  I_{gg}\right)  \vec{\tilde{d}} \vec{\tilde{d}}^{\,T}  - \left(-\tau\right)^{-1} I_{gd}\left( \vec{\tilde{d}} \vec{\tilde{g}}^{\,T} + \vec{\tilde{g}} \vec{\tilde{d}}^{\,T} \right) \, ,
\end{equation}
where all matrices now assume the same asymptotic form
\begin{equation}
\label{eq:gd_mat}
\vec{\tilde{a}} \vec{\tilde{b}}^{\,T} \simeq \mathrm{diag}\left[(-\tau),1\right] \begin{pmatrix}
   c_{a_1} c_{b_1}  & c_{a_1} c_{b_2} \\
   c_{a_2} c_{b_1}  & c_{a_2} c_{b_2} 
\end{pmatrix} \mathrm{diag}\left[(-\tau),1\right] \, .
\end{equation}
We can thus approximate the whole matrix $\cov$ by only comparing the powers in front. We have
\begin{align}
\begin{split}
\label{eq:asympt_cov}
\cov & \simeq e^{(q-2) N} \left[ \tilde{I}_{dd} \vec{\tilde{g}} \vec{\tilde{g}}^{\,T} + \tilde{I}_{gg} \vec{\tilde{d}} \vec{\tilde{d}}^{\,T} - \tilde{I}_{gd} \left(\vec{\tilde{d}} \vec{\tilde{g}}^{\,T} + \vec{\tilde{g}} \vec{\tilde{d}}^{\,T}\right) \right] \quad \mathrm{for} \quad  q>6 \, , \\
& \simeq e^{4 N} \left( 1 +  C_{dd}\right) \vec{\tilde{g}} \vec{\tilde{g}}^{\,T} \quad \mathrm{for} \quad  q<6 \, , 
\end{split}
\end{align}
where we used the number of $e$-folds~\eqref{def:efolds} as a time-variable. This expansion might fail if one of the coefficients appearing in front of the powers cancel. For $q<6$, Eqs.~\eqref{eq:pos_Iab_asympt} gives $C_{dd}\geq 0$ so $1 +  C_{dd}$ cannot vanish. For $q>6$, the diagonal coefficients in the expansion above cannot vanish, but that requires to use a finer limit of CP-divisibility conditions than Eqs.~\eqref{eq:pos_Iab_asympt} which we carry out it in Appendix~\ref{app:limit_CP}.

In physical terms, because both in the growing and decaying modes, the momentum $\pi$ dominates over the Mukhanov-Sasaki variable $v$ by a factor $e^N$, at the level of the covariance matrix this translates as a late-time hierarchy $\cov_{22}/ \cov_{12} \sim \cov_{12}/ \cov_{11} \sim e^{N}$ where the fluctuations in the momentum $\ph$ dominate in all situations. This can be checked directly from Eq.~\eqref{eq:asympt_cov}.

\subsubsection{Late-time squeezing parameters}

We use these expansions to compute late-time approximations for the squeezing parameters. First we use Eq.~\eqref{eq:det_Iab} to compute the purity
\begin{align}
\begin{split}
\label{eq:asympt_pur}
\pur^{-1} & \simeq e^{ (2q -6) N } \left(\tilde{I}_{gg} \tilde{I}_{dd} - \tilde{I}_{gd}^2 \right)\quad \mathrm{for} \quad  q>6 \, ,\\
& \simeq e^{ q N}  \left(1 + C_{dd}\right) \tilde{I}_{gg} \quad \mathrm{for} \quad  6>q>0 \, , \\
& \simeq 1 + C_{gg} + C_{dd} +  C_{gg} C_{dd} - C_{gd}^2 \quad \mathrm{for} \quad  q<0 \, . 
\end{split}
\end{align}
For $q<0$, Eqs.~\eqref{eq:pos_Iab_asympt} guarantee that the dominant coefficient cannot vanish. However for $6>q>0$ it does vanish if $\tilde{I}_{gg}=0$ or for $q>6$ when the bound is saturated i.e. $\tilde{I}_{gg} \tilde{I}_{dd} = \tilde{I}_{gd}^2$. In Appendix~\ref{app:limit_CP}, 
we show that this can happen, but only if the diffusion is fine-tuned to act exclusively on the growing or decaying mode at leading order $\tilde{I}_{dd} =0$ or $\tilde{I}_{gg} =0$. 

Let us comment on the generic case where Eq.~\eqref{eq:asympt_pur} is valid. First, the behaviour of the purity changes depending on the exponent $q$ defined in Eq.~\eqref{def:exponent_q}. This reveals an asymmetry in the effect of different diffusion. For example, while a diffusion of momentum with a power $p_{11}=0.5$ would lead to a constant purity, the same strength of diffusion in position $p_{22} = 0.5$ leads to an exponentially suppressed purity. This asymmetry originates in the de Sitter Hamiltonian~\eqref{eq:H_dS} which at late time carries a divergent term in, and only in, its $11$ component. Second, the conditions to get an exponentially small purity are rather weak. Since the powers $p_{ij}$ enter the kernels as $3-p_{ij}$ in Eq.~\eqref{eq:param_kernels}, the condition $q>0$ does not even require the diffusion kernels to grow in time. For instance for $p_{22} = 0.5$, we have a kernel that is exponentially suppressed in the number of $e$-folds $\mathsf{D}_{22} \propto e^{- 2.5 N}$ and it suffices to erase purity efficiently. Let us take the logarithm of the purity to get a tendency to check in plots
\begin{align}
\begin{split}
\label{eq:asympt_log_pur}
- \ln \pur & \simeq \left( 2 q - 6 \right) N  \quad \mathrm{for} \quad  q>6 \, ,\\
& \simeq q N \quad \mathrm{for} \quad  6>q>0 \, , \\
& \simeq \mathcal{O}(1) \quad \mathrm{for} \quad  q<0 \, .
\end{split}
\end{align}

To discuss the squeezing parameter, we need to compute an expansion of the trace. We can either use Eq.~\eqref{eq:tr_Iab} or directly take the trace of Eq.~\eqref{eq:asympt_cov} which gives
\begin{align}
\begin{split}
\label{eq:asympt_tr}
\Tr \cov & \simeq  \left( - \tau \right)^{2 - q} \left( \frac{4}{9} \tilde{I}_{gg} + \tilde{I}_{dd} - \frac{4}{3} \tilde{I}_{gd} \right)\quad \mathrm{for} \quad  q>6 \, ,\\
& \simeq \left( - \tau \right)^{- 4} \left(1 + C_{dd}\right) \quad \mathrm{for} \quad q<6 \, ,
\end{split}
\end{align}
where we used the values of the coefficients given in Eqs.~\eqref{eq:asympt_c_p}. CP-divisibility guarantees that the dominant coefficient is positive in both cases. For $q<6$, 
it comes from Eqs.~\eqref{eq:pos_Iab_asympt}, $1 + C_{dd} \geq 1$. For $q>6$, 
we show it in Appendix~\ref{app:limit_CP}. Using the above equations in the generic case, we can then compute the asymptotic behaviour of the squeezing parameter $r$ using Eq.~\eqref{eq:r_tr_det}. We find that the argument of the hyperbolic function always diverges so we expand directly
\begin{align}
\label{eq:asympt_r}
\begin{split}
r & \simeq \frac{N}{2}  + \mathcal{O}(1) \quad \mathrm{for} \quad  q>6 \, ,\\
& \simeq  \left(2-\frac{q}{4}\right) N + \mathcal{O}(1)  \quad \mathrm{for} \quad  6>q>0 \, , \\
& \simeq 2 N + \mathcal{O}(1) \quad \mathrm{for} \quad  q<0 \, . 
\end{split}
\end{align}
This allows us to estimate the asymptotic level of desqueezing by comparing with the free case
\begin{align}
\label{eq:asympt_desqueezing}
\begin{split}
\frac{r - r^{\mathrm{free}} }{r^{\mathrm{free}} } & = - \frac{3}{4} + \mathcal{O} \left( 1 / N \right) \quad \mathrm{for} \quad  q>6 \, ,\\
& = - \frac{q}{8} + \mathcal{O} \left( 1 / N \right)
\quad \mathrm{for} \quad  6>q>0 \, , \\
& = \mathcal{O} \left( 1 / N \right) \quad \mathrm{for} \quad  q<0 \, .
\end{split}
\end{align}
Eq.~\eqref{eq:asympt_desqueezing} demonstrates that diffusion can suppress the level of squeezing by at maximum $75 \%$ which is reached in the case $q>6$ where the noise dominates all quadratures. The precise expressions above fail in finely tuned cases where diffusion is aligned with either growing or decaying mode so that the leading order in the determinant is smaller than that given in Eq.~\eqref{eq:asympt_pur}. However by Eq.~\eqref{eq:r_tr_det}, for a given trace, a determinant smaller than expected leads to a larger squeezing parameter, so that the $75\%$ bound still holds. In summary, comparing with the behaviour of the purity~\eqref{eq:asympt_pur}, we see that, under the weak condition $q>0$ and except in finely tuned cases where it is aligned with growing or decaying modes, diffusion gives an exponentially suppressed purity but, by Eq.~\eqref{eq:asympt_r}, still allows squeezing to grow linearly in the number of $e$-folds. 

Finally we show that the behaviour of the squeezing angle $\varphi$ is essentially unaffected by diffusion: it always goes exponentially fast to $0$. Since $\varphi$ encodes the direction of maximal fluctuations, this means that, even in the presence of diffusion, the fluctuations of $\ph$ 
grow faster than that of $\vh$, which we have already discussed below Eq.~\eqref{eq:asympt_cov}. To get a precise mathematical expression, 
we insert the component of that expansion in Eq.~\eqref{eq:phi_cov} and inverting the $\tan$ around $0$, 
we get
\begin{align}
\begin{split}
\label{eq:asympt_phi}
\varphi & \simeq - e^{-N} \frac{\tilde{\cov}_{12}}{\tilde{\cov}_{22}} \quad \mathrm{for} \quad  q>6 \, , \\
& \simeq - e^{-N} \quad \mathrm{for} \quad  q<6 \, ,
\end{split}
\end{align}
where we used the number of $e$-folds and defined
\begin{subequations}
\begin{align}
\tilde{\cov}_{12} & =  \tilde{I}_{dd} - \frac{2}{9} \tilde{I}_{gg} - \frac{1}{3} \tilde{I}_{gd} \, , \\
\tilde{\cov}_{22} & = \tilde{I}_{dd} + \frac{4}{9} \tilde{I}_{gg} - \frac{4}{3} \tilde{I}_{gd} \, .
\end{align}
\end{subequations}
In this case, 
we show in Appendix~\ref{app:limit_CP} that while the expressions above give $\tilde{\cov}_{22}>0$, they can give $\tilde{\cov}_{12}=0$. In this case, 
Eq.~\eqref{eq:asympt_phi} fails to capture the leading order. Since that does not affect the physical result that the squeezing angle always goes to $0$, 
we do not compute the next order to get a correct expansion for that special case.

\subsubsection{Numerical illustrations}

Using the numerical methods described in Sec.~\ref{sec:num_methods}, 
we solve the evolution of the quantum state. Our goal is to illustrate the features identified analytically. For these illustrations, 
we will fix a few parameters to restrict the large space of parameters. First, in a microphysical derivation of our Lindblad equation, 
the $\sk_0$ parameter would be suppressed by the coupling between the inflationary perturbations and the unobserved environment, which has to be small for analysis to make sense. In~\cite{Martin:2018zbe}, it comes suppressed by the square of the coupling, and in~\cite{Burgess:2022nwu,Burgess:2025dwm} by the square of the Hubble parameter times the first slow-roll parameter. As a result, 
we will take $\sk_0$ to be small here, we pick an arbitrary value of $\sk_0 = 10^{-6}$. Next, we will also fix the time $N_{\mathrm{E}} = - \ln \left( - \tau_{\mathrm{E}} \right)$ at which the non-unitary contributions start to act. We take them to start being relevant slightly before Hubble crossing. In addition note that as long as we consider time-dependences of the non-unitary terms such that $3-p<0$, the choice of $N_{\mathrm{E}}$ is innocuous since the terms would be exponentially suppressed before Hubble crossing $N<0$. We fix an arbitrary value of $N_{\mathrm{E}} = -3$.

\begin{figure}[h]
  \centering
  \includegraphics[width=0.7\textwidth]{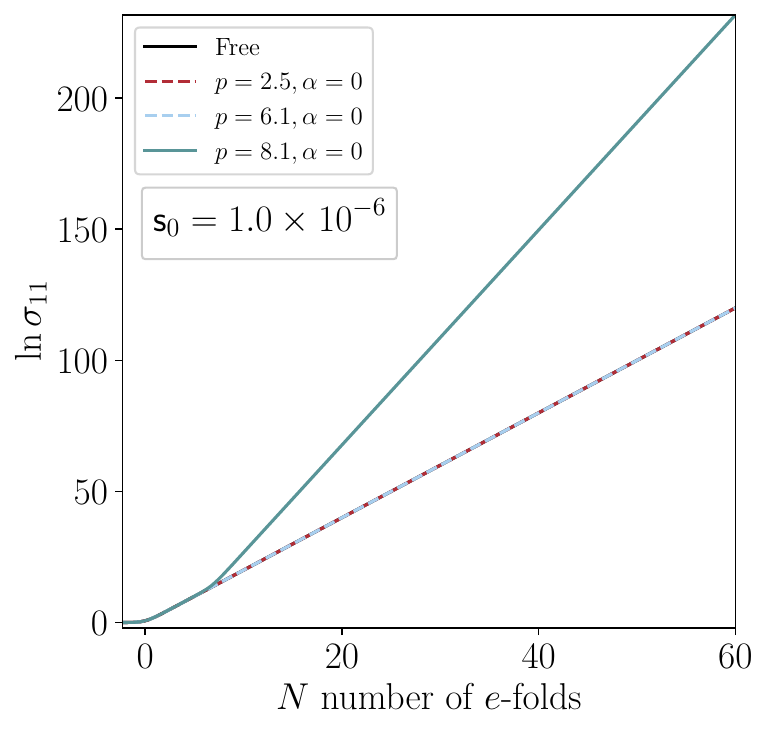}
  \caption{Logarithm of $\cov_{11}$ as a function of number of $e$-fold in the presence of equal diffusion on position and momentum $\mathsf{D}_{11}=\mathsf{D}_{22}$ and no cross-diffusion $\mathsf{D}_{12}=0$. For not too rapidly growing diffusion $p<6$, the late-time tendency is the same as in the unitary case and the constant rescaling is small for $\sk_0 = 10^{-6}$ so the curves are on top of each other. $p=8.1>6$ leads to a clearly separated asymptotic behaviour.
  \label{fig:cov11_diffusion}
  }
\end{figure}

Having fixed these parameters, 
let us first consider how the non-unitary terms change the value of $\cov_{ij}$ i.e. the $2$-point functions of the Mukhanov-Sasaki variable, directly connected to observations, and its conjugate momentum. In Fig.~\ref{fig:cov11_diffusion}, 
we show the evolution of $\cov_{11}$ for different time-dependence $p$ and different type of diffusion. This figure may be surprising at first given that, by Eq.~\eqref{eq:evo_quadrature}, diffusion corresponds to an injection of noise so all quadratures should grow. Yet, as long as the diffusion terms do not grow too fast $p<6$, in agreement with the findings of Eq.~\eqref{eq:asympt_cov}, diffusion only rescales the unitary value $\cov_{ij}^{\mathrm{u}}$ of the power spectra by a constant term. Although we did not compute explicitly, this constant is proportional to $\sk_0$ which is small: $\cov_{11}$ left almost unaffected. The same observations hold for the other $2$-point functions, but we do not plot them as this would not bring additional information. The main lesson is that the injection of noise by definition can proceed without changing much the power spectra which are the relevant input for late-time cosmology.

\begin{figure}[h]
  \centering
  \includegraphics[width=0.49\textwidth]{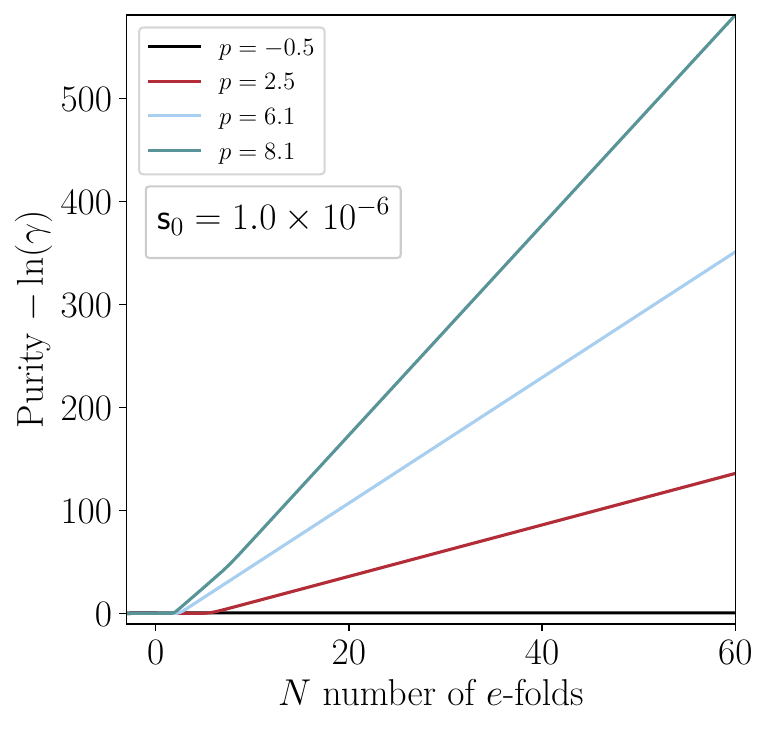}
    \includegraphics[width=0.49\textwidth]{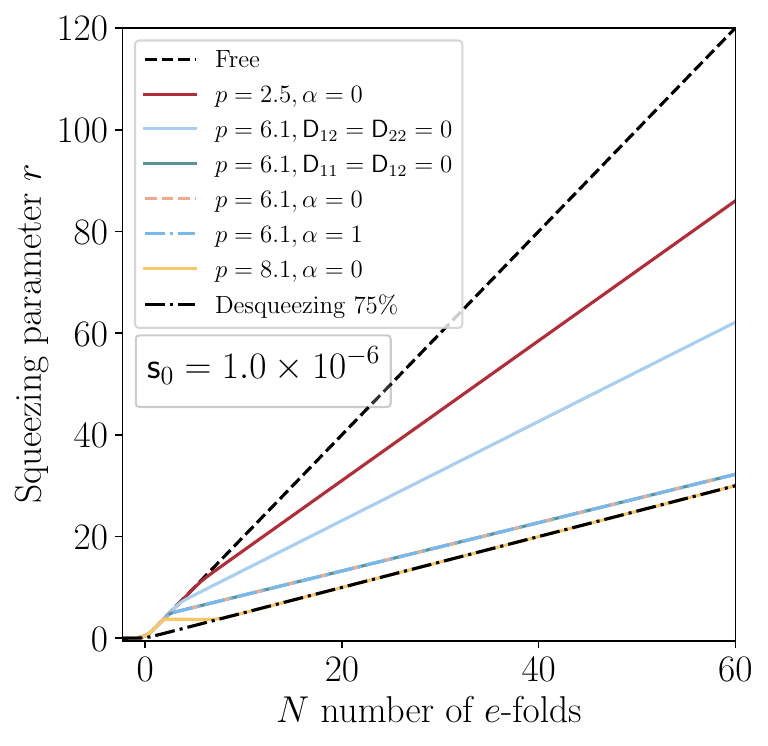}
  \caption{(Left) Opposite of the logarithm of the purity $- \ln (\pur)$ in the presence of diffusion as a function of the numbers of $e$-folds. (Right) Squeezing parameter $r$ in the presence of diffusion as a function of the numbers of $e$-folds. For $p=6.1$ the curves stack-up on the case with position diffusion only $\mathsf{D}_{22} \propto e^{(p-3)N}, \, \mathsf{D}_{11}=\mathsf{D}_{12}=0$, which is explained in the text.}
  \label{fig:gamma_r_diffusion}
\end{figure}

On the other hand, for the same set of parameters, the purity $\pur$ and the squeezing parameter $r$, shown in Fig.~\ref{fig:gamma_r_diffusion}, are strongly affected. This reflects our findings of Eqs.~\eqref{eq:asympt_log_pur} and~\eqref{eq:asympt_r}. First, for not too rapidly suppressed diffusion $p>0$, 
the purity $\pur$ decays exponentially in the number of $e$-folds. This is expected and this exponential suppression is often~\cite{Burgess:2022nwu,Burgess:2025dwm} taken as a proof of the efficiency of the decoherence process. Second, the squeezing parameter $r$ keeps growing albeit at a rate reducing as the diffusion time-dependence is ramped up. However, this asymptotic value is found to be never less than $25 \%$ of the unitary case value, which is reached for $p>6$. The right panel of Fig.~\ref{fig:gamma_r_diffusion} also shows that, at equal time-dependence, the diffusion in position is the one which affects the squeezing parameter most strongly and extra diffusion in momentum or correlated one, have no effect: all curves line up on the position diffusion case. This can be directly understood from Eqs.~\eqref{eq:asympt_log_pur} and~\eqref{eq:asympt_r}, which show that late-time behaviours only depend on the exponent $q$ to describe the late-time dynamics. The value of this exponent~\eqref{def:exponent_q} is largest in the presence of position diffusion $q=p$. This hierarchy is visible in the expansions~\eqref{eq:asympt_Iab_separated} where the position diffusion causes a noise integral growing $e^N$ faster than correlated diffusion and $e^{2N}$ faster than momentum diffusion. Position diffusion dominates and it sets the value of the exponent $q$ of to $q=p$.

Finally we do not show the behaviour of the squeezing angle $\varphi$ as in all cases the curves stack-up on the free case curve and go to $0$ exponentially fast, in agreement with Eq.~\eqref{eq:asympt_phi}.

\subsection{Effect of friction}

So far we had neglected friction by setting $\fk=0$. In this section, 
we analyse numerically the effect that friction has on our quantum state and show that, when relevant, friction leads to a drastic change of regime for the dynamics.

\subsubsection{Analytics: Friction-dominated dynamics}

In Sec.~\ref{sec:num_friction} below we show numerically that friction can drive the state to a fixed point where purity and squeezing parameter reach a constant value. In this section, 
we demonstrate that result analytically in the restricted setup of our numerical analysis given by Eqs.~\eqref{eq:matD_common}. We first identify when friction can have such a large effect. We work in the restricted case of a common time-dependence for all kernels as given by Eqs.~\eqref{eq:param_kernels}. For the diffusion this gives
\begin{equation}
\Ck \left(\tau \right) =  - 4 \sk \left( \tau \right) \Omega \begin{pmatrix}
        1 & \alpha\\
        \alpha &1
    \end{pmatrix} \Omega = 4 \sk \left( \tau \right) M \quad \mathrm{with} \quad M=\begin{pmatrix}1&-\alpha\\-\alpha&1\end{pmatrix} \, ,
\end{equation}
where we defined the constant matrix $M$ for convenience in the computations below. Considering Eq.~\eqref{eq:cov_dS_matB}, friction enters through $e^{- 4 F_{\mathrm{dS}}}$ as an overall factor of the covariance matrix and through $e^{4 F_{\mathrm{dS}}}$ in the noise integrals of Eq.~\eqref{def:I_ab}. From Eq.~\eqref{eq:Fk_dS}, 
we see that $e^{\pm 4 F_{\mathrm{dS}}}$ go to a constant at late time for $p<4$ and while they diverge or go to $0$ for $p>4$. Intuitively only in this second case, does friction give a dominant contribution. In this case we have
\begin{equation}
e^{- 4 F_{\mathrm{dS}}} = C_F \exp \left( - \frac{4}{\left(p-4 \right) } \frac{1}{\epsilon \left(\tau \right)} \right) \, ,
\end{equation}
where $C_F = \exp \left( \frac{2  \beta \sk_0}{\left(p -4 \right)  \left( - \tau_{\mathrm{E}}  \right)^{p -4 } } \right)$ is a constant and we defined
\begin{equation}
\label{def:epsilon}
\epsilon (\tau) = - \frac{1}{\tau \fk(\tau) } = \frac{2}{\beta \sk_0} \left(  - \tau \right)^{p-4} \, .
\end{equation}
which is small at late time for $p>4$. The time-dependence of this friction term is controlled by $\epsilon$ and in our derivations we will have to compare this integrand with powers of $\tau$ so we note these two cases: if $p>5$ we have  $1 \gg -\tau \gg \epsilon $, but if $p<5$ we have $1 \gg \epsilon \gg - \tau$.

Since $e^{\pm 4 F_{\mathrm{dS}}}$ is exponential in $\tau$, while the diffusion terms in $\mathsf{D}$ and the Hamiltonian terms are all powers of $\tau$, we expect friction to play the dominant role in the expressions. For instance we expect the noise integrals to be this exponential term times powers of $\tau$, roughly $I_{ab} (\tau) \sim e^{4 F_{\mathrm{dS}} (\tau)} \times ( \text{powers of } \tau)$. We make this intuition precise in Appendix~\ref{app:Iab_asympt_friction} by working directly at the level of the matrix $B_{\mathrm{dS}} $ in Eq.~\eqref{eq:matB_dS}. For $p>4$ we have
\begin{equation}
\label{eq:asympt_matB_dS}
B_{\mathrm{dS}} \left( \tau \right) \simeq \frac{e^{4 \Fk_{\mathrm{dS}}}}{\beta} S_{\mathrm{dS}}^{-1}  \left\{  M + \frac{\mathcal{T}(M)}{4 \fk}  +  \frac{1}{4 \fk} \left[ \frac{\mathcal{T}^2(M)}{4 \fk} - \frac{\dd}{\dd \tau} \left(  \frac{\mathcal{T}(M)}{4 \fk}  \right)  \right]  \right\} \left(S_{ \mathrm{dS}}^{-1}\right)^{T}   \, ,
\end{equation}
where all terms are evaluated at $\tau$ and we defined
\begin{equation}
\label{def:T_op}
\mathcal T(X)=\Omega H\,X+X\,(\Omega H)^{T} \, . 
\end{equation}
Because we have taken out both the exponential $e^{4 \Fk_{\mathrm{dS}}}$ and the terms in $S_{\mathrm{dS}}$ it makes evaluation of $\cov$ in Eq.~\eqref{eq:cov_dS_matB} easy. We get
\begin{equation}
\cov \simeq \frac{1}{\beta}  \left\{   M + \frac{\mathcal{T}(M)}{4 \fk}  +  \frac{1}{4 \fk} \left[ \frac{\mathcal{T}^2(M)}{4 \fk} - \frac{\dd}{\dd \tau} \left(  \frac{\mathcal{T}(M)}{4 \fk}  \right)  \right] \right\} \, ,
 \end{equation}
where we dropped the free state terms since they are exponentially damped by the friction term so are exponentially smaller than the ones kept here. Next we should explicitly expand each term at late time, but we have to be careful to keep track both of powers of $\epsilon$ and of $(-\tau)$ since their ordering depends on the value of $p$. We have
\begin{align}
\label{eq:exp_eps_cov}
\begin{split}
\cov_{11} & = \frac{1}{\beta} - \frac{\alpha}{2 \beta} \epsilon (\tau) \left( - \tau \right) + \frac{1}{4 \beta} \epsilon^2 (\tau)  + \mathcal{O}\left( \epsilon^2 \tau,  \epsilon^3  \right)  \, , \\
\cov_{12} & = - \frac{\alpha}{\beta} + \frac{1}{2 \beta} \frac{\epsilon (\tau)}{\left( - \tau \right)} + \frac{p-5}{8 \beta} \frac{\epsilon^2 (\tau)}{\left( - \tau \right)}  + \mathcal{O}\left( \epsilon^2 , \frac{\epsilon^3}{\tau} \right)  \, , \\
\cov_{22} & = \frac{1}{\beta} - \frac{\alpha}{\beta} \frac{\epsilon (\tau)}{\left( - \tau \right)} + \frac{1}{2 \beta} \frac{ \epsilon^2 (\tau)}{\tau^2} + \mathcal{O}\left(\epsilon \tau , \frac{\epsilon^2}{\tau} , \frac{\epsilon^3}{\tau^2} \right)  \, .
\end{split}
\end{align}
We pause to point out a subtlety of this expansion in successive order of $\epsilon$. Each term comes dressed with powers of $\tau$ and so in principle a higher order in $\epsilon$ can dominate over a lower order if its power of $\tau$ is smaller. For instance, for $p<6$, we have $\epsilon^{2} \tau^{-2} \gg \epsilon$. How can we then guarantee that when stopping the expansion at $\epsilon^2$ like we did, we are not missing larger terms that would come at $\epsilon^3$? In Appendix~\ref{app:Iab_asympt_friction}, we show that, at any order in $\epsilon$, the lowest power of $\tau$ that can appear in $\cov_{11}$ is $\tau^0$, in $\cov_{12}$ is $\tau^{-1}$ and in $\cov_{22}$ is $\tau^{-2}$. Thus since in Eqs.~\eqref{eq:exp_eps_cov} the terms in $\epsilon^2$ have the lowest possible power of $\tau$ for each component, the next order in $\epsilon$ is at least smaller by a factor of $\epsilon$ than that term. On the other hand, the subdominant terms in $\tau$ might be smaller than than the next-order term in $\tau$ and $\epsilon$, which is why we gathered them in the $\mathcal{O}$. We emphasise that this point is not pedantry as it forbids us to truncate the expansion at order $\epsilon$. Indeed, for $p<5$ the term in $\epsilon^2/\tau^2$ in $\cov_{22}$ dominates over that in $\epsilon/\tau$. We next use these expansions to get an expansion of the determinant. Distinguishing cases, we get in terms of the number of $e$-folds
\begin{align}
\label{eq:exp_eps_cov_pless5}
\begin{split}
\cov_{11} & = \frac{1}{\beta} + \mathcal{O}\left( e^{2(4-p)N} \right)  \, , \\
\cov_{12} & =  \frac{1}{2 \beta} \frac{2}{\beta \sk_0} e^{(5-p)N} + \mathcal{O}\left( 1, e^{(9-2p)N} \right)  \, , \\
\cov_{22} & = \frac{1}{2 \beta} \frac{4}{\beta^2 \sk_0^2} e^{2(5-p)N}+ \mathcal{O}\left( e^{(5-p)N} , e^{(14-3p)N}\right)  \, ,
\end{split}
\end{align}
for $4<p<5$, and
\begin{align}
\label{eq:exp_eps_cov_pmore5}
\begin{split}
\cov_{11} & = \frac{1}{\beta} + \mathcal{O}\left( e^{(3-p)N} \right)  \, , \\
\cov_{12} & =  - \frac{\alpha}{\beta}  + \mathcal{O}\left( e^{(5-p)N} \right)  \, , \\
\cov_{22} & = \frac{1}{\beta} + \mathcal{O}\left( e^{(5-p)N} \right)  \, ,
\end{split}
\end{align}
for $p>5$. In this second case the covariance matrix goes to a constant. We next use the expansion in $\epsilon$ and $\tau$ to get an expansion of the determinant. We get
\begin{equation}
\label{eq:exp_eps_det}
\det \cov = \frac{1-\alpha^2}{\beta^2} + \frac{1}{4 \beta^2} \frac{\epsilon^2 (\tau)}{\tau^2} + \mathcal{O}\left( \epsilon^2 , \frac{\epsilon^3}{\tau^2} \right) \, .
\end{equation}
Note here that the term in $\epsilon$ cancelled out so the dominant term is at $\epsilon^2$ and that if $p<5$ this term diverges so it must be kept. Since this also an expansion in $\epsilon$ dressed with powers of $\tau$, 
we should address its validity as we did for the components. While the determinant contains the square of components because it reads $\det \cov = \cov_{11} \cov_{22} - \cov_{12}^2$, so a direct counting shows that the lowest power of $\tau$ that a term can have is $\tau^{-2}$. Thus the term $\epsilon^2/\tau^2$ dominates any term of higher order in $\epsilon$ and the expansion is valid. Distinguishing cases,  $p<5$ for which $\epsilon / (-\tau) \gg 1$ and $p>5$ for which $\epsilon / (-\tau) \ll 1$, we get
\begin{align}
\begin{split}
\label{eq:exp_eps_pur}
\pur^{-1} & = \frac{1}{\beta^4 \sk_0^2} e^{2(5-p)N}  + \mathcal{O}(e^{-\left[3(p-5) + 1 \right]N},1) \quad \mathrm{for} \quad 4<p<5 \, , \\
& = \frac{1-\alpha^2}{\beta^2} + \mathcal{O}(e^{-2(p-5)N}) \quad \mathrm{for} \quad p>5 \, , \\
\end{split}
\end{align}
in terms of the number of $e$-folds. Similarly for the trace, see Appendix~\ref{app:squeezing_asympt_friction} for details, we get
\begin{equation}
\label{eq:exp_eps_tr}
\Tr \cov = \frac{2}{\beta} - \frac{\alpha}{\beta} \frac{\epsilon (\tau)}{\left( - \tau \right)} + \frac{ \epsilon^2 (\tau)}{2 \beta \tau^2} + \mathcal{O}\left( \frac{\epsilon^2}{\tau} , \frac{\epsilon^3}{\tau^2} \right) \, .
\end{equation}
The presence of the $\epsilon^2/\tau^2$ guarantees that our expansion is safe. Next we compute the squeezing parameter using Eq.~\eqref{eq:r_tr_det}. We have
\begin{align}
\begin{split}
\label{eq:exp_eps_r}
r & = \frac{5-p}{2} N + \frac{1}{2} \ln   \left( \frac{2}{\beta \lvert \sk_0 \rvert} \right) + o(1) \quad \mathrm{for} \quad 4<p<5 \, , \\
& = \frac{1}{2}  \mathrm{arctanh} \left(\lvert \alpha \rvert \right) + \mathcal{O}(e^{-(p-5)N} ) \quad \mathrm{for} \quad p>5 \, ,
\end{split}
\end{align}
in terms of the number of $e$-folds and where the second line is well-defined since by CP-divisibility~\eqref{eq:CP_div_common} we have $\alpha^2\leq1$.  We then compute the late-time behaviour of the squeezing angle in the presence of friction we get
\begin{align}
\begin{split}
\label{eq:exp_eps_phi}
\varphi & \simeq  - \frac{\beta \sk_0}{2} e^{-(5-p)N} \quad \mathrm{for} \quad 4<p<5 \, , \\
& \simeq \mathrm{sign} (\alpha) \frac{\pi}{4} + \mathcal{O}(e^{-(p-5)N} ) \quad \mathrm{for} \quad p>5 \, ,
\end{split}
\end{align}
see Appendix~\ref{app:squeezing_asympt_friction} for details. In the friction-dominated regime the squeezing angle is not $0$ anymore but $\pi/4$. This is easily understood in terms of level of fluctuation of the quadratures. Eqs.~\eqref{eq:exp_eps_cov} shows that the fluctuations of the momentum and position become equal $\cov_{11} \sim \cov_{22} \sim 1/\beta$,  so the ellipse should be diagonal and $\varphi \sim \pm \pi/4 \, [\pi]$.

In summary, for $p>4$, friction induces a qualitative change of the asymptotic quantum state. First, for $4<p<5$ while the purity is exponentially suppressed $\pur \propto e^{-2(5-p)N}$, it is exponentially larger than for a diffusion alone with the same time-dependence, Eq.~\eqref{eq:asympt_log_pur} gives $\pur \propto e^{-p N}$. Similarly, squeezing keeps growing $r \propto (5-p) N/2$, but the desqueezing relative to the unitary case $r \propto 2 N$ is larger than the $75\%$ upper-bound of the diffusion only case. No qualitative difference is observed for $\varphi$ in this regime. Second, when $p>5$, the change of behaviour is drastic: both $r$ and $\gamma$ go to a constant at late time, and $\varphi$ goes to $\pm \pi/4$ rather than vanishing. Unlike in the regime $4<p<5$, and in the presence of diffusion only, the late-time values of $r$ and $\gamma$ depend on $\alpha$, i.e. on the amount of correlated noise injected. At fixed $\beta$, these values interpolate between an unsqueezed state with the lowest purity, $\pur = \beta^2$, for $\alpha = 0$, and a pure squeezed state when $\alpha^2 + \beta^2 = 1$. For $r$ it is clear from Eq.~\eqref{eq:exp_eps_r}: at $\alpha=0$ the squeezing goes back to vacuum level $r=0$ while it diverges in the limit $\alpha\to 1$, although this second limit is subtle (see below). For the purity we rewrite
\begin{equation}
\label{eq:exp_eps_r_cst}
\det \cov_{\infty} = 1 + \frac{1 - \left(\alpha^2 + \beta^2\right)}{\beta^2} \, .
\end{equation}
Thus CP-divisibility~\eqref{eq:CP_div_common} gives, at fixed $\beta$, $\frac{1}{\beta^2} \geq \det \cov_{\infty}\geq 1$ where the lower bound $1$, corresponding to a pure state, is reached when we ramp up $\alpha$ to saturation $\alpha^2 + \beta^2=1$, and the upper bound, $1/\beta^2$ is obtained by taking $\alpha \to 0$. Note that the limit of maximally correlated noise $\alpha \to 1$ is singular since CP-divisibility then requires $\beta \to 0$. Getting an estimate of the behaviours of squeezing parameters in this limit would require a separate analysis that we do not conduct here.

\subsubsection{Numerical illustrations}
\label{sec:num_friction}

\begin{figure}[h!]
  \centering
  \includegraphics[width=0.7\textwidth]{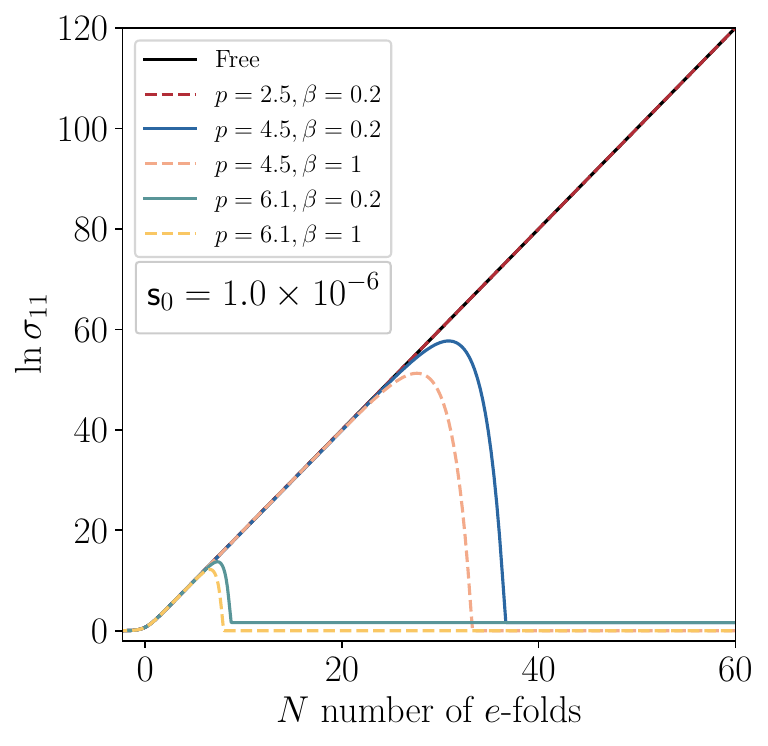}
  \caption{Logarithm of $\cov_{11}$ as a function of number of $e$-fold in the presence of equal diffusion on position and momentum $\mathsf{D}_{11}=\mathsf{D}_{22}$, no cross-diffusion $\mathsf{D}_{12}=0$, and friction $\fk = \beta \mathsf{D}_{22}$. We took $\alpha=0$ in all cases. For $p>4$ friction dominates and stops the growth of the fluctuations which reach a constant value asymptotically.
  \label{fig:cov11_friction}
  }
\end{figure}

We illustrate our results by numerically solving the evolution of the quantum state in the presence of friction. We start with the behaviour of the $2$-point functions. In Fig.~\ref{fig:cov11_friction}, we show the evolution of $\cov_{11}$ and unlike with diffusion alone, the fluctuations are strongly affected when friction comes to dominate. For $p<4$, we see no change to the unitary value: we expect that the effect of friction to be small compared to that of diffusion, and diffusion only leads to a rescaling by a constant which is too small to lead to visible changes. For $p>4$, the $2$-point function stops growing abruptly at some $e$-folds value and, in agreement with Eqs.~\eqref{eq:exp_eps_cov}, drops to its asymptotic value. This value depends on $\beta$ (and $\alpha$ for $\cov_{12}$) and this is visible in the plot where different $\beta$ gives different values, while the same value is reached for equal $\beta$ even with different $p$ which only change the approach to that asymptote. 

\begin{figure}[h!]
  \centering
  \includegraphics[width=0.49\textwidth]{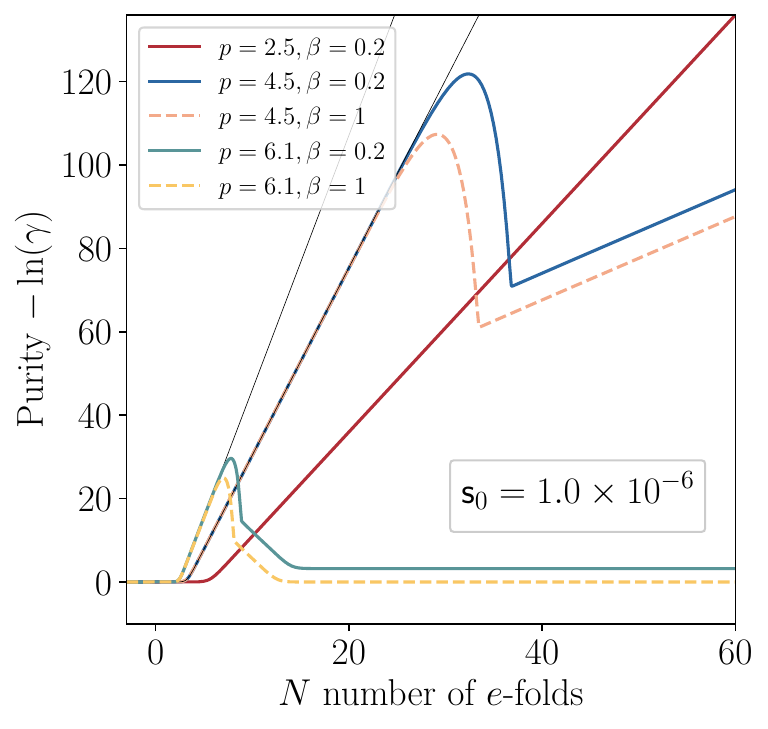}
  \includegraphics[width=0.49\textwidth]{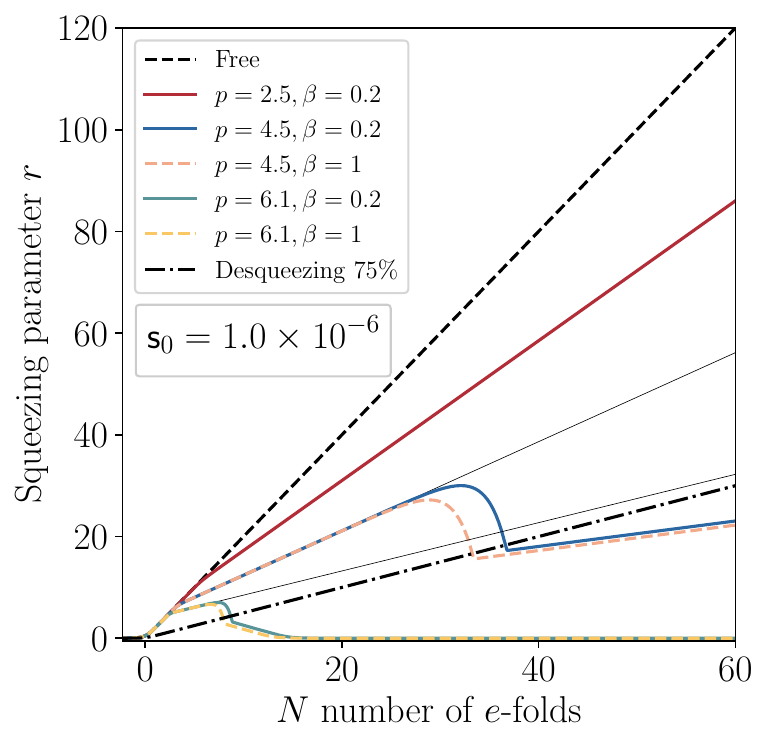}
   \includegraphics[width=0.49\textwidth]{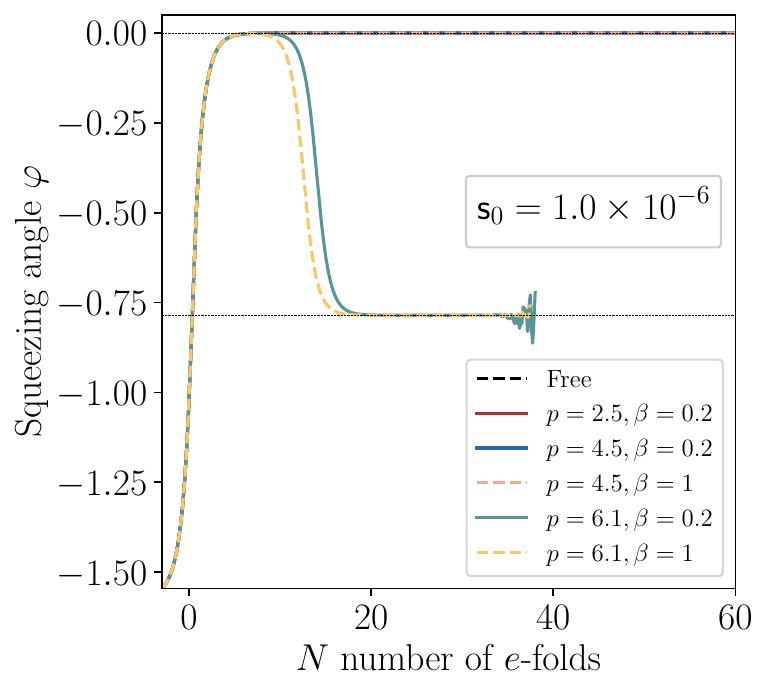}
  \caption{These figures show, in the presence of friction, as a function of the numbers of $e$-folds: (top left) the opposite of the logarithm of the purity $- \ln (\pur)$, (top right) the squeezing parameter $r$, and (bottom) the squeezing angle $\varphi$. Fine full lines in the top panels show the evolution of the quantities, without friction, for the same values of $p$ as the one it is overlaid on. In the bottom panel for $p=6.1$, we cut the numerical solutions around 40 $e$-folds as they start displaying large amplitude oscillations about the asymptotic value.
  \label{fig:gamma_r_phi_friction}}
\end{figure}

Next, in Fig.~\ref{fig:gamma_r_phi_friction}, we consider the effect on the purity, the squeezing parameter and the squeezing angle. The case $p<4$ is similar to what is obtained with diffusion only so we will not comment on it further. First consider the purity. For $4<p<5$, we see a new behaviour where the negative logarithm of the purity initially follows the trend of the case without friction (shown in fine full lines) before suddenly dropping to another tendency with a slower growth. This second growth corresponds to the asymptotic one identified in Eq.~\eqref{eq:exp_eps_pur}. We checked that, as predicted, it does not depend on $\alpha$. For $p>5$, we observed a similar initial period where the purity behaves as in the diffusing case but it then drops directly to a constant value, as predicted by Eq.~\eqref{eq:exp_eps_pur}. Next, we describe the evolution of the squeezing parameter $r$. Similarly to purity, the solutions initially follow the case without friction then suddenly change behaviour to reach the asymptotic tendencies identified in Eq.~\eqref{eq:exp_eps_r}. For $4<p<5$, this later evolution features a still-growing squeezing but at rate that is even more suppressed than $75\%$ bound of the diffusion only case.  We checked that, as predicted, it does not depend on $\alpha$. For $p>5$, the squeezing drops to a constant value. Note that these asymptotic growth rate and value should not depend on $\beta$ according to Eq.~\eqref{eq:exp_eps_r} and it matches what is shown in Fig.~\ref{fig:gamma_r_phi_friction}. Finally, the squeezing angle $\varphi$ keeps a similar behaviour for $p<5$ and goes to $0$ exponentially fast, but it goes to a multiple of $\pi/4$ for $p>5$. In Fig.~\ref{fig:gamma_r_phi_friction}, we show the case $\alpha =0$ which is not covered by Eq.~\eqref{eq:exp_eps_phi}, and we observe that the asymptotic value matches the $\alpha<0$ with $\varphi \simeq -\pi/4$.

\subsection{Non-classicality criteria}

Having fully described the quantum state of Gaussian perturbations evolving under the general open dynamics of Eq.~\eqref{eq:master_general}, we can check whether these exhibit quantum correlations at late time. Even for the restricted class of states considered here (Gaussian, homogeneous and isotropic) where correlations are confined to $\pm \bm{k}$ modes, several inequivalent non-classicality criteria exist~\cite{Martin:2022kph}. In our previous work~\cite{Micheli:2025yux}, we had considered three of them (a Bell inequality violation, logarithmic negativity and quantum discord) for the perturbations in the presence of momentum diffusion. In summary, there we had observed that while the criteria are indeed inequivalent, they exhibit similar natural features. First, non-classical signatures are more suppressed for non-unitary terms with a larger constant $\sk_0$ and a large time-dependence $p$. Second, a correct estimation of the level of non-classical correlation requires to compute both the suppression of purity and squeezing.  Only accounting for the loss of purity would lead to an overestimation of the correlations\footnote{Note that the Bell inequality we studied was less sensitive to that effect.}. Before proceeding to computations, here we note that there are several reasons that make it unlikely to ever measure these correlations. These are detailed in~\cite{Micheli:2025yux} to which we refer to an in-depth discussion.

In this work, we are going to gauge the level of non-classical correlations left by focusing on a single measure for simplicity. We will use the logarithmic negativity that is directly computed from the squeezing parameters. The logarithmic negativity gives a quantitative measure of the entanglement between the members of the $\pm \bm{k}$ pair. For our Gaussian homogeneous and isotropic state it is simply expressed as~\cite{Micheli:2025yux}
\begin{equation}
\label{def:LN}
\mathrm{LN} = \frac{2}{\ln 2} \mathrm{max} \left[ 0 , \frac{1}{4} \ln (\pur) + r \right] \, .
\end{equation}
In the presence of diffusion only, we use our expansions on $r$, Eq.~\eqref{eq:asympt_r}, and $\pur$, Eq.~\eqref{eq:asympt_pur}, to get the expression of the argument of the max in Eq.~\eqref{def:LN}
\begin{align}
\begin{split}
\label{eq:asympt_lnb}
\frac{1}{4} \ln (\pur) + r & \simeq  \frac{N}{2} \left( 4-q \right)  \quad \mathrm{for} \quad  q>0 \, ,\\
& \simeq 2 N \quad \mathrm{for} \quad  q<0 \, .
\end{split}
\end{align}
This shows immediately that in the sense of non-separability the state is non-classically correlated for $q<4$ and classically correlated for $q>4$. Then the logarithmic negativity reads
\begin{align}
\begin{split}
\label{eq:asympt_LN}
\mathrm{LN} & \simeq  0 \quad \mathrm{for} \quad  q>4 \, ,\\
& \simeq  \frac{N}{\ln 2} \left( 4 - q \right) \quad \mathrm{for} \quad  0<q<4 \, ,\\
& \simeq \frac{4 N}{\ln 2} \quad \mathrm{for} \quad  q<0 \, .
\end{split}
\end{align}
This result is a generalisation of our result in~\cite{Micheli:2025yux}. There we had only momentum diffusion and found a critical value of $p_{11}=6$ which does correspond to $q=p_{11}-2$. Our new result shows that, as for other aspects, at equal time-dependence position diffusion has a stronger effect on the perturbations than momentum diffusion. In particular, we can only allow for a slowly growing position diffusion $(-\tau)^{3-p_{22}}\leq (-\tau)^{-1}$ to preserve non-separability at late time. Note that this new constraint is added on top of the previous one, $q<4$ requires all three conditions $p_{11}<6,p_{12}<5,p_{22}<4$.

\begin{figure}[h!]
  \centering
  \includegraphics[width=0.49\textwidth]{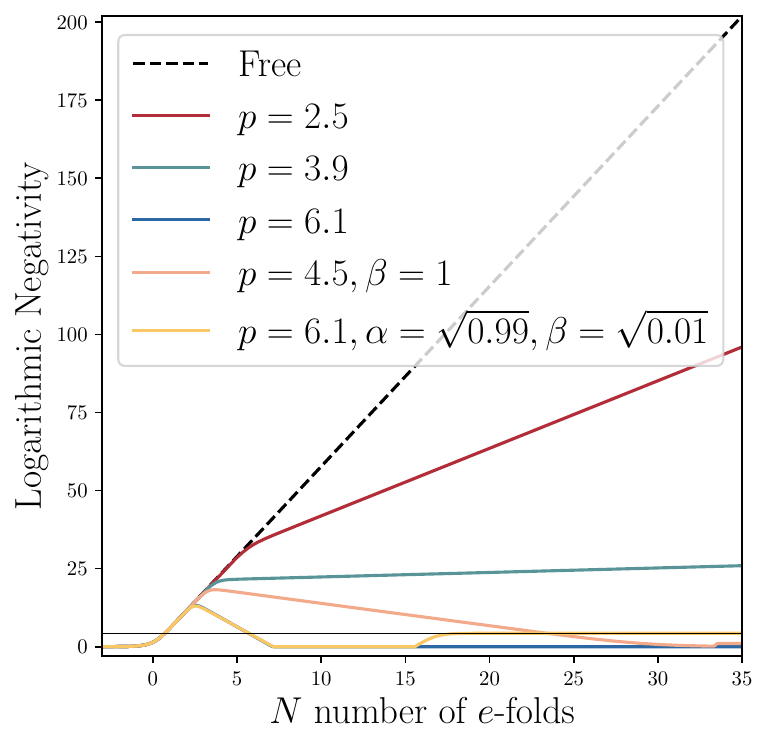}
  \caption{Logarithmic negativity of the $\pm \bm{k}$ modes correlation as a function of the number of $e$-folds. Unless indicated otherwise, there is no correlated noise $\alpha =0$ or friction $\beta=0$. In the presence of friction we consider two cases where the asymptotic value predicted by Eq.~\eqref{eq:exp_friction_lnb} is non-vanishing. For $p=4.5<5$ we see the curve going back up at the very end to a non-vanishing value. For $p=6.1>5$ the final value is more clearly non-vanishing. In that latter case we use a fine full black line to show the asymptotic value of the logarithmic negativity estimated with Eq.~\eqref{eq:exp_friction_lnb} which is seen to match the analytical result precisely.
  \label{fig:LN}}
\end{figure}

In the presence of friction, the case where the kernels'  time-dependence is common and $p>4$. The argument of the max function then reads
\begin{align}
\begin{split}
\label{eq:exp_friction_lnb}
\frac{1}{4} \ln (\pur) + r & \simeq \frac{1}{2}\ln (2\beta)  \quad \mathrm{for} \quad  5>p>4 \, ,\\
& \simeq \frac{1}{2} \ln \left( \frac{\beta}{1- \lvert \alpha \rvert} \right) \quad \mathrm{for} \quad  p>5 \, .
\end{split}
\end{align}
So in the friction-dominated regime the logarithmic negativity does not grow asymptotically and goes to a constant. The value of this constant depends on $\beta$ and, for $p>5$, also on $\alpha$. In particular, for $4<p<5$, the asymptotic non-separability condition reduces to $\beta >1/2$. If $\beta >1/2$ the state is non-separable, if $\beta \leq 1/2$ it is separable.  For instance for $p=4.5$, $\beta=1$, which implies $\alpha=0$ by CP-divisibility, we get $ \mathrm{LN} \simeq 1$, so an asymptotically non-separable state, and for $p=6.1$, $\alpha=\sqrt{0.99}$ and $\beta=\sqrt{0.01}$ gives $\mathrm{LN} \simeq 4.32$, also a non-separable state. We illustrate these results in Fig.~\ref{fig:LN} where we show the evolution of the logarithmic negativity as a function of the number of $e$-folds computed by numerically solving Eqs.~\eqref{eq:ODE_num} for different values of the parameters without and with friction. We present two cases with friction where we chose the values of $\alpha$ and $\beta$ to get a positive constant in Eq.~\eqref{eq:exp_friction_lnb} so that we asymptotically get a non-vanishing logarithmic negativity.

\section{Conclusion and Perspectives} \label{sec:conclusion}

In this article we considered how the dynamics of inflationary perturbations is affected by the presence of unobserved degrees of freedom. We worked under the assumption that despite these interactions we can still assume the state of the inflationary perturbations to be Gaussian, homogeneous and isotropic. We then modelled their dynamics using a master equation of a generalised GKSL form where coefficients are time-dependent which we showed is the most general one which is time-local and quadratic in the canonical operators. Focusing on a single mode dynamics, which is the relevant case for the perturbations under our imposed symmetries, we solved the Gaussian evolution analytically and derived necessary conditions (P and CP-divisibility) for it to be a physical dynamics. These conditions in particular upper bound the level of correlated-noise injection in $\vh$ and $\ph$, and the level of friction, by that of separate noise on $\vh$ and $\ph$.

In the last part of our work, we applied these general considerations to the case of inflationary perturbations evolving under a unitary dynamics given by a quasi-de Sitter background and arbitrary non-unitary contributions. On the one hand, we showed that, when only diffusion is present, the perturbations can never have less than $25\%$ of the quantum squeezing they have in the unitary case, and that, provided the diffusion terms are not too suppressed in time, the purity of the state is exponentially suppressed, except possibly in finely tuned cases. Moreover, provided the diffusion terms do not grow too fast compared to the unitary ones, these two phenomena can occur while the $2$-point functions, which are the standard input for comparison to observations, are left mostly unchanged. On the other hand, if friction is present on top of diffusion, it can come to dominate the unitary dynamics removing the squeezing growth and purifying the state. It can drive the perturbations to a stationary state close or equal to the vacuum state with little squeezing and a not so small purity. While our analysis of the diffusion case was quite general as we considered independent power laws for the various kernels, our analysis of the friction case was more restricted. For simplicity we used the same time-dependence for the friction and all diffusion kernels, and we also limited our analytical investigations to the friction-dominated regime. We expect a more general diffusion sector not to change the state's general behaviour in this friction-dominated regime, and the case with subdominant friction to be similar to the diffusion-only case. The verification of these conjectures could be the subject of future works. 

Finally, we considered the level of quantum correlations between opposite momenta perturbations and showed that in both cases, diffusion alone and joint diffusion and friction, these correlations are typically suppressed, and, for appropriate diffusion, can be fully removed with negligible changes to the $2$-point functions.

Going forward we would like to apply our analysis to the decoherence caused by the gravitational self-interactions of the perturbations studied in~\cite{Burgess:2022nwu,Burgess:2025dwm}. These works motivated us to update our previous studies~\cite{Micheli:2025yux} which only considered momentum diffusion to the generalised GKSL form~\eqref{eq:generator_GKSL_Hermitian} considered here, since this form encompasses their master equation. Yet there are two steps that we still need to take to apply their results. First, the coefficients of their master equation exhibit some cut-off dependence that would need to be renormalised. Second, we should consider how the presence of Lamb shift terms, such as that of~\cite{Burgess:2025dwm}, swhich slightly modify the background dynamics of de Sitter, will change our late-time analysis.

\section*{Acknowledgements}
This work was supported by JSPS KAKENHI Grant Numbers 25K01004 (AM, TT) and MEXT KAKENHI 23H04515 (TT), 25H01543 (TT). The authors acknowledge the use of Claude (Opus 4.5, 5.5 and 5.6 by Anthropic) and ChatGPT (6.2 Sol and 6.3 Astra by OpenAI) for assistance in checking analytical derivations, developing and checking numerical implementations, and improving the presentation of the manuscript. All AI-assisted outputs were independently verified by the authors, who take full responsibility for the content of the manuscript.

\pagebreak
\appendix
\noindent
{\LARGE \bf Appendix} 

\section{Most general quadratic time-local generator for bosonic modes}
\label{app:general_generator}

In this appendix we show that the form~\eqref{eq:quadratic_generator} is the most general generator that is linear in $\rd$, time-local, quadratic in the canonical operators, Hermitian and trace preserving. We consider $d$ modes and write $n=2d$ and $\hat{R}=(\vh_1,\ph_1,\dots,\vh_d,\ph_d)^{T}$, so that $[\hat R_a,\hat R_b]= i \Omega_{ab}$, where $\Omega$ is block diagonal with $d$ blocks $\begin{pmatrix}0&1\\-1&0\end{pmatrix}$. Indices $a,b$ run over $1,\dots,n$ and repeated indices are summed. As explained in Sec.~\ref{sec:open_dyn_bose_mode}, we do not include terms linear in $\hat R_a$, which only affect the one-point functions. Linearity in $\rd$ and quadraticity in $\hat R_a$ then mean that the generator can be written as
\begin{equation}
\label{eq:app_M_form}
\mathcal{L}\left[\rd\right] = M^{ab}_{1}\, \hat{R}_{a} \hat{R}_{b} \rd + M^{ab}_{2}\, \hat{R}_{a} \rd \hat{R}_{b} + M^{ab}_{3}\, \rd \hat{R}_{a} \hat{R}_{b} \, ,
\end{equation}
with $M_1,M_2,M_3$ arbitrary complex $n\times n$ matrices. We drop the time dependence, since the argument below holds at each time $\tau$ separately. Note that we did not include separately terms only with $\rd$ in the above since they can be reabsorbed in the antisymmetric part of $M_1$ using  $\hat R_a\hat R_b-\hat R_b\hat R_a=i\,\Omega_{ab}$. The form~\eqref{eq:app_M_form} can already be simplified by realising that not the entire matrices $M_i$ actually play a role. For a matrix $X$, we write $\mathcal{S}(X)=(X+X^{T})/2$ and $\mathcal{A}(X)=(X-X^{T})/2$ for its symmetric and antisymmetric parts. We have in general
\begin{equation}
\mathcal A(M)^{ab}\hat R_a\hat R_b=\frac{1}{2}\mathcal A(M)^{ab}[\hat R_a,\hat R_b]=\frac{i}{2}\Omega_{ab}\mathcal A(M)^{ab} \, .
\end{equation}
Eq.~\eqref{eq:app_M_form} then becomes
\begin{equation}
\label{eq:app_reduced}
\mathcal{L}\left[\rd\right] = S^{ab}_{1}\, \hat{R}_{a} \hat{R}_{b} \rd + M^{ab}_{2}\, \hat{R}_{a} \rd \hat{R}_{b} + S^{ab}_{3}\, \rd \hat{R}_{a} \hat{R}_{b} + \kappa\,\rd \, ,
\qquad \kappa=\frac{i}{2}\,\Omega_{ab}\,\mathcal A\left(M_1+M_3\right)^{ab} \, ,
\end{equation}
with $S_1,S_3$ complex symmetric, $M_2$ complex arbitrary and $\kappa\in\setC$.

Next we want to require $\mathcal L[\rd]$ to be Hermitian and traceless for all physical states $\rd$ and to use these conditions to reduce the form~\eqref{eq:app_M_form} to that given in the main text. The intuitive approach would be to start from that form, apply one condition, say Hermiticity $\mathcal{L}[\rd] - \mathcal{L}[\rd]^{\dagger}=0$, gather the different terms in the forms $\hat{R}_{a} \hat{R}_{b} \rd$,  $\rd \hat{R}_{a} \hat{R}_{b}$ and $ \hat{R}_{a} \rd \hat{R}_{b}$ and claim that, because the equality has to be true for all physical states which is intuitively a large space, then the coefficients of each terms must vanish. This can work for Hermiticity, but it still requires carefully justifying the last step, and does not work for the traceless condition because we are dealing with unbounded operators. Indeed, in this case, while the whole generator is trace class, some physical state $\rd$ with unit trace $\Tr[\rd]=1$ give some non-trace class operators when combined with part of the generators. Thus we cannot perform naive algebraic manipulations over the whole space of physical states. We give an example of pathological states in Sec.~\ref{app:pathological_state}. As a result we have to find a smaller set of physical states for which all quantities remain finite, and yet is large enough so that for an identity such as $\mathcal{L}[\rd] - \mathcal{L}[\rd]^{\dagger}=0$ to hold over that whole class of states, coefficients in the expression must vanish. We use the space of coherent state to give an explicit derivation in Sec.~\ref{app:coherent_proof}.

\subsection{An example of pathological states}
\label{app:pathological_state}

To illustrate the difficulty of dealing with unbounded operators, consider the following operator
\begin{equation}
\rd = \sum_{k = 1}^{+ \infty} \mu_k \ket{k} \bra{k} \, , \quad \mu_k = \frac{6}{\pi^2 k^2} \, ,
\end{equation}
with $\ket{k}$ the coherent state associated to $k + i \times 0$ with $k \in \mathbb{N}^{\star}$. One can check that the sum converges absolutely and that $\Tr [\rd] =1$. The operator is also Hermitian and positive, so it is physical state. Now we consider a momentum diffusion term appearing in Eq.~\eqref{eq:master_general}:
\begin{equation}
\label{eq:vvrho}
   \left[\vh , \left[ \vh , \rd \right] \right] = \vh^2 \rd - 2 \vh \rd \vh + \rd \vh^2 \, .
\end{equation}
The left-hand side has finite trace norm i.e. $\big\|\hat{O} \big\| = \Tr [ \sqrt{\hat{O}^{\dagger}\hat{O}}]$. To show this, we define the displacement operator $\hat D(\alpha)$ which is such that $\hat D(\alpha) | 0 \rangle = | \alpha \rangle$, satisfies  $\hat D^{\dagger}(\alpha) \hat{a} \hat D(\alpha) = \hat{a} + \alpha$ and $\hat D^{\dagger}(\alpha) \hat D(\alpha) = \hat{1}$. Decomposing $\vh$ in terms of creation and annihilation operators as $\vh=\qty( \hat{a} + \hat{a}^\dagger)/\sqrt{2}$,
we have
\begin{equation}
 \vh  \hat D(\alpha)= \hat D(\alpha) \left(  \vh + \sqrt{2} \Re \alpha \right)   \, ,
\end{equation}
then
\begin{equation}
\left[ \vh,|\alpha\rangle\langle\alpha| \, \right] =  \hat D(\alpha) \left[ \vh, \ketbra{0}{0} \,\right]\, 
\hat D^{\dagger}(\alpha) \, ,
\end{equation}
because the constant term drops. Using the same identity, we also find
\begin{equation}
[\vh, \qty[ \vh, \ketbra{\alpha}{\alpha}  ]\,]=\hat D(\alpha)\,[\vh,[\vh,|0\rangle\langle0|]\,]\,\hat D(\alpha)^\dagger \, .
\end{equation}
Then using that displacement operators can be taken out of the square root $\hat D \sqrt{ \hat O^\dagger \hat O} \,\hat D^\dagger = \sqrt{ \hat D \hat O^\dagger \hat O \hat D^\dagger}$ and cyclicity of the trace we have $\big\|[\vh,[\vh,|\alpha\rangle\langle\alpha|]]\big\|=\big\|[\vh,[\vh,|0 \rangle\langle 0|]]\big\|$. Thus
\begin{equation}
\big\|\left[\vh , \left[ \vh , \rd \right] \right]  \big\| \leq \big\|[\vh,[\vh,|0 \rangle\langle 0|]]\big\| \sum_{k = 1}^{+ \infty} \mu_k < \infty  \, .
\end{equation}
We can then check directly that $\Tr [ \left[\vh , \left[ \vh , \rd \right] \right]  ]=0$ since the trace of every term in the sum vanishes $\Tr [ \left[\vh , \left[ \vh , |\alpha\rangle\langle\alpha| \right] \right]  ]=0$. On the other hand, the trace of the right-hand side of Eq.~\eqref{eq:vvrho}
does not actually have a well-defined trace. Using the overlap of coherent states
\begin{equation}
 \langle \alpha \vert \beta  \rangle = \exp \left( - \frac{1}{2} \lvert \alpha \rvert^2 - \frac{1}{2} \lvert \beta \rvert^2 + \alpha^{\star} \beta \right) 
\end{equation}
and
\begin{equation}
 \langle \alpha \vert \vh^2 \vert \alpha  \rangle = 
 2 \Re^2 (\alpha) + \frac{1}{2} \, ,
\end{equation}
we show that the trace of the central term is infinite
\begin{align}
\begin{split}
\Tr \left[ \vh \rd \vh \right] & = \sum_{k=1}^{+ \infty} \mu_k \Tr \left[ \vh \vert k \rangle \langle k \vert \vh \right] = \sum_{k=1}^{+ \infty} \mu_k  \langle k \vert \vh^2 \vert k \rangle = \sum_{k=1}^{+ \infty} \mu_k  \left( 2 k^2 + \frac{1}{2} \right) = \infty \, .
\end{split}
\end{align}
We thus see that we cannot perform naive algebraic manipulation over the whole space of physical state since this can lead to manipulating quantities that are infinite and ill-defined.

\subsection{Coherent states and polynomial identities}
\label{app:coherent_proof}

Our strategy is to use coherent states to map identities involving the density matrix \(\rd\) onto identities involving polynomial functions of complex variables. We then exploit the fact that a polynomial vanishes identically if and only if all the coefficients of the corresponding formal polynomial vanish. Since we want to use coherent state as a basis, it is useful to write down explicitly the mapping between $\hat{R}$ and creation / annihilation operators. Introduce $\hat a_j=(\vh_j+i\,\ph_j)/\sqrt2$, so that $\vh_j=(\hat a_j+\hat a_j^\dagger)/\sqrt2$ and $\ph_j=-i(\hat a_j-\hat a_j^\dagger)/\sqrt2$. We have
\begin{equation}
\hat{\vec{R}} = \bigoplus_{i = 1}^{d} W_1 \begin{pmatrix}
\hat{\vec{a}}_{1} \\
\hat{\vec{a}}_{1}^{\dagger} \\
\dots \\
\hat{\vec{a}}_{d} \\
\hat{\vec{a}}_{d}^{\dagger}
\end{pmatrix} = \begin{pmatrix}
   U & U^{\star} 
\end{pmatrix} \begin{pmatrix}
\hat{\vec{a}} \\
\hat{\vec{a}}^{\dagger}
\end{pmatrix} \, ,
\end{equation}
where $\hat{\vec{R}}  = \left(\vh_1,\ph_1, \dots , \vh_d,\ph_d \right)^{T}$ with
\begin{equation}
W_j = \frac{1}{\sqrt{2}} 
\begin{pmatrix}
   1 & 1 \\
   -i & i 
\end{pmatrix} \, .
\end{equation}
$U$ is a $2d\times d$ matrix given by 
\begin{equation}
U=\bigoplus_{\ell = 1}^{d} \frac{1}{\sqrt2}
\begin{pmatrix}
   1  \\
   -i  
\end{pmatrix} \,.
\end{equation}
Coherent states satisfy $\hat a_j\vert\alpha\rangle=\alpha_j\vert\alpha\rangle$ for $\alpha\in\setC^d$, hence $\langle\beta\vert\hat a_j^\dagger=\beta^{\star}_j \langle\beta\vert$. The key identities for the computations are
\begin{subequations}
\label{eq:app_matrix_elements}
\begin{align}
\langle\beta\vert\hat R_a\vert\alpha\rangle & =x_a\,\langle\beta\vert\alpha\rangle \, , \quad \vec{x} = U \vec{\alpha} + U^{\star} \vec{\beta}^{\star} \, , \\
\langle\beta\vert\hat R_a\hat R_b\vert\alpha\rangle & =\left(x_ax_b+c_{ab}\right)\langle\beta\vert\alpha\rangle \, , \quad c_{ab}= \frac{\delta_{ab}+i\,\Omega_{ab}}{2}  \, , \\
\langle\alpha \vert\hat R_a\vert\gamma\rangle & =y_a\,\langle\alpha\vert\gamma\rangle \, , \quad \vec{y} = U \vec{\gamma} + U^{\star} \vec{\alpha}^{\star} \, , \\
\langle\alpha \vert\hat R_a\hat R_b \vert\gamma\rangle & =\left(y_a y_b+c_{ab}\right) \langle\alpha\vert\gamma\rangle \, .
\end{align}
\end{subequations}
Here $\vec{\alpha} = (\alpha_1, \cdots, \alpha_d )^T$, and $\vec{\beta}$ and $\vec{\gamma}$ are defined similarly.We can then evaluate the generator over a  state $\rd_\alpha=\vert\alpha\rangle\langle\alpha\vert$ and take the element of matrix for any $\beta,\gamma\in\setC^d$,
\begin{align}
\begin{split}
\label{eq:app_F}
\frac{\langle\beta\vert\mathcal L[\rd_\alpha]\vert\gamma\rangle}{\langle\beta\vert\alpha\rangle\langle\alpha\vert\gamma\rangle}
& = F(x,y)\equiv S_1^{ab}\,x_ax_b+M_2^{ab}\,x_ay_b+S_3^{ab}\,y_ay_b+\kappa^\prime \, , \\
\kappa^\prime & =\kappa+\frac12\Tr\left(S_1+S_3\right) \, ,
\end{split}
\end{align}
where we used $S^{ab}c_{ab}=\frac12\Tr S$ for a symmetric $S$. $F$ is a polynomial function in $(\vec{x},\vec{y})\in\setC^{2n}$. The conditions on the generator $\mathcal{L}$, e.g. Hermiticity  $\mel{\beta}{\mathcal L[\rd_\alpha]}{\gamma} - \mel{\gamma}{\mathcal L[\rd_\alpha]}{\beta}^\star=0$ will then be mapped to the condition that some polynomial function $P(\vec{x},\vec{y})$ in $\setC^{2n}$ must vanish identically. We then want to say that it implies that all coefficients of the formal polynomial $P$ vanish. There are two pitfalls here. First, we must organise the expression to correctly identify linearly independent polynomials. Say we find $M_1^{ab} x_a x_b =0$ then we cannot conclude that the whole tensor vanishes. To be concrete $M_1^{1 2} =0$ is for instance incorrect since because of the symmetry under $a \leftrightarrow b$ only the combination $(M_1^{1 2} + M_1^{2 1})x_1 x_2$ enters the expression. This pitfall is avoided here because, in deriving Eq.~\eqref{eq:app_reduced}, we identified the symmetric part of the tensor, thereby implicitly grouping together linearly dependent monomials.

The second pitfall is more technical. If $P(\vec{x},\vec{y}) =0$ holds true for arbitrary $(\vec{x},\vec{y})\in\setC^{2n}$, all coefficients of the formal polynomial $P$ vanish. However, $(\vec{x},\vec{y})$ is defined by Eq.~\eqref{eq:app_matrix_elements} in terms of only three complex vectors $(\alpha,\bar\beta,\gamma,\alpha^{\star})$ so we do not cover the whole space and we must be careful. The precise mapping is given by
\begin{equation}
\begin{pmatrix}
   \vec{x} \\
   \vec{y}
\end{pmatrix} = L \left( \vec{\alpha} , \vec{\beta}^{\star} ,
   \vec{\gamma} , \vec{\alpha}^{\star} \right) = \left( \bigoplus_{i = 1}^{2 d} W_1 \right) \, \mathrm{Perm} 
\begin{pmatrix}
   \vec{\alpha} \\
   \vec{\beta}^{\star} \\
   \vec{\gamma} \\
   \vec{\alpha}^{\star}
\end{pmatrix} \, ,
\end{equation}
with Perm some permutation matrix. Since $\det W_1 = i$ and a permutation matrix is invertible, $L$ is invertible. Next decompose $\alpha$ in real and imaginary parts $(s,t)$ so that $(\vec{x},\vec{y}) = L( \vec{s} + i \vec{t} , \vec{\beta}^{\star} , \vec{\gamma} , \vec{s} - i \vec{t} )$. Then restricting $\vec{\beta}^{\star} , \vec{\gamma}$ to be real, the function $(\vec s,\vec t,\vec\beta^\star,\vec\gamma)\mapsto P\circ L(\vec s+i\vec t,\vec\beta^\star,\vec\gamma,\vec s-i\vec t)$ is a polynomial vanishing on $\setR^{4d}$, hence the zero polynomial. Since $(\vec s,\vec t)\mapsto(\vec s+i\vec t,\vec s-i\vec t)$ is invertible over $\setC$, $P\circ L$ vanishes on $\setC^{4d}$, and so does $P$ because $L$ is invertible. In summary, if $P(\vec{x},\vec{y}) =0$ for all $(\vec{x},\vec{y})$ generated from coherent states then all coefficients of $P$ vanish.

\subsection{Hermiticity}

Let us compute the equivalent of $F(x,y)$ for the Hermitian conjugate of a coherent state $\rd_\alpha$. We have
\begin{equation}
\frac{\langle\beta\vert\mathcal L[\rd_\alpha]^{\dagger}\vert\gamma\rangle}{\langle\beta\vert\alpha\rangle\langle\alpha\vert\gamma\rangle}
= \left( S_3^{ba} \right)^{\star} \,x_a x_b + \left( M_2^{ba} \right)^{\star} \,x_ay_b + \left( S_1^{ba} \right)^{\star}\,y_ay_b+ \left(\kappa^\prime\right)^{\star} \, .
\end{equation}
Requiring this polynomial function to match that in Eq.~\eqref{eq:app_F} over $\setC^{2n}$ allows to identify coefficients and, using symmetry of $S_i$, we get
\begin{equation}
S_3 = S_1^{\star} \, ,\qquad M_2=M_2^\dagger\equiv K \, ,\qquad \kappa^\prime\in\setR \, .
\end{equation}
We then get $\kappa^\prime-\kappa=\Re\,\Tr S_1$ is real, so $\kappa$ is real as well. This allows reducing the form to
\begin{equation}
\label{eq:app_herm_form}
\mathcal{L}\left[\rd\right] = S^{ab}\, \hat{R}_{a} \hat{R}_{b} \rd + K^{ab}\, \hat{R}_{a} \rd \hat{R}_{b} + \left( S^{ab} \right)^{\star}\, \rd \hat{R}_{a} \hat{R}_{b} + \kappa\,\rd \, ,
\end{equation}
where we defined $S= S_1$, which can be any complex symmetric matrix, $K$ can be any complex Hermitian matrix, $\kappa$ an arbitrary real coefficient.

\subsection{Traceless}

Next we impose that the generator of the form~\eqref{eq:app_herm_form} is traceless. The key identity is $\Tr[\hat X\rd_\alpha\hat Y]=\langle\alpha\vert\hat Y\hat X\vert\alpha\rangle$ for arbitrary operators $\hat{X}$ and $\hat{Y}$. Hence Eq.~\eqref{eq:app_herm_form} becomes
\begin{align}
\begin{split}
\Tr\,\mathcal L[\rd_\alpha] & = X^{ab}\left(z_az_b+c_{ab}\right)+\kappa \, , \\
& = \mathcal S(X)^{ab} z_a z_b + \frac{1}{2} \mathcal S(X)^{ab} \delta_{ab} + \frac{i}{2} \mathcal A(X)^{ab} \Omega_{ab} + \kappa \, ,
\end{split}
\end{align}
where we defined $X=S+S^{\star}+K^{T} = 2 \Re S + K^{T}$ and $z_{a}=\langle\alpha\vert\hat R_{a}\vert\alpha\rangle\in\setR^{2d}$,
which trivially spans $\setR^{2d}$. A polynomial vanishing on $\setR^{2d}$ has vanishing coefficients so we get
\begin{equation}
\mathcal S(X)=0 \, , \quad \frac{i}{2} \mathcal A(X)^{ab} \Omega_{ab} + \kappa=0 \, , 
\end{equation}
where we used the first condition to drop the symmetric term that would have appeared in the second. We simplify these conditions by expressing $X$ coefficients. First note that $S$ is symmetric so $\mathcal S(S) = S$ and $\mathcal A(S) = 0$: it appears only the first condition. Next decompose $K$ in real and imaginary part $K=\Re K+i\,\Im K$. Since $K$ is Hermitian $\Re K$ symmetric and $\Im K$ antisymmetric by Hermitianity of $K$ so that $\mathcal S(K) = \Re K$ and $\mathcal A(K) = i \Im K$: only the real part appears in the first condition and only the imaginary in the second. Gathering these equations we get
\begin{equation}
\label{eq:app_trace}
\Re S=-\frac12\Re K \, , \quad \kappa=-\frac12\,\Omega_{ab}\left(\Im K\right)^{ab} \, .
\end{equation}

\subsection{GKSL and $\Jk$ forms.}

With the conditions obtained, we can now rewrite the generator in the generalised GKSL form of Eq.~\eqref{eq:generator_GKSL}. The form~\eqref{eq:app_herm_form} depends on a $S$ a symmetric matrix, $K$ a Hermitian one and $\kappa$ a real number. The conditions~\eqref{eq:app_trace} tell us that $\kappa$ is fully determined by $K$ and that the real part of $S$ is also given by $K$. We thus can express the whole generator in terms of $\Im S$, $\Re K $ and $\Im K$. We write $S=-\frac12\left(\Re K+i H\right)$ with $H = -2\,\Im S$ which is an arbitrary real symmetric matrix. Inserting this decomposition in Eq.~\eqref{eq:app_herm_form} and using the form of $\kappa$ in terms of $K$ we get
\begin{align}
\begin{split}
\label{eq:step_red_GKSL}
\mathcal{L}\left[\rd\right] & =  - \frac{i}{2} H^{ab} \left[ \hat{R}_a \hat{R}_b , \rd \right] + K^{ab} \hat{R}_a \rd \hat{R}_b - \frac{1}{2} \Re K^{ab} \left[ \hat{R}_a \hat{R}_b \rd + \rd \hat{R}_a \hat{R}_b \right] - \frac{1}{2} \Omega_{ab} \Im K^{ab} \rd \, .
\end{split}
\end{align}
We then have to reorganise the terms in $K$. We have
\begin{align}
\begin{split}
(K^{T})^{ab}\hat R_a\hat R_b & = \left( \Re K^T \right)^{ab} \hat R_a\hat R_b + i \left( \Im K^T \right)^{ab} \hat R_a\hat R_b \, , \\
& = \left( \Re K\right)^{ab} \hat R_a\hat R_b + \frac{1}{2} \left( \Im K \right)^{ab} \Omega_{ab} \, , 
\end{split}
\end{align}
where we used $\mathcal{S}(K^{T}) =\Re K$ and $\mathcal{A}(K^{T}) = - i\Im K$. Using this equation we can combine the real and imaginary parts of $K$ in Eq.~\eqref{eq:step_red_GKSL} to get
\begin{equation}
\label{eq:app_GKSL}
\mathcal{L}\left[\rd\right] = -i\left[\hat H,\rd\right]+\Lambda^{ab}\left[\hat R_b\rd\hat R_a-\frac12\left\{\hat R_a\hat R_b,\rd\right\}\right] ,
\qquad \hat H=\frac12 H^{ab}\hat R_a\hat R_b \, ,
\end{equation}
where we identified $\Lambda=K^{T}$ and used Eq.~\eqref{def:Hamiltonian}. This is Eq.~\eqref{eq:generator_GKSL} for Hermitian operators $\hat L_a=\hat R_a$, a Hermitian Kossakowski matrix $\Lambda$ and a Hamiltonian quadratic in $\hat R$, both otherwise arbitrary. To get the the $\mathsf{J}$-form of Eq.~\eqref{eq:quadratic_generator} we simply use the formulas~\eqref{eq:h_and_antih} which gives 
\begin{equation}
\mathcal{L}\left[\rd\right] = -\Jk^{ab}\left[\hat R_a,\hat R_b\rd\right]-\left(\Jk^{ab}\right)^{\star}\left[\rd\hat R_b,\hat R_a\right] \, ,
\end{equation}
which equals Eq.~\eqref{eq:app_GKSL} for $\hat L_a=\hat R_a$. 

To finish the proof we need to show that the same form for a set of operators $\{ \hat L_a\}_{a\in[1,m]}$ linear in $\hat{R}_a$ can be reduced to this one so that it is not more generic. This is easily done. By definition for such a family of operators there exists some $T$ such that $\hat L_a=T_{ab}\hat R_b$, $a\in[1,m]$. Then
\begin{align}
\mathcal{L} \left[ \rd \right] & = - \Jk^{a b} \left[ \hat{L}_{a}^{\dagger} ,  \hat{L}_{b} \rd \right] - \left( \Jk^{a b} \right)^{\star} \left[ \rd \hat{L}_{b}^{\dagger}  , \hat{L}_{a} \right]  \, , \\
& = - \left( \Jk^{\prime} \right)^{ab}  \left[\hat R_a,\hat R_b\rd\right]-\left(\left( \Jk^{\prime} \right)^{ab} \right)^{\star}\left[\rd\hat R_b,\hat R_a\right] \, ,
\end{align}
where we defined $\Jk^{\prime} = T^{\dagger} \Jk T$ as in Eq.~\eqref{eq:Kossakowski_transfo}. This exactly the form obtained above, which concludes the reduction: any generator that is time-local, linear in $\rd$, quadratic in $\hat{R}_a$, Hermitian and traceless must be of the form~\eqref{eq:quadratic_generator}.

\section{Exact solution}
\label{app:exact_sol}

In this appendix we give two derivations of the solutions of the differential Lyapunov equation~\eqref{eq:transport_matrix}. Other derivations, with existence and uniqueness conditions can be found in~\cite{gajicLyapunovMatrixEquation1995,abou-kandilMatrixRiccatiEquations2003}.

\subsection{Simple derivation}

We already gave the solution of the unitary dynamics of~\eqref{eq:transport_matrix} using the state-transition matrix $\Phi (\tau , \tau^{\prime})$. This immediately extends to the case with friction i.e. when the covariance matrix satisfies
\begin{equation}
   \partial_{\tau} \cov =  \Omega H \, \cov + \cov \, \left(  \Omega H \right)^{T} - 4 \fk \, \cov \, .
\end{equation}
The solution is then directly given by 
\begin{equation}
\cov_{\tau_{0},\cov_0} (\tau) = e^{- 4 \Fk (\tau , \tau_{0})}\, \cov_{\tau_0, \cov_{0}}^{\mathrm{u}} \left(\tau \right) \, .
\end{equation}
To get the solution in the presence of noise, we then factor out the part of the evolution caused by the Hamiltonian and friction and define
\begin{equation}
\tilde{\cov}_{\tau_0} \left(\tau \right) = e^{4 \Fk (\tau , \tau_{0})} \Phi^{-1} (\tau, \tau_{0}) \cov \left( \tau \right) \left(\Phi^{-1} \right)^{\mathrm{T}} (\tau, \tau_{0}) \, .
\end{equation}
From Eq.~\eqref{eq:diff_eq_state_transition} we get
\begin{equation}
\frac{\mathrm{d}  \Phi^{-1} \left(\tau,\tau^{\prime} \right)}{\mathrm{d}\tau} = - \Phi^{-1} \left(\tau,\tau^{\prime} \right) \Omega H \left( \tau \right)  \, .
\end{equation}
Then $\tilde{\cov}$ satisfies the differential equation
\begin{align}
\begin{split}
\frac{\mathrm{d} \tilde{\cov}_{\tau_0} }{\mathrm{d}\tau}  & = e^{4 \Fk (\tau , \tau_{0})} \Phi^{-1} (\tau, \tau_{0}) \Ck  \left(\Phi^{-1} \right)^{\mathrm{T}} (\tau, \tau_{0}) \, , 
\end{split}
\end{align}
where the friction and Hamiltonian terms cancelled out. We can then integrate this equation from $\tau_0$ to $\tau$ to get
\begin{equation}
\tilde{\cov}_{\tau_0} \left( \tau \right) = \cov_0 + \int_{\tau_0}^{\tau} e^{4 \Fk (u,  \tau_{0})}  \Phi^{-1} (u, \tau_{0}) \Ck   \left( u,  \right)  \left(\Phi^{-1} \right)^{\mathrm{T}} (u, \tau_{0}) \dd u \, ,
\end{equation}
which gives Eq.~\eqref{eq:exact_sol_gamma}, with $\bar{\sigma}$ given by Eq.~\eqref{def:bar_cov} after inverting the state transition matrix and using
\begin{equation}
   \Phi \left(\tau_1,\tau_2 \right) \Phi \left(\tau_2,\tau_3 \right) = \Phi \left(\tau_1,\tau_3 \right) \, ,
\end{equation}
where $\Phi(\tau^{\prime},\tau)\equiv\Phi^{-1}(\tau,\tau^{\prime})$ for $\tau\ge\tau^{\prime}$. Note that $\tilde{\sigma}$ gives the term $I_2 + \matB$ in Eq.~\eqref{eq:exact_sol_gamma_fact} once multiply by fundamental matrices.

\subsection{State-transition matrix as a Green's function}

We can also solve the dynamics by showing that the state-transition matrix is exactly a Green's function of Eq.~\eqref{eq:transport_matrix}. In case of a vector differential equation, say $\mathcal{L}_{\tau} \, \vec{x} = \vec{g} (\tau)$ where $\mathcal{L}$ is a linear first-order differential operator local in time $\tau$, we would define the Green's function $G(\tau, \tau^{\prime})$, a matrix satisfying $\mathcal{L}_{\tau} G(\tau, \tau^{\prime}) = \delta (\tau - \tau^{\prime})$ and $G(\tau, \tau^{\prime})=0$ for $\tau<\tau^{\prime}$. Then a solution of the equation is given by $\int_{t_{0}}^{+ \infty}  G(\tau, \tau^{\prime}) \, \vec{g}(\tau^{\prime}) \mathrm{d}\tau^{\prime}$. One apparent difficulty of applying the same machinery here is that Eq.~\eqref{eq:transport_matrix} is over a matrix with both left and right multiplication rather than a vector. To be able to straightforwardly apply the same machinery, 
we will vectorise the equation by stacking matrix column; this is the method suggested in~\cite{abou-kandilMatrixRiccatiEquations2003}. We follow the definitions of~\cite{neudeckerNoteKroneckerMatrix1969} for the Kronecker product. Formally, for any matrix $M = (M_{ij})$ define the linear operation
\begin{equation}
\mathrm{vect} \left( M \right) = \left( M_{11}, M_{21} , \dots , M_{n1}, M_{12}, M_{22}, \dots , M_{n2}, \dots , M_{1n}, \dots , M_{nn} \right) \, .
\end{equation}
Then the product of matrices is rewritten using Kronecker product $\otimes$. For the sake of clarity, 
in this section we will explicitly denote the standard matrix product with $.$ a lower dot. We only consider $2 \times 2$ matrices multiplied to give $4 \times 4$ ones. We have the following properties~\cite{magnusMatrixDifferentialCalculus2019}
\begin{subequations}
\label{eq:mixed_Kronecker_product} 
\begin{align}
\mathrm{vect} \left( M . N \right) & = \left( I_2 \otimes M \right) . \mathrm{vect}  (N) = \left( N^{\mathrm{T}} \otimes I_2 \right) . \mathrm{vect}  (M) \, , \\
\left( M \otimes N \right) \left( O \otimes P \right)  & =  \left( M . O \right) \otimes \left(  N . P  \right) \, , \\  
\left( M \otimes N \right) . \mathrm{vect}  (O)  & =  \mathrm{vect} \left( N . O . M^{\mathrm{T}} \right) \, ,
\end{align}
\end{subequations}
where $M,N,O,P$ are $2 \times 2$ matrices. Additionally we can verify directly that
\begin{equation}
\frac{\mathrm{d}}{\mathrm{d} \tau} \left[ M \left( \tau \right) \otimes N \left( \tau \right) \right] = \frac{\mathrm{d} M}{\mathrm{d} \tau} \otimes N \left( \tau \right) + M \left( \tau \right) \otimes \frac{\mathrm{d} N}{\mathrm{d} \tau} \, .
\end{equation}
We can then vectorise~\eqref{eq:transport_matrix} and get
\begin{equation}
\frac{\mathrm{d}}{\mathrm{d} \tau} \mathrm{vect} \left( \cov \right) = \mathcal{A} \left( \tau \right) . \mathrm{vect} \left( \cov \right) + \mathrm{vect} \left[ C \left( \tau \right) \right] \, ,
\end{equation}
with $ \mathcal{A} ( \tau ) = A (\tau) \otimes I_2 + I_2 \otimes  A (\tau) $. In this form, 
the usual Green's function machinery can be applied. Using the above properties one can check that 
\begin{equation}
G \left( \tau , \tau^{\prime} \right) = \theta \left( \tau - \tau^{\prime}\right)   e^{-2 \Fk (\tau , \tau^{\prime})} \Phi \left( \tau , \tau^{\prime} \right) \otimes  e^{-2 \Fk (\tau , \tau^{\prime})} \Phi \left( \tau , \tau^{\prime} \right) \, ,
\end{equation}
satisfies 
\begin{equation}
\frac{\mathrm{d}}{\mathrm{d} \tau}  G \left( \tau , \tau^{\prime} \right) = \mathcal{A} \left( \tau \right) . G \left( \tau , \tau^{\prime} \right)  \, ,
\end{equation}
for $\tau > \tau^{\prime}$ and $G(\tau,\tau)= I_4$. Then we consider the following covariance matrix
\begin{equation}
\mathrm{vect} \left[   \bar{\cov} \left( \tau \right) \right] = \int_{\tau_0}^{+ \infty} G \left( \tau , \tau^{\prime} \right) .  \mathrm{vect} \left[ C \left( \tau^{\prime} \right) \right] \dd \tau^{\prime} = \mathrm{vect} \left[ \int_{\tau_0}^{\tau}  e^{-4 \Fk (\tau , \tau^{\prime})} \Phi \left( \tau , \tau^{\prime} \right) \Ck \left( \tau^{\prime} \right) \Phi^T \left( \tau , \tau^{\prime} \right) \dd \tau^{\prime} \right]  \, ,
\end{equation}
using the linearity of vectorisation and Eq.~\eqref{eq:mixed_Kronecker_product}. Reverting to matrix, 
the last equality then gives exactly the noise-induced term of~\eqref{eq:exact_sol_gamma}.

\section{Derivations of positivity and divisibility conditions}
\label{app:phys_cond}

In this Appendix, 
we derive the different physical constraints imposed on the evolution in the main text. 

\subsection{Positivity and purity}
\label{app:positivity_and_purity}

First, recall that the (Gaussian) evolution is positive from $\tau_0$ to $\tau \geq \tau_0$ if and only if, for any physical initial state $\cov_0$, the conditions
\begin{subequations}
\label{eq:pos_explicitly}
\begin{align}
(\cov_{ii})_{\tau_0, \cov_{0}} \left( u \right) & \geq 0 \quad \text{for} \quad i\in \{1,2\} \, , \\
\mathrm{det} \, \cov_{\tau_0, \cov_{0}} \left( u \right) = (\pur^{-1})_{\tau_0, \cov_{0}} \left( u \right) & \geq 1 \, ,
\end{align}
\end{subequations}
hold for all $u \in [\tau_0,\tau]$. We show that positivity is equivalent to the determinant condition alone, Eq.~\eqref{eq:positivity_evo_purity}. It is obviously necessary. To show it is sufficient, assume $\det \cov (u) \geq 1$ for all $u\in[\tau_0,\tau]$. Then $\cov_{11}(u)\,\cov_{22}(u) \geq 1+\cov_{12}^2(u) >0$, so neither $\cov_{11}$ nor $\cov_{22}$ vanishes on $[\tau_0,\tau]$. Both are positive at $\tau_0$, since $\cov_0$ is physical ($\cov_{0,ii}\geq0$ and $\det\cov_0\geq1$), and they are continuous, so they remain positive on $[\tau_0,\tau]$. Hence the determinant condition implies the diagonal ones, and positivity is equivalent to Eq.~\eqref{eq:positivity_evo_purity}.

\subsection{A necessary condition for positivity}
\label{app:pos_evo}

Since positivity is purely cast as a condition on the state's purity it is natural to try using the transport equation for the purity~\eqref{eq:purity_transport} to derive some conditions for positivity. We want to find conditions on the right-hand side of this equation that guarantee that if initially $\pur^{-1} (\tau_0) = \det \, \cov_{0} \geq 1$ then the evolution of Eq.~\eqref{eq:purity_transport} gives $ \det \, \cov_{\tau_0, \cov_0} (\tau) \geq 1$ for all times until a later time $\tau_1 \geq \tau_0$.

A first naive sufficient condition for the evolution to be positive until $\tau_1$ is to require the right-hand side of Eq.~\eqref{eq:purity_transport} to be non-negative for all $\tau \in [\tau_0 , \tau_1]$. Then $\det \cov$ is non-decreasing, so the purity is non-increasing, and we get $ \det \, \cov_{\tau_0, \cov_0} (\tau) \geq 1$. This condition is too strong in general: the purity can be allowed to increase as long as it remains below $1$. yet, when restricted to times such that $\det \, \cov_{\tau_0, \cov_0} (\tau) = \pur^{-1} = 1$, i.e. for pure states which have the maximal allowed purity, it is necessary. Indeed, if we fail to satisfy Eq.~\eqref{eq:RHS_purity_transport} on a pure state at $\tau$ then at $\tau + \dd \tau$ the determinant would have decreased below unity $\det \, \cov_{\tau_0, \cov_0} (\tau + \dd \tau) <1$ and the evolution is not positive until $\tau + \dd \tau$. 

Using Eq.~\eqref{eq:purity_transport} to get that the Gaussian evolution from $\tau_0$ to $\tau$ is positive we must have
\begin{equation}
\label{eq:RHS_purity_transport}
\forall u \in [\tau_0,\tau] \, \, \text{such that} \, \, \det \cov_{\tau_0, \cov_0} (u) = 1 \, , \quad 4\,\Tr\!\left[\mathsf{D}  \cov_{\tau_0, \cov_0} (u)\right] - 8 \fk \, \det \, \cov_{\tau_0, \cov_0} (u) \geq 0 \, .
\end{equation}

It is difficult to make this condition more explicit as the matrices $\cov_{\tau_0, \cov_0} (\tau)$ reached from starting at $\tau_0$ from an arbitrary initial state $\cov_0$ might not be the entire set of covariance matrices. If we consider the stronger condition of P-divisibility then a more explicit condition can be derived.

\subsection{P-divisibility, classical positivity and monotonic purity}
\label{app:P_div}

Recall that an evolution is P-divisible from $\tau_0$ to $\tau$ when it is positive from any $\tau_{1}$ to $\tau_{2}$ such that $\tau_{0} \leq \tau_{1} \leq \tau_{2} \leq \tau$. Informed by the necessary condition of Appendix~\ref{app:pos_evo}, 
we understand that we will have to impose conditions on the right-hand side of Eq.~\eqref{eq:purity_transport} for covariance matrices with $\det \cov =1$ i.e. pure states.  Because it will have other applications below, we generalise to the following problem: given an initial state $\cov_0$ with determinant $\lambda = \det \cov_0 > 0$, what are the conditions for the solution $\cov$ of the evolution~\eqref{eq:transport_matrix} to also be a covariance matrix with $\det \cov \geq \lambda$ for any evolution on an interval between $\tau_0$ and $\tau$~\footnote{We pause to note a connection with control theory on this point. This question corresponds there to asking under what conditions is the set of covariances matrices with $\det \cov =\lambda$ positively invariant~\cite{blanchiniSetInvarianceControl1999} for the dynamics of Eq.~\eqref{eq:transport_matrix}. The conditions can be obtained using Nagumo's theorem, see Theorem 3.1 in~\cite{blanchiniSetInvarianceControl1999}, but the mathematics required are too involved for it to be meaningful here and we proceed in a more pedestrian way.}?

\subsubsection{Necessity}

Similarly to App.~\ref{app:pos_evo}, 
we want to get a necessary condition over the right-hand side of the transport equation for the purity~\eqref{eq:purity_transport} whenever the solution is such that $\det \cov_{\tau_0, \cov_0} (u) = \lambda$. We will thus minimise the quantity appearing in this equation over a space of matrices with determinant $\lambda$. Recall that the form of Eq.~\eqref{eq:transport_matrix} guarantees  that, starting from a symmetric matrix, the solution is a symmetric matrix $\cov$, and that starting from a physical covariance matrix $\cov_0$ such that $\det \cov_0 = \cov_{11} \cov_{22} - \cov_{12}^2 \geq 1$, by continuity there exists a neighbourhood of the initial time such that the solution has $\det \cov > 0$ so $\cov_{11} > 0$ and $\cov_{22} > 0$ i.e. it is a positive definite (PD) matrix (see below Eq.~\eqref{eq:physical_cov}.) We can thus minimise the quantity in Eq.~\eqref{eq:RHS_purity_transport} over the set of PD matrices since it contains all physical covariance matrices $\det \cov \geq 1$ as a subset. In order to perform the minimisation, we parametrise PD matrices using four real parameters $\lambda, X,Y,Z$, similar to that introduce in our numerical methods, such that
\begin{subequations}
\begin{align}
\cov_{11} & = \sqrt{\lambda} \left( Z - X \right)  \, , \\
\cov_{22} & = \sqrt{\lambda} \left( Z + X  \right)\, , \\
\cov_{12} & = - \sqrt{\lambda} Y \, , \\
Z & = \sqrt{1 + X^2 + Y^2} , \\
\lambda & > 0 \, ,
\end{align}
\end{subequations}
which are directly related to the effective squeezing parameters via
\begin{subequations}
\begin{align}
Z & =  \cosh\left( 2 r \right) \, , \\
X & =  \sinh \left( 2 r \right) \cos \left( 2 \varphi \right) \, , \\
Y & =  \sinh \left( 2 r \right) \sin \left( 2 \varphi \right) \, .
\end{align}
\end{subequations}
Because of the constraint only three parameters are independent. Then we can write a for similar to that used for Eq.~\eqref{def:matB}
\begin{equation}
\cov = \sqrt{\lambda} Z I_2 - \sqrt{\lambda} \begin{pmatrix}
   X & Y \\
   Y & -X
\end{pmatrix} \, ,
\end{equation}
and note that $(X , Y) = \sinh \left( 2 r \right) (\cos (2 \varphi) , \sin (2 \varphi) )= \sqrt{Z^2 -1}  (\cos (2 \varphi) , \sin (2 \varphi) )$. Similarly we write 
\begin{equation}
\mathsf{D} = t I_2 + \begin{pmatrix}
   d_1 & d_2 \\
   d_2 & -d_1
\end{pmatrix} \, ,
\end{equation}
with $\vec{d} = ( (\Dvv- \Dpp)/2 , \Dvp) = d (\cos (2 \varphi_{\mathsf{D}} ) , \sin (2 \varphi_{\mathsf{D}} ) ) $ and $t = \Tr \mathsf{D} /2$. Note that $t^2- d^2= \det \mathsf{D}$ so that $t\geq d \Leftrightarrow  \det \mathsf{D} \geq 0$. Then we can check that 
\begin{align}
\Tr \left[\mathsf{D}  \cov \right] = \sqrt{\lambda} \left[ 2 t Z - 2 \vec{d}. (X,Y) \right]
 & = 2 \sqrt{\lambda} \left[ t Z - d \sqrt{Z^2 -1} \cos ( 2 \varphi_{\mathsf{D}}  - 2 \varphi) \right] \, , \\
& \geq 2 \sqrt{\lambda} \left[ t Z - d \sqrt{Z^2 -1} \right] \, ,
\end{align}
where the inequality is obtained by minimising the value of the cosine. The lower bound can be attained by picking a state with $\varphi_{\mathsf{D}} - \varphi \equiv 0 \, [\pi]$. We then define $g(Z) =  t Z - d \sqrt{Z^2 -1}$ and minimise the right-hand side over $Z$ at fix $\lambda >0$. It is straightforward to check that the minimum is finite if and only if $t \geq 0 \, \mathrm{and} \,  t^2- d^2 \geq 0 \Leftrightarrow \mathsf{D} \succeq 0$. We get
\begin{align}
\begin{split}
\inf_{Z\ge1} g(Z) & = \sqrt{\det \, \mathsf{D}} \quad \mathrm{if} \quad \mathsf{D} \succeq 0  \, , \\
& = - \infty \quad \mathrm{if} \quad \mathsf{D} \nsucceq 0 \, ,
\end{split}
\end{align}
where the minimum is attained at finite $Z_{\mathsf{D}} = \Tr \mathsf{D} / 2 \sqrt{\det \, \mathsf{D}}$ when $\det \, \mathsf{D} >0$ and at $Z = + \infty$ when $\mathsf{D} \succeq 0$, but $\det \, \mathsf{D}= 0$. On the other hand for $\mathsf{D} \nsucceq 0$, the right-hand side goes to $-\infty$ as $Z\to \infty$. Combining this result with the above inequality we get a lower bound on the right-hand side of Eq.~\eqref{eq:RHS_purity_transport}
\begin{align}
\label{eq:min_RHS_purity_transport}
\begin{split}
\underset{\det \cov = \lambda}{\mathrm{inf} } \, \frac{\dd \det \cov}{\dd \tau} & = 8 \sqrt{\lambda} \sqrt{\det \, \mathsf{D}} - 8 \fk \lambda \quad \mathrm{if} \quad \mathsf{D} \succeq 0  \, , \\
& = - \infty \quad \mathrm{if} \quad \mathsf{D} \nsucceq 0 \, .
\end{split}
\end{align}
We can then show that 
\begin{equation}
\label{eq:cone_preservation}
\mathsf{D} \succeq 0 \quad \mathrm{and} \quad \sqrt{\det \, \mathsf{D}} - \fk \sqrt{\lambda} \geq 0 \, .
\end{equation}
is a necessary condition for the set of matrices which are symmetric and have $\det \cov \geq \lambda \geq 0$, to be preserved under the evolution governed by Eq.~\eqref{eq:transport_matrix}, starting from any initial time $u \in [\tau_0,\tau]$. By contradiction, assume that there is exist a time $u \in [\tau_0 , \tau]$ such that either $\mathsf{D} \nsucceq 0$ or $\mathsf{D} \succeq 0$ but $\sqrt{\det \, \mathsf{D}} < \fk \sqrt{\lambda}$. In the first case, consider a covariance matrix $\cov$ with $\det \cov = \lambda$ and $\varphi= \varphi_{\mathsf{D}}$  as an initial state at time $u$. By Eq.~\eqref{eq:min_RHS_purity_transport}, 
we can pick $Z$ large enough to guarantee that $\dd \det \cov / \dd \tau (u) <0$ negative so that at $\det \cov (u + \dd \tau) < \lambda$. In the second case, where $\mathsf{D} \succeq 0$ but $\sqrt{\det \, \mathsf{D}} < \fk \sqrt{\lambda}$, if $\det \, \mathsf{D} >0$, 
we pick $\det \cov = \lambda$, $\varphi= \varphi_{\mathsf{D}}$ and $Z=Z_{\mathsf{D}}$ as an initial state at time $u$. Then Eq.~\eqref{eq:min_RHS_purity_transport} gives $\dd \det \cov / \dd \tau (u) <0$ and $\det \cov (u + \dd \tau) < \lambda$. For $\det \, \mathsf{D} = 0$, we have to consider large $Z$ as in the first case and the result follows.

\subsubsection{Sufficiency}

In this case we can prove that Eq.~\eqref{eq:cone_preservation} is also sufficient. We put the sufficiency condition in the form of the following lemma
\begin{align}
\begin{split}
\label{eq:lemma_ineq_det}
\forall u \in [\tau_0,\tau] \, , \mathsf D(u) \succeq0 \, , & \sqrt{\det\mathsf D(u)}\geq\fk(u) \sqrt\lambda \, , \, \cov_0 \succeq 0 \, , \, \det\cov_0  \geq\lambda > 0 \\
& \Rightarrow \cov_{\tau_0,\cov_0}(\tau)\succeq0  \, , \, \det\cov_{\tau_0,\cov_0}(\tau) \geq \lambda \, . 
\end{split}
\end{align}
First, note that both $\cov^{\mathrm{u}}$ and $\bar{\cov}$ in Eq.~\eqref{eq:exact_sol_gamma} are PSD. This is trivial for $\cov^{\mathrm{u}} = \Phi (\tau ,\tau_0)\cov_0 \Phi^{T} (\tau ,\tau_0) $ since $\det\cov_0  \geq\lambda >0$. For $\bar{\cov}$ this follows from $\mathsf D  \succeq0 \Rightarrow \Ck =4\,\Omega\mathsf D\Omega^{T} \succeq 0$. Then $\det\Phi=1$ and Minkowski's determinant inequality $\sqrt{\det(A+B)}\geq\sqrt{\det A}+\sqrt{\det B}$ for $2\times2$ PSD matrices~\cite{hornMatrixAnalysis2017} in Eq.~\eqref{eq:exact_sol_gamma} we get
\begin{equation}
\sqrt{\det\cov_{\tau_0,\cov_0}(\tau)} \geq e^{-4\Fk(\tau,\tau_0)} \sqrt{\lambda}+\sqrt{\det \int_{\tau_{0}}^{\tau}\!\dd\tau^{\prime}\; e^{-4 \Fk(\tau , \tau^{\prime})}\,
\Phi(\tau,\tau^{\prime})\, \Ck (\tau^{\prime})\,\Phi^{T}(\tau,\tau^{\prime})} \, .
\end{equation}
Next to bound the integral corresponding to $\bar{\cov}$, 
we use again Minkowski's determinant inequality~\cite{hornMatrixAnalysis2017} for a family of positive semi-definite matrices $\{ M_i \}_{i \in \{ 1,m\}}$ i.e.  $\sqrt{\det(\sum_{i=1}^{m} M_i)} \geq \sum_{i=1}^{m} \sqrt{\det(M_i)} $ over the Riemann sums converging to $\bar{\cov}$.
We get
\begin{align}
\begin{split}
\sqrt{\det \int_{\tau_{0}}^{\tau}\!\dd\tau^{\prime}\; e^{-4 \Fk(\tau , \tau^{\prime})}\,
\Phi(\tau,\tau^{\prime})\,C(\tau^{\prime})\,\Phi^{T}(\tau,\tau^{\prime})}
&\geq  4\int_{\tau_0}^{\tau}e^{-4\Fk(\tau,u)}\sqrt{\det\mathsf D(u)}\,\dd u \, ,\\
&\geq \sqrt{\lambda}\int_{\tau_0}^{\tau}4\fk(u)\,e^{-4\Fk(\tau,u)}\,\dd u \, , \\
& =\sqrt{\lambda} \left( 1-e^{-4\Fk(\tau,\tau_0)} \right) \, ,
\end{split}
\end{align}
where we also used in the integral that $\det \Ck =16\det\mathsf D$ for the first line, we used $\sqrt{\det\mathsf D}\geq\fk \sqrt\lambda$ to go to the second line and the last equality is direct integration of $\partial_u e^{-4\Fk(\tau,u)}=4\fk(u)\,e^{-4\Fk(\tau,u)}$. Reinserting in the inequality on $\sqrt{\det\cov_{\tau_0,\cov_0}(\tau)} $ and taking the square gives the the lemma. Eq.~\eqref{eq:cone_preservation} is thus a necessary and sufficient conditions for the set of symmetric matrices such that $\det \cov \geq \lambda \geq 0$ is preserved by the evolution Eq.~\eqref{eq:transport_matrix} applied from any time $u \in [\tau_0, \tau]$. 

\subsubsection{Applications}

We now apply Eq.~\eqref{eq:cone_preservation} to specific cases. First, P-divisibility is given by $\lambda = 1$: it gives the condition~\eqref{eq:P_div} of the main text. Second, we may also wonder when is the evolution such that, started from any time, it leads to a monotonically decreasing purity. This corresponds to requiring Eq.~\eqref{eq:cone_preservation} for all values of $\lambda$. This can only holds if $f \leq 0$  and we get that the Gaussian evolution, started at any time $u \in [\tau_0, \tau]$ leads to a monotonically decreasing purity if and only if the condition~\eqref{eq:decreasing_purity} of the main text is satisfied.

Finally, a real symmetric matrix $\cov$ is the covariance of a classical state if it satisfies the weaker condition $\cov \succeq 0$. We give the equivalent of positivity conditions for this classical case. First, repeating the first argument in the proof of Eq.~\eqref{eq:lemma_ineq_det}, if $\mathsf{D} \succeq 0$ and we start from an initial state $\cov_0 \succeq 0$ then all terms in Eq.~\eqref{eq:exact_sol_gamma} are PSD, and hence $\cov (\tau)\succeq 0$ at all times. $\mathsf{D} \succeq 0$ is thus a sufficient condition for classical P-divisibility. Next for necessity, 
assume that at some $u$ we have $\mathsf D(u)\not\succeq0$. Then we have a vector $w\in\setR^2$ such that $w^{T}\mathsf D(u)w<0$. Then start the evolution at $u$ using $\cov_0=ww^{T}$ as initial state. We have $\cov_0 \succeq 0$ but $\det \cov_0 =0$. Thus the right-hand side of Eq.~\eqref{eq:purity_transport} gives $\dd \det \cov / \dd \tau (u) =  4 \Tr [\mathsf{D} \cov] < 0$. Thus $\det \cov (u + \dd \tau) <0$ so $\cov \nsucceq 0$ i.e. the evolution ceases to be positive. Eq.~\eqref{eq:class_P_div} is thus necessary and sufficient for the classical analogue of P-divisibility.

\subsection{CP-divisible evolution conditions}
\label{app:CP_div}

Recall that an evolution is CP-divisible when it is completely positive from any $\tau_{0}$, i.e. here when it satisfies Eq.~\eqref{def:complete_positivity_evo} from any $\tau_0$. We first show that this equivalent to requiring the evolution to be completely positive over an infinitesimal interval $[\tau , \tau + \dd \tau]$ from any time~$\tau$. Considering an evolution over that infinitesimal interval, 
we expand the different terms in Eq.~\eqref{eq:exact_sol_gamma} as follows:
\begin{subequations}
\begin{align}
\Phi \left(\tau + \mathrm{d} \tau , \tau \right) & = I_2 +  \Omega H\left( \tau \right) \mathrm{d} \tau + \mathcal{O} \left( \mathrm{d} \tau^2 \right) \, , \\
e^{- 4 \Fk \left(\tau + \mathrm{d} \tau , \tau \right)}  & = 1 - 4 \fk (\tau) \mathrm{d} \tau + \mathcal{O} \left( \mathrm{d} \tau^2 \right) \, , \\
\bar{\cov}  \left(\tau + \mathrm{d} \tau , \tau \right) & = \Ck(\tau) \mathrm{d} \tau + \mathcal{O} \left( \mathrm{d} \tau^2 \right) \, .
\end{align}
\end{subequations}
The complete positivity condition~\eqref{def:complete_positivity_evo} for this interval becomes 
\begin{equation}
\label{eq:inf_CP_div}
\Ck (\tau) + i 4 \Omega \fk  \left( \tau \right) \succeq 0 \, .
\end{equation}
Note that the Hamiltonian terms dropped out. The condition above is implied by CP-divisibility for an infinitesimal interval, it is thus a necessary condition. To show that is sufficient for the evolution to be CP-divisible on a finite interval, multiply Eq.~\eqref{eq:inf_CP_div} by $ e^{- 4F} \Phi$ on the left, by $\Phi^{T}$ on the right, then integrate from $\tau_0$ to $\tau$. This gives
\begin{equation}
\label{eq:integral_id_cp}
\int_{\tau_{0}}^{\tau} e^{- 4 \Fk \left(\tau ,  u \right)} \Phi \left(\tau,u\right) \left[ \Ck \left( u \right) + 4 i \Omega \fk  \left( u \right) \right]  \Phi^{\mathrm{T}}  \left(\tau,u\right) \mathrm{d} u = \bar{\cov} \left(\tau , \tau_{0} \right) + i \Omega \left[ 1 - \,  e^{-4\Fk(\tau , \tau_0)} \right]  \, ,
\end{equation}
where we used Eq.~\eqref{eq:phi_symplectic}. The right-hand side is exactly Eq.~\eqref{def:complete_positivity_evo}. To finish the proof note that 
\begin{equation}
\Ck \left( u \right) + 4 i \Omega \fk  \left( u \right) \succeq 0 ~~\Leftrightarrow~~ \Phi \left(\tau,u\right) \left[ \Ck \left( u \right) + 4 i \Omega \fk  \left( u \right) \right] \Phi^{\mathrm{T}}  \left(\tau,u\right) \succeq 0 \, ,
\end{equation}
because the second matrix corresponds to taking scalar product with a modified product using $\Phi^{\mathrm{T}}$ which is invertible since $\det \Phi^{\mathrm{T}} (\tau,u )  = 1$. Thus requiring condition~\eqref{eq:inf_CP_div} for all $ u \in [\tau_{0},\tau]$ gives that the integrand of the integral on the left-hand side of Eq.~\eqref{eq:integral_id_cp} is always PSD, so the integral is PSD and we satisfy the complete positivity conditions~\eqref{def:complete_positivity_evo}. In summary, CP-divisibility of the evolution between $\tau_{0}$ and $\tau$ is equivalent to the infinitesimal condition~\eqref{eq:inf_CP_div} at all times in the interval $[\tau_{0},\tau]$. 

Finally, to get Eq~\eqref{eq:CP_div} of the main text, 
we use that a matrix is PSD when its eigenvalues are non-negative. For a $2\times2$ matrix like $\Ck + 4 i \Omega \fk $, 
it is equivalent to its trace and determinant being non-negative which gives directly the components form of Eq.~\eqref{eq:inf_CP_div}.

\subsection{Inequalities on purity related quantities}
\label{app:pos_pur}

In this section we prove the inequalities presented in Sec.~\ref{sec:pos_purity} of the main text.
First, we prove Eqs.~\eqref{eq:LM_ineq}. Write the matrix part of the integrand of $\mathcal{L}_k$ as 
\begin{equation}
\Tr [ \mathsf{D} \cov^{\mathrm{u}}] = \Tr [ S_{ \tau_0}^{T} \mathsf{D} S_{ \tau_0}] \, .
\end{equation}
Then assuming $\mathsf{D} \succeq 0$, which only requires the the classical equivalent of P-divisibility, we get $S_{ \tau_0}^{T} \mathsf{D} S_{ \tau_0} \succeq 0$, 
so the trace is positive. The second inequality can be proven in two ways. A first approach is to use a Cauchy--Schwarz inequality as in~\cite{Micheli:2025yux}. Consider the semi-definite inner product $\langle f,g\rangle_{\mathsf{D}}=\int_{\tau_0}^{\tau}e^{4\Fk(\tau^\prime,\tau_0)}f^\dagger\mathsf D\,g\,\dd\tau^\prime$ on $2$-dimensional vectors of complex functions, which is positive semi-definite when $\mathsf D\succeq0$. Since $\mathcal L_k=2\langle\vec U,\vec U\rangle_{\mathsf{D}}=2\langle \vec U^{\star},\vec U^{\star}\rangle_{\mathsf{D}}$ and $\mathcal M_k=-2\langle \vec U^{\star},\vec U\rangle_{\mathsf{D}}$, we get $|\mathcal M_k|^2\le\mathcal L_k^2$ by Cauchy--Schwarz inequality. A second approach is to rewrite the integrand of $\matB$ in Eq.~\eqref{def:matB} as
\begin{equation}
   \intB = 4 S_{ \tau_0}^{-1} \Omega \mathsf{D} \left(S_{ \tau_0}^{-1} \Omega \right)^{T} \, .
\end{equation}
Then $\mathsf{D} \succeq 0$ implies $\intB \succeq 0$ and by integration $\matB \succeq 0$. Thus $\det \matB \geq 0$ and  $\det \matB=\mathcal L_k^2-|\mathcal M_k|^2$ gives the second inequality of Eqs.~\eqref{eq:LM_ineq}. Given this inequalities, 
we get the weak bound Eq.~\eqref{eq:weak_pur_bound}. It is natural that we do not get that $\pur^{-1} \geq 1$ since in the above we have only used $\mathsf{D} \succeq 0$ which alone does not guarantee that purity stays below unity.

Finally, to prove that P-divisibility conditions~\eqref{eq:P_div} give $\pur^{-1} \geq 1$ directly from Eq.~\eqref{eq:exact_sol_gamma}, 
we simply need to apply the lemma~\eqref{eq:lemma_ineq_det} for $\lambda =1$. Its assumptions then correspond to P-divisibility and the conclusion gives $\det \cov = \pur^{-1}\geq 1$.

\section{Open dynamics of inflationary perturbation}

\subsection{Late-time CP-divisibility conditions}
\label{app:limit_CP}

In this appendix we improve over the description of CP-divisibility conditions given by Eqs.~\eqref{eq:pos_Iab_asympt} in the text. We use $x= -\tau >0$ as a time variable to avoid dealing with minus signs. We focus on the case $q>6$ where the exponent $q$ is defined in Eq.~\eqref{def:exponent_q}. Our strategy is to rescale quantities appropriately to extract the leading-order behaviour at finite $\tau$ before taking the late-time approximation. This was already done in Eq.~\eqref{eq:asympt_S} for $S_{\mathrm{dS}}$. Next we write $\matB_{\mathrm{dS}}$ in a rescaled form. For $q>6$, Eqs.~\eqref{eq:asympt_Iab} give 
\begin{equation}
\matB_{\mathrm{dS}} \simeq x^{-q} \, \mathrm{diag} \left( 1 , x^3 \right) \, \tilde{\matB}_{\mathrm{dS}} \, \mathrm{diag} \left( 1 , x^3 \right) \, ,
\end{equation}
where 
\begin{equation}
 \tilde{\matB}_{\mathrm{dS}} = \begin{pmatrix}
\tilde{I}_{gg} & - \tilde{I}_{gd} \\
   - \tilde{I}_{gd} & \tilde{I}_{dd}
 \end{pmatrix} \, .
\end{equation}
Using these two equations and Eq.~\eqref{eq:cov_dS_matB} in the absence of friction,  we get
\begin{equation}
\label{eq:asympt_cov_matB}
\cov \simeq x^{2-q} \, \mathrm{diag} (x , 1) \, C \, \tilde{\matB}_{\mathrm{dS}} \, C^{T} \, \mathrm{diag} (x , 1) \, ,
\end{equation}
valid for $q>6$. This form matches Eq.~\eqref{eq:asympt_cov}, but makes it transparent that the positivity of $\cov$ is directly related to that of $\tilde{\matB}_{\mathrm{dS}}$. We must then relate $\tilde{\matB}_{\mathrm{dS}}$ to some limit of $\mathsf{D}$ since it is the object on which CP-divisibility conditions are imposed.

Using the form of the kernels~\eqref{eq:param_kernels}, we have
\begin{align}
\label{eq:asympt_D}
\begin{split}
\mathsf{D} & = x^{3-q} \mathrm{diag} (x^{-1} , 1) \begin{pmatrix}
d_{11} x^{q - (p_{11} -2)} &  d_{12} x^{q - (p_{12} -1)} \\
 d_{12}  x^{q - (p_{12} -1)} & d_{22} x^{q - p_{22}}
\end{pmatrix} \mathrm{diag} (x^{-1} , 1) \, , \\ 
& =   x^{3-q} \mathrm{diag} (x^{-1} , 1) \left[ \tilde{\mathsf{D}} + \mathcal{O}(x^{a}) K_{\mathsf{D}}  \right] \mathrm{diag} (x^{-1} , 1)  \, ,
\end{split}
\end{align}
with $ K_{\mathsf{D}}$ a constant matrix,
\begin{equation}
\tilde{\mathsf{D}} = \begin{pmatrix}
\tilde{d}_{11} & \tilde{d}_{12}\\
\tilde{d}_{12} & \tilde{d}_{22}
\end{pmatrix} \, ,
\end{equation}
where we have $\tilde{d}_{ij} = d_{ij}$ if the corresponding term is dominant e.g. $\tilde{d}_{11} = d_{11}$ if $ q = p_{11}-2$, else $\tilde{d}_{ij} = 0$, the remainder order is $a= \mathrm{min}(\{q-p_{22},q-(p_{12}-1),q-(p_{11}-2)\} \backslash \{0\})$. We want to relate $\tilde{\matB}_{\mathrm{dS}}$ to $\tilde{\mathsf{D}}$. For that we perform again the expansion leading to Eq.~\eqref{eq:asympt_Iabq}, but with more care and at the level of the matrix $\matB_{\mathrm{dS}}$. With a fixed reference time $x_{\star}\ll1$, we have 
\begin{align}
\begin{split}
\matB_{\mathrm{dS}} & = - 4 \int_{x}^{x_{\mathrm{E}}} \Omega  S_{\mathrm{dS}}^T \left( u\right) \mathsf{D} \left( u\right)  S_{\mathrm{dS}} \left( u\right) \Omega \dd u \, \\
& = - 4 \int_{x}^{x_{\star}} \Omega  S_{\mathrm{dS}}^T \left( u\right) \mathsf{D} \left( u\right)  S_{\mathrm{dS}} \left( u\right) \Omega \dd u  + \mathrm{cst}  \, \\
& = 4 \int_{x}^{x_{\star}} u^{5-q}  \mathrm{diag} (u^{-3} , 1) \left[ \left( C \Omega \right)^T + \mathcal{O}(u^{2}) K_{S_{\mathrm{dS}}}^T \right] \left[ \tilde{\mathsf{D}} + \mathcal{O}(u^{a})  K_{\mathsf{D}}  \right] \\
& \left[ C \Omega + \mathcal{O}(u^{2}) K_{S_{\mathrm{dS}}} \right] \mathrm{diag} (u^{-3} , 1) \dd u  + \mathrm{cst}  \, \\
& = 4 \int_{x}^{x_{\star}} u^{5-q}  \mathrm{diag} (u^{-3} , 1) \left( C \Omega \right)^T \tilde{\mathsf{D}} C \Omega \mathrm{diag} (u^{-3} , 1) \dd u  + \text{subdominant terms}  \, \\
\end{split}
\end{align}
where in the third line we inserted the expansions Eqs.~\eqref{eq:asympt_S} and \eqref{eq:asympt_D} and in the last term we gathered all subdominant contributions, that once integrated these terms would contribute at lesser order in $x$ than the ones we kept. We arrive at an integral that still depends on $x_{\star}$, which is not the case of $\tilde{\matB}_{\mathrm{dS}}$. To identify the terms of that integrals that correspond to $\tilde{\matB}_{\mathrm{dS}}$, we perform a change of variable to extract the dependence in $x$ from the boundary of the integral. We write $u = x s$ and get
\begin{align}
\begin{split}
\matB_{\mathrm{dS}} & \simeq 4 x^{-q} \mathrm{diag} (1,x^{3})  \left[ \int_{1}^{x_{\star}/x} s^{-(q+1)}  \mathrm{diag} (1,s^{3}) \left( C \Omega \right)^T \tilde{\mathsf{D}} C \Omega \mathrm{diag} (1,s^{3}) \dd s \right] \mathrm{diag} (1,x^{3})  \, , \\
& + \text{subdominant terms} \, ,
\end{split}
\end{align}
where the $x$ dependence outside matches that of the integrals Eqs.~\eqref{eq:asympt_Iab}. The upper bound of the integral still depends on $x$, but we can check that the integral converges when taking $x\to0$ for $q>6$ which gives $x_{\star}/x\to+\infty$. Thus splitting the integral as $\int_{1}^{x_{\star}/x} = \int_{1}^{+\infty} - \int_{x_{\star}/x}^{+\infty}$, the remainder in $\int_{x_{\star}/x}^{+\infty}$ is a function of $x$ that goes to $0$ at late time: it is subdominant compared to the constant $\int_{1}^{+\infty}$ by a factor
$(x/x_\star)^{q}$, $(x/x_\star)^{q-3}$ and $(x/x_\star)^{q-6}$ for the
$11$, $12$ and $22$ components, respectively, which vanish at late time for $q>6$. We thus have  
\begin{align}
\begin{split}
\matB_{\mathrm{dS}} & \simeq 4 x^{-q} \mathrm{diag} (1,x^{3})  \left[ \int_{1}^{+\infty} s^{-(q+1)}  \mathrm{diag} (1,s^{3}) \left( C \Omega \right)^T \tilde{\mathsf{D}} C \Omega \mathrm{diag} (1,s^{3}) \dd s \right] \mathrm{diag} (1,x^{3})  \, , \\
& + \text{subdominant terms} \, ,
\end{split}
\end{align}
and by uniqueness of the coefficients of an expansion,  we finally have
\begin{equation}
\label{eq:relation_Btilde_Dtilde}
\tilde{\matB}_{\mathrm{dS}} = 4 \int_{1}^{+\infty} s^{-(q+1)}  \mathrm{diag} (1,s^{3}) \left( C \Omega \right)^T \tilde{\mathsf{D}} C \Omega \mathrm{diag} (1,s^{3}) \dd s  \, .
\end{equation}

Using that relation,  we can find which of the combinations of integrals $\tilde{I}_{ij}$ entering our asymptotic expansions can vanish, and when. First, let us check that the diagonal coefficients of the expansion Eq.~\eqref{eq:asympt_cov} for $q>6$ cannot vanish. We consider the expression given for $\cov_{22}$ by this expansion. The same reasoning hold for $\cov_{11}$. Eq.~\eqref{eq:asympt_cov_matB} gives
\begin{align}
\begin{split}
\cov_{22} & = \begin{pmatrix}
   0 & 1
\end{pmatrix} x^{2-q} \, \mathrm{diag} (x , 1) \,  C  \, \tilde{\matB}_{\mathrm{dS}} \, C^T \, \mathrm{diag} (x , 1) \begin{pmatrix}
   0 \\
   1
\end{pmatrix} \, , \\
&  = x^{2-q} \begin{pmatrix}
   c_{d_2} & c_{g_2}
\end{pmatrix} \tilde{\matB}_{\mathrm{dS}} \begin{pmatrix}
   c_{d_2} \\
   c_{g_2}
\end{pmatrix} \, ,
\end{split}
\end{align}
so we have
\begin{align}
\begin{split}
\tilde{\cov}_{22}  &  =  4 \int_{1}^{+\infty} s^{-(q+1)}  \begin{pmatrix}
   c_{d_2} &  c_{g_2}
\end{pmatrix} \mathrm{diag} (1,s^{3}) \left( C \Omega \right)^T \tilde{\mathsf{D}} C \Omega \mathrm{diag} (1,s^{3}) \begin{pmatrix}
   c_{d_2} \\
   c_{g_2}
\end{pmatrix}  \dd s \, , \\
&  = 4 \int_{1}^{+ \infty} s^{-(q+1)}
\left\| s^3 \vec{c_d} - \frac{2}{3} \vec{c_g} \right\|^2_{\tilde{\mathsf{D}}} \dd s \, ,
\end{split}
\end{align}
with
\begin{equation}
\left\| \vec{y} \right\|^2_{\tilde{\mathsf{D}}} = \vec{y}^{\,T} \tilde{\mathsf{D}} \vec{y} \geq 0 \, ,
\end{equation}
because by CP-divisibility condition $\mathsf{D} \succeq 0 $, then taking the limit $\tilde{\mathsf{D}} \succeq 0 $. Thus for the expression of $\tilde{\cov}_{22} $ above to vanish, we must have
\begin{align}
\begin{split}
\forall s \in (1, + \infty) \,  , \qquad \tilde{\mathsf{D}} \left( s^3 \vec{c_d} - \frac{2}{3} \vec{c_g}  \right) = \vec{0}  & \Leftrightarrow \tilde{\mathsf{D}} \vec{c_d} = \vec{0}  \quad \mathrm{and} \quad \tilde{\mathsf{D}} \vec{c_g} = \vec{0}  \, , \\
& \Leftrightarrow  \tilde{\mathsf{D}} = 0 \, ,
\end{split}
\end{align}
where we used that $\vec{c_g}$ and $\vec{c_d}$ are linearly independent so for the first equivalent  to hold for multiple $s$, they have to both annihilate $\tilde{\mathsf{D}}$, and the second equivalence follow because we are in $2$ dimensions. Yet, $\tilde{\mathsf{D}} \neq 0$ by construction since $\matB_{\mathrm{dS}} \neq0$ thus the $22$ coefficient in Eq.~\eqref{eq:asympt_cov} does give $\tilde{\cov}_{22} >0$. The same reasoning applies to $\tilde{\cov}_{11}$ and thus to the trace appearing in Eq.~\eqref{eq:asympt_tr} is also positive. On the other hand, $\tilde{\cov}_{12}$ is not given by a norm weighted $\tilde{\mathsf{D}}$ by but a scalar product of two different vectors, thus the same reasoning does not run and we can have an expression giving $\tilde{\cov}_{12}=0$ in Eq.~\eqref{eq:asympt_cov}. We have not found a criterion to identify where that happens. Finally, let us consider the the leading coefficient of the determinant Eq.~\eqref{eq:asympt_pur}. It is given by $\det \tilde{\matB}$ so we have
\begin{align}
\begin{split}
\det \tilde{\matB}_{\mathrm{dS}} = 0 & \Leftrightarrow \exists \vec{y} \in \setR^{2 \star} \, , \tilde{\matB}_{\mathrm{dS}} \vec{y} = 0 \, , \\
& \Leftrightarrow \exists \vec{y} \in \setR^{2 \star} \, , \forall u \in (1,+\infty) \,  , \tilde{\mathsf{D}} C \Omega \mathrm{diag} (1 , u^{3} ) \vec{y} = 0 \, , \\
& \Leftrightarrow \exists \vec{y} \in \setR^{2 \star} \, , \forall u \in (1,+\infty) \,  , \tilde{\mathsf{D}} \left(  u^3 y_2 \vec{c_d} - y_1 \vec{c_g} \right) = 0 \, , \\
\end{split}
\end{align}
where for the second equivalence,  we used Eq.~\eqref{eq:relation_Btilde_Dtilde} and the fact that $\tilde{\mathsf{D}} \succeq 0 $ gives a non-negative integrand. By the same reasoning as for the diagonal coefficients, if both coefficients are non-zero,  $y_i \neq 0$ then the last conditions gives $\tilde{\mathsf{D}} =0$ which is excluded. On the other hand, if we pick a vector with one vanishing component $y_i=0$, then the equation can be satisfied provided that
\begin{equation}
\tilde{\mathsf{D}} \vec{c_d} = 0 \quad \mathrm{or} \quad \tilde{\mathsf{D}} \vec{c_g} = 0 \, .
\end{equation}
Thus, if the diffusion matrix dominant component at late time annihilates either the dominant component of the growing or that of the decaying mode,  then $\det \tilde{\matB} = 0$ and the equation Eq.~\eqref{eq:asympt_pur} fails for $q>6$. As an example one can pick
\begin{equation}
\mathsf{D} = \begin{pmatrix} x^{-6.1} &  -x^{-5.1} \\
-x^{-5.1} & x^{-4.1}
\end{pmatrix} \, ,
\end{equation}
such that $q = 7.1$ and
\begin{equation}
\tilde{\mathsf{D}} = \begin{pmatrix} 1 &  -1 \\
-1 & 1
\end{pmatrix} \, ,
\end{equation}
which is annihilated by $\vec{c_g} = \begin{pmatrix}
 1 & 1
\end{pmatrix}^{T}$.

\subsection{Asymptotic squeezing and purity in numerical analysis}
\label{app:common_power}

In this section we give more precise expressions of squeezing and purity when restricting to the kernels used in our frictionless numerical analysis. The diffusion matrix is given by Eq.~\eqref{eq:matD_common}. The integrals $I_{ab}$ of the matrix $\matB_{\mathrm{dS}}$ can then be computed explicitly from Eq.~\eqref{def:I_ab} in terms of trigonometric functions
\begin{align}
    I_{dd}(x)
    &=2 \sk_0\int_x^{x_E}dy\,y^{3-p}
    \mathcal F_{dd}(y),\\[6pt]
    I_{gg}(x)
    &=2 \sk_0\int_x^{x_E}dy\,y^{3-p}
    \mathcal F_{gg}(y),\\[6pt]
    I_{dg}(x)
    &=I_{gd}(x)
    =2  \sk_0\int_x^{x_E}dy\,y^{3-p}
    \mathcal F_{dg}(y),
\end{align}
where
\begin{align}
    \mathcal F_{dd}(y)
    ={}&
    1+\frac{\cos 2y}{y^2}
    -\frac{\sin 2y}{y^3}
    +\frac{1-\cos 2y}{2y^4}
    \nonumber\\[6pt]
    &+\alpha\left[
        \sin 2y
        +\frac{2\cos 2y}{y}
        -\frac{2\sin 2y}{y^2}
        +\frac{1-\cos 2y}{y^3}
    \right],
    \label{eq:Fdd}
\end{align}
\begin{align}
    \mathcal F_{gg}(y)
    ={}&
    1-\frac{\cos 2y}{y^2}
    +\frac{\sin 2y}{y^3}
    +\frac{1+\cos 2y}{2y^4}
    \nonumber\\[6pt]
    &+\alpha\left[
        -\sin 2y
        -\frac{2\cos 2y}{y}
        +\frac{2\sin 2y}{y^2}
        +\frac{1+\cos 2y}{y^3}
    \right],
    \label{eq:Fgg}
\end{align}
and
\begin{align}
    \mathcal F_{dg}(y)
    ={}&
    \frac{\sin 2y}{y^2}
    +\frac{\cos 2y}{y^3}
    -\frac{\sin 2y}{2y^4}
    \nonumber\\[6pt]
    &+\alpha\left[
        -\cos 2y
        +\frac{2\sin 2y}{y}
        +\frac{2\cos 2y}{y^2}
        -\frac{\sin 2y}{y^3}
    \right].
    \label{eq:Fdg}
\end{align}
We next expand these integrals in the late-time $x \to 0^{+}$ limit. In this with common powers, the power $q$ of Eq.~\eqref{eq:asympt_Iab} is simply $p$. Distinguishing all four cases we give explicitly the expression of the dominant coefficients that in this case is simple
\begin{equation}
\tilde{I}_{gg} = \frac{2 \sk_0}{p} \, , \quad \tilde{I}_{gd} = \frac{4 \sk_0}{3(p-3)} \, , \quad \tilde{I}_{dd} = \frac{8 \sk_0}{9(p-6)} \, .
\end{equation}
Using Eq.~\eqref{eq:asympt_pur}, we then get explicitly for the purity 
\begin{align}
\begin{split}
\pur^{-1} & \simeq x^{6 - 2 p}  \frac{16\sk_0^2}{p(p-6)(p-3)^2}\quad \mathrm{for} \quad  p>6 \, ,\\
& \simeq x^{- p} \left(1 + C_{dd} \right) \frac{2\sk_0}{p}\quad \mathrm{for} \quad  6>p>0 \, , \\
& \simeq 1 + C_{gg} + C_{dd} +  C_{gg} C_{dd} - C_{gd}^2 \quad \mathrm{for} \quad  p<0 \, ,
\end{split}
\end{align}
which allows checking that the dominant term for $p>6$ indeed does not cancel. Similarly for the trace using Eq.~\eqref{eq:asympt_tr}, we get
\begin{align}
\begin{split}
\Tr \cov & \simeq  x^{2 - p} \frac{16\sk_0}{p(p-3)(p-6)} \quad \mathrm{for} \quad  p>6 \, ,\\
& \simeq x^{- 4} \left(1 + C_{dd}\right) \quad \mathrm{for} \quad p<6 \, . 
\end{split}
\end{align}
We then get for the squeezing parameter
\begin{align}
\begin{split}
r & \simeq \frac{N}{2} +\frac12\ln
    \left(\frac{4}{\sqrt{p(p-6)}}\right)
    + o(1) \quad \mathrm{for} \quad  p>6 \, ,\\
& \simeq \left(2 - \frac{p}{4} \right)  N +\frac14\ln\left[\frac{p}{2\sk_0} \left(1 + C_{dd}\right) \right] + o(1)  \quad \mathrm{for} \quad  6>p>0 \, , \\
& \simeq 2 N + \mathcal{O}(1) \quad \mathrm{for} \quad  p<0 \, ,
\end{split}
\end{align}
in terms of the number of $e$-folds. These expressions then give back at leading order Eq.~\eqref{eq:asympt_desqueezing} with $q=p$. For completeness here we also treat the critical case $p=6$. At $p=6$, the integral $I_{dd}$
develops a logarithmic divergence,
\begin{equation}
    I_{dd} \simeq \frac{8\sk_0}{9} N \, .
\end{equation}
Consequently the squeezing parameter acquires an additional doubly logarithmic correction
\begin{equation}
r =  \frac{1}{2} N + \frac14 \ln \left( N \right) + \frac14\ln\frac83 + o(1) \, ,
\end{equation}
which still gives a desqueezing of $75 \%$.

\subsection{Approximation of $\matB_{\mathrm{dS}}$  in the presence of friction}
\label{app:Iab_asympt_friction}

In this appendix we derive the late-time behaviour of $B_{\mathrm{dS}}$ given in Eq.~\eqref{eq:matB_dS} in the presence of friction parametrised by Eqs.~\eqref{eq:param_kernels}. Our strategy is to apply successive integration by parts to get a series with $ e^{4 \Fk_{\mathrm{dS}}}$ as an overall factor and where the terms are getting smaller. We show the first few steps explicitly for pedagogical purposes. We have
\begin{align}
\begin{split}
B_{\mathrm{dS}} \left( \tau \right) & = \int_{\tau_{\mathrm{E}}}^{\tau} e^{4 \Fk_{\mathrm{dS}} (u)} S_{\mathrm{dS}}^{-1} (u) \Ck (u) \left(S_{ \mathrm{dS}}^{-1}\right)^{T}(u) \dd u \, , \\[6pt] 
& = \frac{1}{\beta} \int_{\tau_{\mathrm{E}}}^{\tau} e^{4 \Fk_{\mathrm{dS}} (u)} \, 4 \fk (u) \, S_{\mathrm{dS}}^{-1} (u) M \left(S_{ \mathrm{dS}}^{-1}\right)^{T}(u) \dd u  \, , \\[6pt] 
& = \frac{1}{\beta} \left\{ e^{4 \Fk_{\mathrm{dS}} (\tau)} S_{\mathrm{dS}}^{-1} (\tau) M \left(S_{ \mathrm{dS}}^{-1}\right)^{T}(\tau) -  S_{\mathrm{dS}}^{-1} (\tau_{\mathrm{E}}) M \left(S_{ \mathrm{dS}}^{-1}\right)^{T}(\tau_{\mathrm{E}}) \right\} \\[6pt] 
& - \frac{1}{\beta}  \int_{\tau_{\mathrm{E}}}^{\tau} e^{4 \Fk_{\mathrm{dS}} (u)} \, \frac{\dd}{\dd u} \left[ S_{\mathrm{dS}}^{-1} (u) M \left(S_{ \mathrm{dS}}^{-1}\right)^{T}(u) \right] \dd u \, , \\[6pt] 
& = \frac{e^{4 \Fk_{\mathrm{dS}} (\tau)}}{\beta} \left\{  S_{\mathrm{dS}}^{-1} (\tau) M \left(S_{ \mathrm{dS}}^{-1}\right)^{T}(\tau) -  \frac{1}{4 \fk (\tau)}  \frac{\dd}{\dd u} \left[ S_{\mathrm{dS}}^{-1} (u) M \left(S_{ \mathrm{dS}}^{-1}\right)^{T}(u) \right]_{u = \tau}  \right\}  \\[6pt] 
& + \text{constants in } \tau_{\mathrm{E}} +  \frac{1}{\beta} \int_{\tau_{\mathrm{E}}}^{\tau} e^{4 \Fk_{\mathrm{dS}} (u)} \, \frac{\dd}{\dd u} \left[ \frac{1}{4 \fk (u)} \frac{\dd}{\dd u} \left[ S_{\mathrm{dS}}^{-1} (u) M \left(S_{ \mathrm{dS}}^{-1}\right)^{T}(u) \right]  \right] \dd u  \, , \\[6pt] 
& = \frac{e^{4 \Fk_{\mathrm{dS}}}}{\beta} S_{\mathrm{dS}}^{-1}  \left\{  M + \frac{1}{4 \fk }  \left[  \left( \Omega H \right) M +   M \left( \Omega H \right)^{T}  \right]  \right\} \left(S_{ \mathrm{dS}}^{-1}\right)^{T} + \text{constants in } \tau_{\mathrm{E}} \\[6pt] 
& -  \frac{1}{\beta} \int_{\tau_{\mathrm{E}}}^{\tau} e^{4 \Fk_{\mathrm{dS}} (u)} \, \frac{\dd}{\dd u} \left[ \frac{1}{4 \fk (u)}  S_{\mathrm{dS}}^{-1} (u)  \left[  \left( \Omega H \right) M +   M \left( \Omega H \right)^{T}  \right] \left(S_{ \mathrm{dS}}^{-1}\right)^{T}(u) \right] \dd u  \, , 
\end{split}
\end{align}
where the successive terms are obtained by writing $e^{4 \Fk_{\mathrm{dS}} (u)} O(u) = e^{4 \Fk_{\mathrm{dS}} (u)} 4 \fk (u) \times ( O(u) / 4 \fk(u))$ and integrating the first term to an exponential, and the constant terms are the evaluations of the integrated terms at $\tau_{\mathrm{E}}$. To go to the last line we use that the fundamental matrix is a solution of Eq.~\eqref{eq:diff_eq_state_transition} so that
\begin{equation}
\frac{\mathrm{d} S_{ \mathrm{dS}}^{-1}}{\mathrm{d}\tau} = - S_{ \mathrm{dS}}^{-1} \Omega H \left( \tau \right)  \, .
\end{equation}
We do get an overall factor of $e^{4 \Fk_{\mathrm{dS}}}$,  but we also need to check that the terms we generate are getting smaller. Each term relative to the previous one comes with an extra derivative and divided by $\fk$. Naively the derivative lowers the power of $\tau$ by one so the next term comes suppressed by $\sim -1 / \tau \fk \sim (-\tau)^{p-4} \sim \epsilon (\tau)$ which is indeed small at late times when $p>4$. The appearance of this combination is the reason why we needed to introduce $\epsilon$ in Eq.~\eqref{def:epsilon}. We make that procedure more formal to get the next order needed Eq.~\eqref{eq:asympt_matB_dS} used in the text. Formally we are iterating the following steps
\begin{align}
\begin{split}
\int_{\tau_{\mathrm{E}}}^{\tau} & e^{4 \Fk_{\mathrm{dS}} (u)} \, 4 \fk (u) \, S_{\mathrm{dS}}^{-1} (u) O (u) \left(S_{ \mathrm{dS}}^{-1}\right)^{T}(u) \dd u = e^{4 \Fk_{\mathrm{dS}} (\tau)} \, S_{\mathrm{dS}}^{-1} (\tau) O (\tau) \left(S_{ \mathrm{dS}}^{-1}\right)^{T}(\tau) \\[6pt]
& -  \int_{\tau_{\mathrm{E}}}^{\tau} e^{4 \Fk_{\mathrm{dS}} (u)} \frac{\dd}{\dd u} \left[ S_{\mathrm{dS}}^{-1} (u) O (u) \left(S_{ \mathrm{dS}}^{-1}\right)^{T}(u) \right] \dd u + \text{constants in } \tau_{\mathrm{E}} \, \\[6pt]
& =  e^{4 \Fk_{\mathrm{dS}} (\tau)} \, S_{\mathrm{dS}}^{-1} (\tau) O (\tau) \left(S_{ \mathrm{dS}}^{-1}\right)^{T}(\tau) \\[6pt]
+ &  \int_{\tau_{\mathrm{E}}}^{\tau}  4 \fk (u) e^{4 \Fk_{\mathrm{dS}} (u)} S_{\mathrm{dS}}^{-1} (u) \left[  \frac{\mathcal{T} (O) (u) - \frac{\dd O}{\dd u} }{4\fk} \right] \left(S_{ \mathrm{dS}}^{-1}\right)^{T}(u) \dd u + \text{constants in } \tau_{\mathrm{E}} \, ,   
\end{split}
\end{align}
where we used the identity over the fundamental matrix and use the operation $\mathcal{T}$ defined in Eq.~\eqref{def:T_op}. Iterating this procedure $N$ times in $\matB_{\mathrm{dS}}$ gives
\begin{align}
\begin{split}
\label{eq:B_dS_IBP}
\matB_{\mathrm{dS}}(\tau)& =\frac{e^{4\Fk_{\mathrm{dS}}(\tau)}}{\beta}\,S_{\mathrm{dS}}^{-1}(\tau)\Big[\sum_{n=0}^{N-1}X_n(\tau)\Big] \left(S_{ \mathrm{dS}}^{-1}\right)^{T} (\tau) \\
+& \mathcal K_N
+\frac1\beta\int_{\tau_{\mathrm E}}^{\tau}\,e^{4\Fk_{\mathrm{dS}}}\,4\fk\,S_{\mathrm{dS}}^{-1} X_N \left(S_{ \mathrm{dS}}^{-1}\right)^{T} \dd u \, ,  
\end{split}
\end{align}
where $\mathcal K_N$ is a constant matrix collecting the evaluations at $\tau_{\mathrm E}$, and the matrices $X_n$ are defined by the recursion
\begin{equation}
\label{eq:Xn_recursion}
X_0=M \, , \qquad X_{n+1} = \frac{\mathcal{T} (X_n) - \frac{\dd X_n}{\dd \tau} }{4\fk} \, .
\end{equation}
Using Eq.~\eqref{eq:cov_dS_matB} this carries over to an expansion of the covariance matrix $\cov$
\begin{align}
\begin{split}
\label{eq:cov_dS_IBP}
\cov(\tau) &=  \frac{1}{\beta} \sum_{n=0}^{N-1}X_n(\tau) + 
e^{- 4\Fk_{\mathrm{dS}}(\tau)} S_{ \mathrm{dS}} (\tau) \left( I_2 + \mathcal{K}_N \right) S_{ \mathrm{dS}}^{T} (\tau) \, , \\[6pt]
& + \frac{e^{-4F(\tau)}}{\beta}  S_{ \mathrm{dS}} (\tau) \left[ \int_{\tau_{\mathrm E}}^{\tau}\,e^{4\Fk_{\mathrm{dS}}(u)}\,4\fk (u) \,S_{\mathrm{dS}}^{-1} (u) X_N (u) \left(S_{ \mathrm{dS}}^{-1}\right)^{T} (u) \dd u \right] S_{ \mathrm{dS}}^{T} (\tau) \, .
\end{split}
\end{align}
It is straightforward to show by induction that, as intuited above, this expansion is an expansion in $\epsilon$, with some maximal powers in $\tau$ due to precise form of the de Sitter Hamiltonian~\eqref{eq:H_dS} have
\begin{equation}
X_{n,11}= \epsilon^n P_{n,11}(\tau) \, , \qquad X_{n,12}=\epsilon^n \frac{P_{n,12}(\tau)}{\tau} \, , \qquad X_{n,22}=\epsilon^n \frac{P_{n,22}(\tau)}{\tau^2} \, ,
\end{equation}
where $P_{n,ij}$ are polynomials. As explained in the text below Eqs.~\eqref{eq:exp_eps_cov}, it is crucial for the validity of our expansion that the exponent of the powers of $\tau$ that can appear is lower bounded.

\subsection{Covariance matrix expansion in the presence of friction}

Let us compute the $X_n$ up to $n=2$. We use $x = -\tau$ as a variable so that $\dd/\dd \tau = - \dd / \dd x$ and  
\begin{equation}
\frac{\dd \epsilon}{\dd x} = (p-4) \frac{\epsilon}{x} \, .
\end{equation}
It is also useful to compute 
\begin{equation}
\Omega H = \begin{pmatrix}
   0 & 1 \\
   - \left( 1 - \frac{2}{x^2} \right) & 0
\end{pmatrix} \, .
\end{equation}
First we have
\begin{equation}
X_0 = M = \begin{pmatrix}
   1 & - \alpha \\
   - \alpha & 1
\end{pmatrix} \, .
\end{equation}
We then get
\begin{equation}
   X_1 = \frac{\mathcal{T}(M)}{4 \fk} = \frac{\epsilon x}{2 }  \begin{pmatrix}
   - \alpha & \frac{1}{x^2} \\
   \frac{1}{x^2} & \alpha \left( 1 - \frac{2}{x^2} \right)
\end{pmatrix} \, .
\end{equation}
To get $X_2$ we first compute
\begin{equation}
\frac{\dd X_1}{\dd x} = \frac{\epsilon}{2 } \begin{pmatrix}
  - \alpha (p-3) &  \frac{p-5}{x^2} \\
   \frac{p-5}{x^2} & \alpha \left[ p-3 - \frac{2}{x^2} \left( p-5\right) \right]
\end{pmatrix} \, ,
\end{equation}
then
\begin{equation}
\mathcal{T}(X_1) = \epsilon x \begin{pmatrix}
   \frac{1}{x^2} &  \alpha \left( 1 - \frac{2}{x^2} \right) \\
   \alpha \left( 1 - \frac{2}{x^2} \right) & - \frac{1}{x^2} \left( 1 - \frac{2}{x^2} \right)
\end{pmatrix} \, .
\end{equation}
We finally get
\begin{equation}
X_2 = \epsilon^2 \begin{pmatrix}
  \frac{1}{4 } - \frac{\alpha (p-3)}{8 } x & \frac{p-5}{8  x} - \frac{\alpha}{2 } + \frac{\alpha x^2}{4 } \\
\frac{p-5}{8  x} - \frac{\alpha}{2 } + \frac{\alpha x^2}{4 } & \frac{1}{2  x^2} - \frac{\alpha(p-5)}{4  x} - \frac{1}{4 } + \frac{\alpha(p-3)}{8 } x
\end{pmatrix} \, .
\end{equation}
Summing $X_0$, $X_1$ and $X_2$ we get Eqs.~\eqref{eq:exp_eps_cov}.

\subsection{Effective squeezing parameters in the presence of friction}
\label{app:squeezing_asympt_friction}

We start by computing the expansion of the purity. We have
\begin{equation}
   \frac{\epsilon}{- \tau} = \frac{2}{\beta \sk_0} \left( - \tau \right)^{p-5} \, ,
\end{equation}
so that we have to distinguish between $p<5$ and $p>5$ in Eq.~\eqref{eq:exp_eps_det}. For $p>5$, the constant term is dominant and the next order term is $\epsilon^2/\tau^2$. For $p<5$, $\epsilon^2/\tau^2$ is dominant, but the next order term depends on $p$ since  $\epsilon^3/\tau^2 \sim \left( - \tau \right)^{3(p-5)+1}$ diverges only if $p<14/3$. We have to keep this term and the constant which gives the remainder in Eq.~\eqref{eq:exp_eps_pur}. Next we treat the case $p>5$ of the squeezing parameter. From Eqs.~\eqref{eq:exp_eps_cov}, we have
\begin{equation}
\Tr \cov = \frac{2}{\beta} + \mathcal{O} \left( (-\tau)^{p-5} \right) \, , 
\end{equation}
and using Eq.~\eqref{eq:exp_eps_pur},  we get
\begin{equation}
\frac{\Tr \cov}{2 \sqrt{\det \cov}} = \displaystyle \frac{\frac{2}{\beta} + \mathcal{O} \left( (-\tau)^{p-5} \right)}{\frac{2 \sqrt{1-\alpha^2}}{\beta} +  \mathcal{O}((-\tau)^{2(p-5)})} = \frac{1}{\sqrt{1-\alpha^2}}+  \mathcal{O} \left( (-\tau)^{p-5} \right) \, .
\end{equation}
We then use Eq.~\eqref{eq:r_tr_det} and expand the $\mathrm{arccosh}$ as
\begin{equation}
\mathrm{arccosh}\left( x +\delta \right) = \mathrm{arccosh}\left( x \right) + \frac{\delta}{\sqrt{x^2-1}} + \mathcal{O} \left(\delta^2 \right) \, .
\end{equation}
This gives the second line of Eq.~\eqref{eq:exp_eps_r}. For $p<5$,  the $\epsilon^2/\tau^2$ dominates the trace and the next order is either in $\epsilon/\tau$ or $\epsilon^3/\tau^2$ depending on $p$, which gives
\begin{equation}
\Tr \cov =  \frac{2}{\beta^3 \sk_0^2} \left( - \tau \right)^{2(p-5)} + \mathcal{O} \left(  \left( - \tau \right)^{p-5} , \left( - \tau \right)^{3p-14} \right)  \, .
\end{equation}
Using Eq.~\eqref{eq:exp_eps_pur}, we then get
\begin{equation}
\frac{\Tr \cov}{2 \sqrt{\det \cov}} = \displaystyle \frac{ \frac{2}{\beta^3 \sk_0^2} \left( - \tau \right)^{2(p-5)} + \mathcal{O} \left(  \left( - \tau \right)^{p-5} ,  \left( - \tau \right)^{3p-14} \right) }{\frac{2}{\beta^2 | \sk_0 | } (-\tau)^{p-5} + \mathcal{O}((-\tau)^{2p-9},(-\tau)^{5-p})} = \frac{1}{ \beta \lvert \sk_0 \rvert }    \left( -\tau \right)^{p-5} \left[ 1 + o(1) \right] \, .
\end{equation}
We then use Eq.~\eqref{eq:r_tr_det} and expand $\mathrm{arccosh}$ for large argument and get
\begin{equation}
r = \frac{p-5}{2} \ln \left( - \tau \right) + \frac{1}{2} \ln   \left( \frac{2}{\beta \lvert \sk_0 \rvert} \right) + o(1) \, .
\end{equation}
Finally for the squeezing angle, we use Eqs.~\eqref{eq:exp_eps_cov} to get
\begin{subequations}
\begin{align}
\cov_{11} - \cov_{22} = \frac{u}{\beta} \left( \alpha - \frac{u}{2} \right) + \mathcal{O} \left( u x^2, u^2 x, u^3 x \right) \, , \\
2 \cov_{12} = - \frac{2}{\beta} \left( \alpha - \frac{u}{2} \right) + \mathcal{O} \left( u^2 x \right) \, ,
\end{align}
\end{subequations}
with $u = \epsilon /x$ and $x=-\tau$ such that $u \to + \infty$ if $4<p<5$, $u \to 0$ if $p>5$, and $u x \to 0$ in all cases. Using Eq.~\eqref{eq:phi_cov}, we then get
\begin{equation}
\tan \left( 2 \varphi \right) = - \frac{2}{u} \left[ 1 + o(1)\right] \, ,
\end{equation}
for all values of $p$. The last step is to invert the $\tan$ where we have to distinguish cases and use that $\mathrm{sign}(\cos (2\varphi)) = - \mathrm{sign}(\cov_{11}-\cov_{22})$ and $\mathrm{sign}(\sin (2\varphi)) = - \mathrm{sign}(\cov_{12})$. Then for $4<p<5$, we have $u\to +\infty$ so that we get $\cos (2\varphi)>0$ and $\sin (2\varphi)<0$ asymptotically. Inverting the $\tan$, we get
\begin{equation}
\varphi \simeq - u^{-1} = - \frac{\beta \sk_0}{2} \left(- \tau \right)^{5-p} \, . 
\end{equation}
For $p>5$, we have $u\to 0$ so that we get $\mathrm{sign}(\cos (2\varphi)) = - \mathrm{sign}(\alpha)$ and $\sin (2\varphi) = \mathrm{sign}(\alpha)$ asymptotically. Because $\cos (2\varphi) \to 0$, we then get
\begin{equation}
\varphi \simeq \frac{\pi}{4} \mathrm{sign}(\alpha) \, . 
\end{equation}
This gives Eq.~\eqref{eq:exp_eps_phi}.


\clearpage 
\bibliographystyle{JHEP}
\bibliography{general_lindblad}

\end{document}